\documentclass{article}
\usepackage[table]{xcolor} 
\usepackage{graphicx} 
\usepackage{amsmath,amssymb,amsthm,amscd,mathrsfs,bm,physics}
\usepackage[export]{adjustbox}
\usepackage{multirow}
\usepackage{jheppub}

\usepackage{url}
\usepackage{listings}
\usepackage{tabularx}
\usepackage{diagbox}
\usepackage{tikz-cd}
\usepackage{nicematrix}
\usepackage{pifont}
\usepackage{caption}
\usepackage{subcaption}

\usepackage{booktabs}
\newcommand{\ii}{\text{i}}
\newcommand{\ee}{\text{e}}
\newcommand{\cF}{\mathcal{F}}
\newcommand{\cZ}{\mathcal{Z}}
\usepackage{float}

\newcommand{\cH}{\mathcal{H}}
\newcommand{\mS}{\mathfrak{S}}
\newcommand{\IF}{\mathbb{F}}

\newcommand{\re}{{\rm e}}
\newcommand{\ri}{{\mathrm{i}}}
\newcommand{\rd}{{\rm d}}

\newcommand{\nn}{\nonumber \\}

\def\vev#1{\left\langle #1 \right\rangle}

\def\IC{\mathbb{C}}

\def\IH{\mathbb{H}}

\def\IP{\mathbb{P}}
\def\IQ{\mathbb{Q}}

\def\IZ{\mathbb{Z}}

\def\CF{\mathcal{F}}

\def\CK{\mathcal{K}}
\def\CL{\mathcal{L}}

\def\CN{\mathcal{N}}

\def\CU{\mathcal{U}}

\title{Resurgence of topological string, 4d/5d gauge theories and $\tau$-functions}
\author[b]{Simon Douaud}
\author[a]{Jie Gu}
\author[a]{Gengbei Guo}
\date{May 2026}

\affiliation[a]{School of Physics and Shing-Tung Yau Center\\
  Southeast University, Nanjing 210096, China}%

\affiliation[b]{Laboratoire de Physique de l’\'Ecole normale sup\'erieure,\\
CNRS, PSL Research University and Sorbonne Universit\'es,\\
24 rue Lhomond, 75005 Paris, France}
\emailAdd{simon.douaud@ens.phys.fr}
\emailAdd{jie-gu@seu.edu.cn}
\emailAdd{gengbei-guo@seu.edu.cn}

\abstract{
    We study the resurgence of the topological string free energy on seven gauge theories: 
    the 4d $\CN=2$ $SU(2)$ supersymmetric gauge theories with $N_f=1,2,3$ fundamental hypermultiplets, the $\cH_0,\cH_1,\cH_2$ Argyres-Douglas theories, and the 5d $\CN=1$ $SU(2)$ pure SYM corresponding to local $\IF_0$. The dual  topological partition functions of those theories are $\tau$-functions of ordinary Painlevé or $q$-Painlevé equations. We use analytical and numerical tools to test the conjecture that the resurgence structure of topological string is controlled by the spectrum of BPS states. We compare Borel singularities with normalized central charges and Stokes constants with Donaldson--Thomas invariants computed using spectral networks and wall crossing. We discuss how this resurgence structure naturally arises in the context of isomonodromic system and the Painlevé/Gauge theory correspondence. In addition, in the 4d case we compare the Nekrasov partition function with a certain Borel re-summation of the perturbative free energy, and we conjecture that the two should be equal.}

\begin{document}

\maketitle

\section{Introduction  and detailed table of contents}


Since the seminal paper of Seiberg-Witten \cite{Seiberg:1994aj} the geometrical aspect of the moduli space  of $\mathcal{N}=2$ gauge theories has raised much interest.  For $SU(N)$ theories the corresponding geometry is a hyper-elliptic curve of genus $N-1$ \cite{Seiberg:1994aj}. Taking  particular limits from the $SU(N)$ theories one can construct new  gauge theories denoted as Argyres-Douglas (AD) theories \cite{Argyres:1995jj,Argyres:1995xn} which do not have a Lagrangian description. 
On such geometries one can define topological string free energies via for instance topological recursion \cite{Bouchard:2007ys} which can be interpreted as gravitational corrections to the prepotential of the gauge theory thus generalizing the usual topological string theory setting from Calabi-Yau 3-folds to other geometries. The topological string theory associated with gauge theory is tied to many  areas in mathematics and physics such as: Instanton counting via the Nekrasov partition function \cite{Nekrasov:2002qd}, enumerative geometry and topological recursion \cite{Eynard:2007kz}, Painlevé equations through the Painlevé gauge theory correspondence \cite{Bonelli:2016qwg}, geometrical engineering, which obtains the  gauge theory from a  geometrical  limit of String theory \cite{Katz:1996fh}. 

As an expansion in the string coupling constant $g_s$ the topological string free energy is a factorially divergent series, which indicates that there should exist hidden non-perturbative physics. To make sense of such divergent series one can use the tools of Resurgence of Ecalle \cite{Ecalle1981a}\footnote{See \cite{Marino:2012zq,Sauzin,Aniceto:2018bis} for a pedagogical introduction.}.  Resurgence theory extracts non-perturbative data from the coefficients of the series and organizes this data in terms of the singular behavior of its Borel transform.

Early large-order studies related topological string genus expansions to matrix-model instantons and developed trans-series methods for the corresponding matrix models  \cite{Marino:2006hs,Marino:2007te,Marino:2008ya}.  
Later numerous works were done to study the resurgence structure of topological string \cite{ Pasquetti:2009stokes,Aniceto:2011nu, Couso-Santamaria:2013rsa,Couso-Santamaria:2014iia,Couso-Santamaria:2015large,Couso-Santamaria:2016vwq, Alim:2021structures},
which eventually led to the interesting conjecture \cite{Gu:2022sqc, Gu:2023wum, Iwaki:2023cek, Gu:2023mgf,Marino:2024yme, Douaud:2024khu, Douaud:2026qfo, mm-s2019} (see also reviews \cite{Marino:2024tbx, Gu:2026yvx}) that the non-perturbative data of a topological string model on a geometry uncovered by resurgence are
controlled by the spectrum of BPS states of the type II superstring compactified on the same geometry.

In this work we propose to study this conjecture for seven gauge theories: $SU(2)$ gauge theories with number of flavors $N_f=1,2,3$ (the $N_f=0$ case has been studied in \cite{Marino:2024yme} and the $N_f=4$ case in \cite{Guo:2026xpg}), the AD theories $\cH_0,\cH_1,\cH_2$ and the 5d theory on the toric Calabi-Yau local $\IF_0$\footnote{Earlier work studied Borel resummation of the genus expansion on local $\IF_0$ and in the related Aharony--Bergman--Jafferis--Maldacena matrix model \cite{Grassi:2014cla}. Subsequent work analysed the diagonal orbifold-frame expansion \cite{Drukker:2011zy,Marino:2023gxy}, and the conifold-frame genus expansion and its fixed-rank limit \cite{Marino:2024yme,Gu:2021peacock}. Here we compare Borel singularities and Stokes constants with independently computed invariants in the large-radius, conifold, and orbifold frames.}. Those geometries are particularly interesting because of their direct link  with the ordinary Painlevé equations and the $q$-Painlevé equations (for local $\IF_0$). For the four-dimensional theories considered here, spectral networks give a geometric method for computing the BPS spectrum and identifying chambers in which it is finite \cite{Gaiotto:2012rg}. For local $\IF_0$ the BPS spectrum has been studied extensively in \cite{Longhi:2021qvz,LeFloch:2024cwl} leading to an algorithm to compute the BPS invariants. All those available methods to compute the BPS spectrum give us a lot of data to compare with the resurgence data we will extract numerically and analytically. 

Our article is constructed as follows:
\begin{itemize}
\item Section \ref{sec:topandgauge} reviews the basic data that we will build on. In section \ref{sec:geometries} we define the geometries we want to study. Section \ref{sec:SN} focuses on how to compute BPS spectrum using spectral networks and the Kontsevich-Soibelman wall-crossing formula. Section \ref{sec:HAE} is about computing our perturbative data: the topological string amplitudes $\cF_g$, from the direct integration of the holomorphic anomaly equation. Section \ref{sec:qm} presents the wave function interpretation  of the topological string partition function and defines the dual partition function $\cZ^D$ which will be useful in section \ref{sec:isostokes}.
\item Section \ref{sec:resurgence} gives a short review of application of resurgence in topological string theory. In section \ref{sec:resurgencetools} we define resurgence theory and the numerical tools we will use. Section  \ref{sec:resconj} presents the conjecture on the resurgence of topological string theory. Section  \ref{sec:stokesZD} uses the wave function point of view to re-derive a result of \cite{Iwaki:2023cek}  on the resurgence of the dual partition function $\cZ^D$.
\item Section \ref{sec:isostokes} discusses the link between resurgence of topological string theory and  isomonodromic systems.  Section \ref{sec:iso} presents isomonodromic systems, their link with Painlevé equations and the identification of the $\tau$-function  of the system and the dual partition function $\cZ^D$. Section \ref{sec:stokesfromiso}  uses ideas from \cite{Iwaki:2023cek,Marino:2024tbx} and quantum mechanics to argue  towards the form of the Stokes automorphism of $\cZ^D$ derived in section \ref{sec:stokesZD}.
\item Section \ref{sec:ADborelplane}  studies the resurgence of  AD theories numerically. We match the resurgence structure of the free energies with the BPS spectrum computed using spectral networks. This section can be seen as a non-perturbative study of the non-Lagrangian perturbative partition function constructed in \cite{Fucito:2023txg}.
\item In section \ref{sec:SW} we turn to the resurgence of the Seiberg-Witten (SW) theories in the massless case. In  section \ref{sec:BPSspecSW} we describe the BPS spectrum. Section \ref{sec:SWstronggap} discusses the link between the strong coupling spectrum and the gap conditions of the holomorphic anomaly equations.  Section \ref{sec:1loop} shows that part of the weak coupling spectrum is encoded in the one-loop factor of the Nekrasov partition function defined in section \ref{sec:Nek}. Section \ref{sec:RvsNek} shows that a certain re-summation of the perturbative topological string free energies should be equal to the Nekrasov partition function. Finally in section \ref{sec:dyons} we show numerically that the rest of the weak coupling spectrum is contained in the resurgence of the instanton part of the Nekrasov partition function.
\item Section~\ref{sec:localF0} studies resurgence on local $\IF_0$. Section~\ref{sec:F0bps} describes the spectrum and its invariants. Section~\ref{sec:F0normalization} fixes the period and charge conventions. Section~\ref{sec:F0borel} explores the Borel plane around the three singular points. 
\end{itemize}

\section{Topological string partition function and gauge theories}\label{sec:topandgauge}

\subsection{Geometries and periods}\label{sec:geometries}
\paragraph{Seiberg--Witten geometries}
The Coulomb branch of rigid $\mathcal{N}=2$ theories is famously described \cite{Seiberg:1994rs,Seiberg:1994aj} by a family of complex curves of the form
\begin{equation}
    y^2=Q(z;\{u_i\},\{m_i\},\Lambda),
\end{equation}
where the $u_i$ are the Coulomb branch moduli, the $m_i$ are the mass parameters and $\Lambda$ is the dynamical (instanton) scale of the theory. In this work we focus on $SU(2)$ theories with $N_f=1,2,3$ fundamental flavors, whose curves read (in the conventions of \cite{Bonelli:2016qwg})
\begin{align*}
N_f=1:&\quad y^2=\frac{\Lambda^2}{z^3}+\frac{3u}{z^2}+\frac{2\Lambda m}{z}+\Lambda^2,\\[2pt]
N_f=2:&\quad y^2=\frac{\Lambda^2}{z^4}+\frac{2\Lambda m_1}{z^3}+\frac{4u}{z^2}+\frac{2\Lambda m_2}{z}+\Lambda^2,\\[2pt]
N_f=3:&\quad y^2=\frac{m_+^2}{z^2}+\frac{m_-^2}{(z-1)^2}+\frac{2\Lambda m+u}{2z}+\frac{2\Lambda m-u}{2(z-1)}+\Lambda^2.
\label{eq:SWcurves}
\end{align*}

An important quantity associated with these geometries is the discriminant $\Delta(u)$, which vanishes precisely when the curve becomes singular. Throughout this work we set all masses to zero and choose $\Lambda$ such that the singular points lie at simple values of $u$, namely at roots of unity or at $u=0$. These choices, together with the corresponding discriminants, are listed in Table~\ref{tab:SWdata}.

All these curves are elliptic, i.e.\ of genus one, so the homology group $H_1(\Sigma,\mathbb{Z})$ has rank two. Given a symplectic basis $\gamma_A,\gamma_B$ of $H_1(\Sigma,\mathbb{Z})$ one can compute the periods $\nu$ and $\nu_D$ of the Seiberg-Witten differential over those cycles  
\begin{equation}
    \nu=\frac{1}{2\pi\ii}\oint_{\gamma_A}\lambda,\quad\nu_D=\frac{1}{2\pi\ii}\oint_{\gamma_B}\lambda, \quad \lambda=y\,dz=\sqrt{Q(z)}\,dz, 
\end{equation}
where the dual period $\nu_D$ is related to $\nu$ through the genus-zero prepotential $\mathcal{F}_0(\nu)$ of the theory,
\begin{equation}
    \nu_D=\frac{1}{2\pi \ii}\,\frac{\partial \mathcal{F}_0}{\partial \nu}.
\end{equation}
The periods $\nu$ and $\nu_D$ satisfy a linear ordinary differential equation in $u$, the Picard--Fuchs equation. For the massless cases studied in this work, these equations are given in table \ref{tab:SWdata}.

There are of course as many choices of $\nu$ and $\cF_0$ as there are choices of symplectic basis. In this work we  will often use a distinguished choice for the periods that we will call $a$ and $a_D$.  $a$ is defined through its behavior at infinity \begin{equation}
    a\sim  \alpha_{N_f} 2\ii \sqrt{u},\quad \alpha_1=-1,\, \alpha_{2}=-\sqrt{2},\, \alpha_3=1,
\end{equation}
while $a_D$ is defined to vanish at the conifold point at $u=1$ for $N_f=1,2$ and $u=0$ for $N_f=3$. $a,a_D$ can be given explicitly in terms of hypergeometric functions, we give those expressions in appendix \ref{app:periods}.

\begin{table}[h!]
\centering
\renewcommand{\arraystretch}{1.6}
\begin{tabular}{cccc}\toprule
Theory & Parameters & $\Delta(u)$ & Picard--Fuchs equation\\ 
\midrule
$N_f=1$ & $m=0,\ \Lambda^6=-4$ & $u^3-1$ & $4(u^3-1)\,\Pi''+u\,\Pi=0$\\
$N_f=2$ & $m_1=m_2=0,\ \Lambda^2=2$ & $(u^2-1)^2$ & $4(u^2-1)\,\Pi''+\Pi=0$\\
$N_f=3$ & $m=m_\pm=0,\ \Lambda^2=-2$ & $u^4(u-1)$ & $4u(u-1)\,\Pi''+\Pi=0$\\
\bottomrule
\end{tabular}
\caption{Parameter choices, discriminants (up to normalization) and Picard--Fuchs equations for massless $SU(2)$ theories with $N_f$ flavors. Here $\Pi$ denotes either $a$ or $a_D$ and $'=\partial_u$.}
\label{tab:SWdata}
\end{table}

\subsection*{Argyres--Douglas theories}
Starting from certain $SU(N)$ Seiberg--Witten geometries, one can take a suitable scaling limit of the parameters and obtain superconformal theories, known as Argyres--Douglas (AD) theories \cite{Argyres:1995jj,Argyres:1995xn,Eguchi:1996vu}. These theories can be deformed away from the conformal point by relevant couplings and mass parameters. We are interested in the deformed theories of type $\mathcal{H}_0$, $\mathcal{H}_1$ and $\mathcal{H}_2$, whose Coulomb branches are again described by genus-one curves,
\begin{equation}
\begin{aligned}
\mathcal{H}_0:&\quad y^2=z^3-3cz+u,\\[2pt]
\mathcal{H}_1:&\quad y^2=z^4+4cz^2+2mz+u,\\[2pt]
\mathcal{H}_2:&\quad y^2=z^2+2cz+(2\widetilde m+c^2)+\frac{u+2cm_-}{z}+\frac{m_-^2}{z^2},
\end{aligned}
\label{eq:ADcurves}
\end{equation}
where $u$ is again the Coulomb branch modulus, $m$, $\widetilde m$ and $m_\pm$ are masses, and $c$ is a relevant coupling playing the role of the scale $\Lambda$ (we follow the conventions of \cite{Bonelli:2016qwg}). As before, the periods $\nu$ and $\nu_D$ are related through the genus-zero prepotential $\mathcal{F}_0$ and satisfy a Picard--Fuchs equation. For $\mathcal{H}_1$ and $\mathcal{H}_2$ we will study two configurations of parameters: the massless theory with $c\neq0$, and the theory with $c=0$ and a mass tuned such that the singular points sit at roots of unity. The discriminants and Picard--Fuchs equations for these choices are given in Table~\ref{tab:ADdata}.
For those choices of parameters we define a distinguished set of periods $(a,a_D)$ by demanding that they satisfy some conditions at  different values of the roots of $\Delta$. For all choices of parameters we choose $a$ to vanish at $u=1$. For $a_D$ one has the conditions \begin{align}
    &a_D(-1)=0\, (\cH_0),\quad a_D(0)=0\,(\cH_1,\mathrm{massless}),\quad a_D(0)=0\,(\cH_2,\mathrm{massless}),\\
    &a_D(\ee^{\frac{4\ii \pi}{3}})=0\, (\cH_1, c=0)\,\quad a_D(\ii)=0\, (\cH_2, c=0).
\end{align}
As for the SW case, $a$ and $a_D$ can be written in terms of hyper-geometric functions, we give the explicit form in appendix \ref{app:periods}.

\begin{table}[h!]
\centering
\renewcommand{\arraystretch}{1.6}
\resizebox{\textwidth}{!}{%
\begin{tabular}{cccc}\toprule
Theory & Parameters & $\Delta(u)$ & Picard--Fuchs equation\\ \midrule
$\mathcal{H}_0$ & $c=2^{-2/3}$ & $u^2-1$ & $36(u^2-1)\,\Pi''+5\,\Pi=0$\\
$\mathcal{H}_1$ & $(c,m)=\big(\tfrac12,0\big)$ & $u(u-1)^2$ & $16u(u-1)\,\Pi''+3\,\Pi=0$\\
$\mathcal{H}_1$ & $(c,m)=\big(0,\,2\cdot 3^{-3/4}\big)$ & $u^3-1$ & $(u^3-1)\,\Pi'''+3u^2\,\Pi''+\tfrac{7}{16}\,u\,\Pi'=0$\\
$\mathcal{H}_2$ & $(c,\widetilde m,m_-)=\big(3\cdot2^{-2/3},0,0\big)$ & $u^3(u-1)$ & $9u(u-1)\,\Pi''+2\,\Pi=0$\\
$\mathcal{H}_2$ & $(c,\widetilde m,m_-)=\big(0,0,\sqrt3\cdot 2^{-4/3}\big)$ & $u^4-1$ & $u(u^4-1)\,\Pi'''+(3u^4+1)\,\Pi''+\tfrac{5}{9}\,u^3\,\Pi'=0$\\
\bottomrule
\end{tabular}}
\caption{Parameter choices, discriminants (up to normalization) and Picard--Fuchs equations for the deformed Argyres--Douglas theories. For non-vanishing masses the periods of $\lambda$ contain a constant (the residue of $\lambda$), so the Picard--Fuchs operator is of third order and annihilates constants; equivalently, $\partial_u\Pi$ satisfies a second-order equation.}
\label{tab:ADdata}
\end{table}

\paragraph{Local $\IF_0$}

Finally, we will be interested in local $\IF_0$, the total space of
$\mathcal O(-2,-2)\to\IP^1\times\IP^1$, whose $5d$ uplift reduces to the
$N_f=0$ theory in a certain limit \cite{Katz:1996fh}. The A-model topological
string on local $\IF_0$ is mirror to the B-model on the curve \cite{Hori:2000kt}
\begin{equation}
    \Sigma_{\IF_0}:\: \ee^x+\ee^m\ee^{-x}+\ee^y+\ee^{-y}+z^{-1/2} = 0,
\end{equation}
where $z$ is the complex structure parameter and $m$ is the so-called
mass parameter, related to the two K\"ahler parameters
$m=t_2-t_1$. The B-model side is much easier to compute, since it
receives no worldsheet-instanton corrections: these are recovered
through the mirror map $t(z)$.  In this work we will work at $m=0$,
the diagonal choice such that $t_1=t_2=t$.  With this choice the
curve becomes singular at $3$ values of $z$: $0$ (\textit{Large
  volume point}), $1/16$ (\textit{conifold point}), $\mu=\infty$
(\textit{Orbifold point}). The space of periods is spanned by
three integral periods given by $t\,, t_D, 2\pi \ii$,
solutions to the Picard-Fuchs equation
\begin{equation}
    \CL_{\IF_0}\,\Pi(z) = 0,
\end{equation}
where the Picard-Fuchs operator is
\begin{equation}
    \CL_{\IF_0} = \left(\Theta^2 - 16z(\Theta+\tfrac{1}{2})^2\right)\Theta,
\end{equation}
with $\Theta = z\rd/\rd z$.
The discriminant of the Picard-Fuchs equation is
\begin{equation}
    \Delta(z) =  1-16z.
\end{equation}
More explicitly we have \begin{align}
  t(z) &= \frac{1}{2\pi\mathrm{i}}
  \left[\log z + 4z\,{}_4F_3\!\left(1,1,\tfrac{3}{2},\tfrac{3}{2};\,2,2,2;\,16z\right)\right],\\
  t_D(z) &= \frac{1}{4}-\frac{1}{4\pi^3}\,
  G^{3,2}_{3,3}\!\left(
    \begin{smallmatrix}
        \frac{1}{2},\frac{1}{2},1\\[2pt] 0,0,0
    \end{smallmatrix}\Big|\,16z\right).
\end{align}

 \subsection{BPS spectrum of gauge theories}\label{sec:SN}
 
 We will be particularly interested in the BPS states of the gauge theories we are working on.  The BPS states will be specified by a cycle $\gamma \in H_1(\Sigma,\mathbb{Z})=(p,q,n^i)\oplus \bigoplus_i\mathbb{Z}\gamma^i_f $  where $\gamma_f^i$ are the pure flavor cycles whose periods will be the residue of the SW form.  The central charge will be given by  the periods over the cycle \begin{equation}
     Z_{\gamma}=\oint_{\gamma} \lambda=2\pi\ii(p a+ qa_D+  k_i m^i).\end{equation}
One can associate to $\gamma$ a so called BPS invariant or Donaldson-Thomas (DT)  invariant $\Omega(\gamma,u)$~\cite{Joyce:2008pc} which is roughly a weighted count of the number of BPS states associated to $\gamma$. $\Omega(\gamma,u)$ is locally constant in $u$ but can jump on walls of marginal stability  i.e. values $u_*$ of $u$ where there exist $\gamma_1$ and $\gamma_2$ such that \begin{equation}
    \gamma=\gamma_1+\gamma_2,\quad \arg(Z_{\gamma_1}(u_*))=\arg(Z_{\gamma_2}(u_*)).
\end{equation}
Then the values $\Omega(\gamma,u_*^{\pm})$ on the two opposite sides of the wall are controlled by the Kontsevich-Soibelman wall crossing formula \cite{Kontsevich:2008fj,Gaiotto:2010okc}. A region in moduli space where no wall-crossing occurs is called a BPS chamber. BPS chambers are thus bounded by walls of marginal stability. In most of our examples there will be only two BPS chambers.

\subsubsection{Spectral network}

In \cite{Gaiotto:2012rg,Gaiotto:2009hg,Klemm:1996bj} an efficient way of computing the invariant $\Omega(\gamma,u)$ was developed. The main object in this story is called a spectral network, it is made out of the trajectories of the Seiberg-Witten differential $\lambda$. The trajectories  of $\lambda$ are functions $z(t)$ satisfying \begin{equation}
    \arg\left(\int^{z(t)}\lambda(u,m_i)\right)=\theta,
\end{equation}
for some angle $\theta$.

One important set of such trajectories are the critical trajectories: the trajectories emanating from the turning points and regular poles (only $N_f=3$ has such poles at $z=0,1$), both denoted as $e_i$, of the rational function $Q(z)$ defining $\lambda$.
\textit{Drawing critical possible trajectories at a fixed $\theta$ defines a so called Spectral network $\mathcal{W}_{\theta}^{u,m_i}$.}

\begin{figure}[h!]
    \centering
    \includegraphics[scale=0.4]{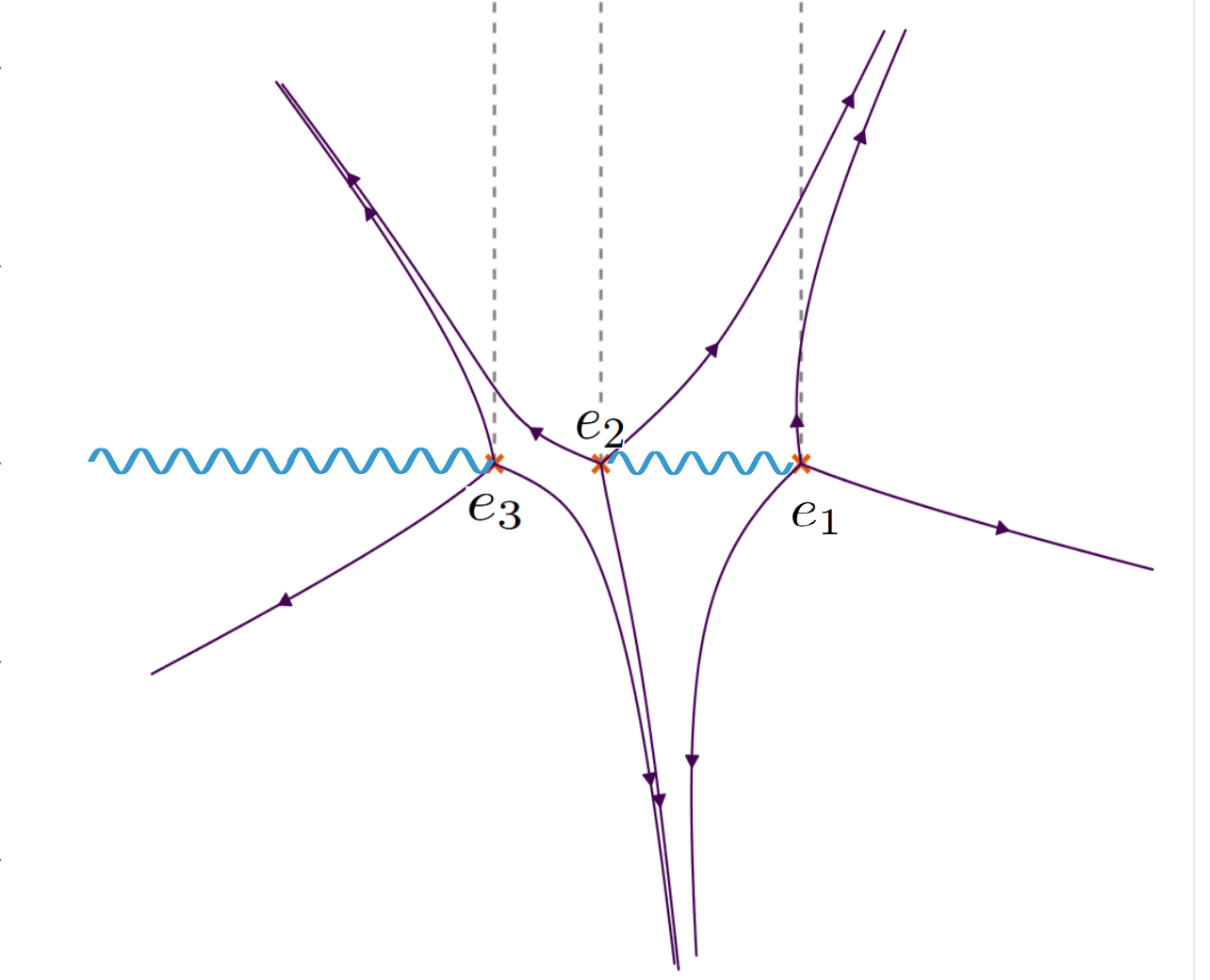}
    \caption{$\mathcal{W}^{u=1/2}_{\theta=\pi/3}$ for $\cH_0$. }
    \label{fig:H0SNpiov3}
\end{figure}

To study and plot the spectral networks we use the open source software \texttt{LOOM}\footnote{https://loom.ethz.ch/} developed in \cite{Longhi:2016rjt}. Let us take the simple example of the $\cH_0$ theory at $u=1/2$ and $c=2^{-2/3}$ (to make the form of the discriminant simple). At this value of $u$ the curve \eqref{eq:ADcurves} has 3 zeroes, $e_1,\,e_2,\,e_3$ aligned on the real $z$-axis depicted by red crosses in figure \ref{fig:H0SNpiov3}.
At a generic angle $\theta$ there are $3$ distinct trajectories emanating from each zero. For instance let us take $\theta= \frac{\pi}{3}$, we give the corresponding spectral network in figure \ref{fig:H0SNpiov3}. On the figure we have also placed the defining cut  (the wavy blue lines) of $\Sigma$ since it has two sheets, those cuts will be relevant for the definition of the BPS states\footnote{here we use the same conventions as in \cite{Iwaki:2019zeq,Iwaki:2023cek}}.

At very specific values $\theta_c$ of the angle $\theta$ one finds finite length trajectories i.e.~trajectories from $e_i$ to $e_j$ (note that one can have $i=j$). In that case there might exist a BPS state $\gamma$ such that $\arg(Z_\gamma)=\theta_c$. In this work we will be interested in two configurations leading to BPS states:\begin{itemize}
    \item Two finite trajectories overlapping but going in different directions give rise to a so called ``two-way'' street. This defines a \textit{saddle connection}.
    \item A one-parameter family of closed trajectories which does not contract onto a single singular point i.e.~bounded by finite trajectories. This defines a \textit{ring domain}.
\end{itemize}
Those configurations of trajectories correspond to a BPS state $\gamma$ whose cycle is given as follows \begin{itemize}
    \item  For a saddle connection, the cycle is the one encircling the two branch points by going in one sheet then the other, if the cuts are well placed the corresponding central charge will be \begin{equation}
        Z_{\gamma}=\oint_{\gamma}\lambda=2\int^{e_i}_{e_j}\lambda.
    \end{equation}
    \item For a ring domain, the cycle is obtained by lifting any closed
trajectory $\ell$ of the family to the two sheets, with opposite
orientations, $\gamma=\ell^{(1)}+\ell^{(2)}$. The corresponding central
charge is
\begin{equation}
    Z_{\gamma}=\oint_{\gamma}\lambda=2\oint_{\ell}\lambda .
\end{equation}
All closed trajectories of the family give the same cycle $\gamma$.
\end{itemize}

\begin{figure}[h!]
    \centering
    \includegraphics[scale=0.3]{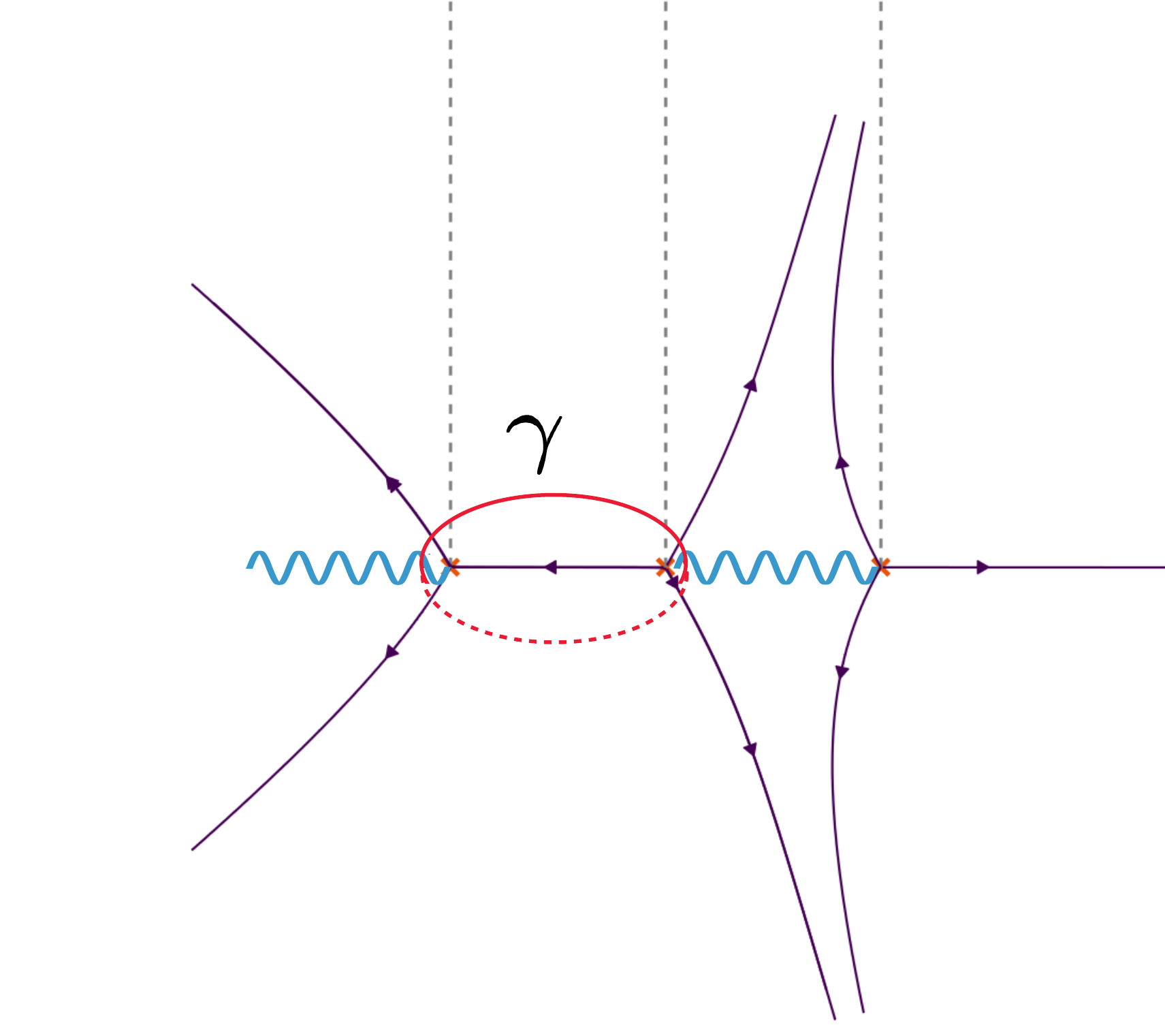}
    \caption{A saddle connection in $\mathcal{W}_0^{u=\frac{1}{2}}$ $\cH_0$ theory. }
    \label{fig:H0saddle}
\end{figure}

\begin{figure}[h!]
    \centering
    \includegraphics[scale=0.3]{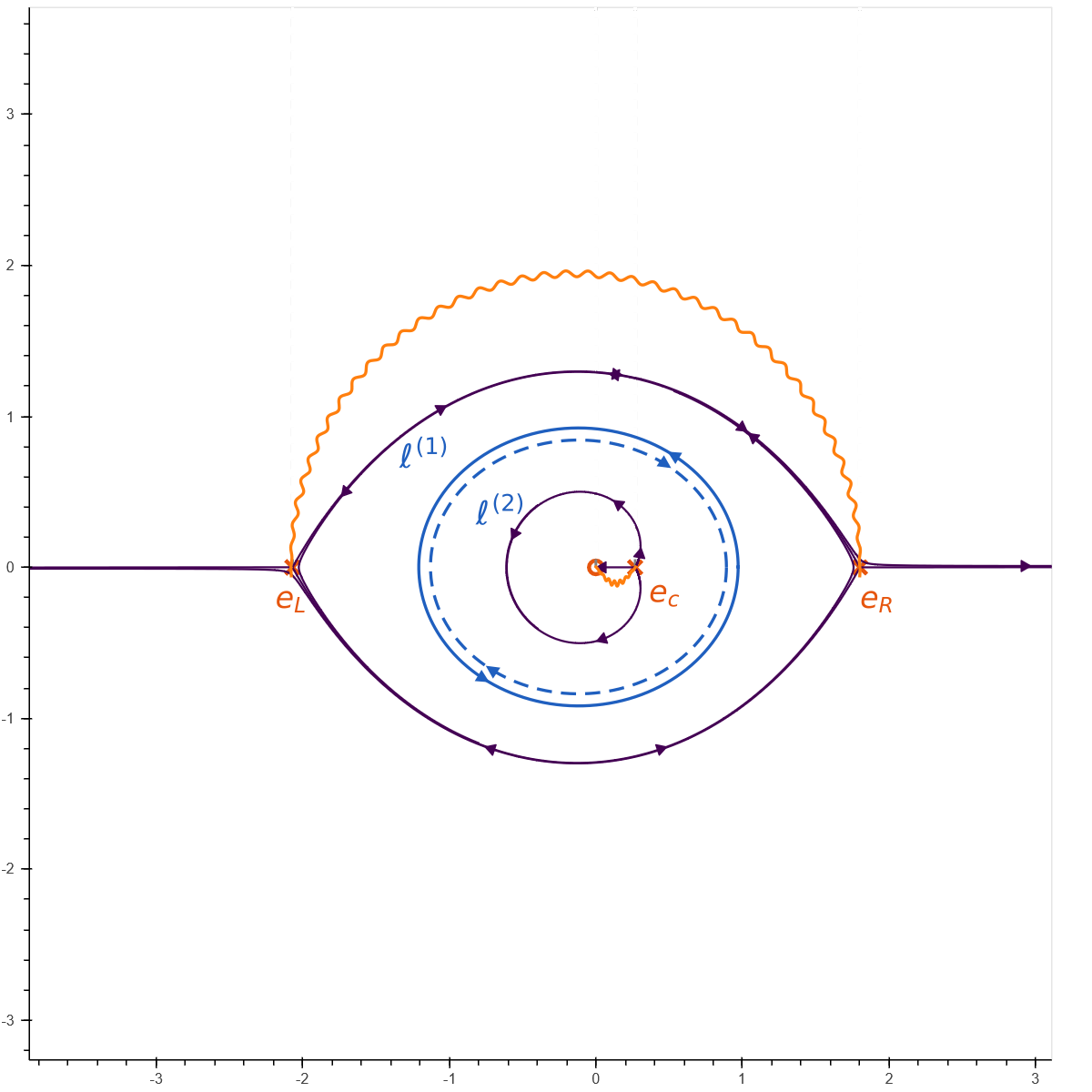}

    \caption{Left: The spectral network at $\theta=0$ for $N_f=1$ at weak coupling $u=2$. The wavy orange lines are the branch cuts, while the blue loops are the loops defining the cycle $\gamma_{\rm ring}$.}
    \label{fig:ringdomainNf=1}
\end{figure}

For the $\cH_0$ theory at $u=\frac{1}{2}$ a saddle connection occurs at $\theta_c=0$. We show the corresponding spectral network in figure \ref{fig:H0saddle} and with the definition of the cycle.
For SW $N_f=1$  at $\theta=0$ there is a  ring domain with two saddle connections as outer boundaries, we show it in figure \ref{fig:ringdomainNf=1}, the cycles $\ell^{(i)}$ will be any loop on sheet $(i)$ on the  region bounded by the two trajectories.  Note that the loop forming the inner boundary is the degenerate member of the
family of closed curves: its lift is homologous to $\ell^{(1)}+\ell^{(2)}$, so it
carries the same charge $\gamma_{\rm ring}$ and does not produce a new BPS state. The outer
boundary instead splits into two saddle connections between the distinct turning
points $e_L$ and $e_R$; each lifts to a separate cycle, giving two hypermultiplets
with the same charge $\gamma_{\rm saddle}$, whose sum is $\gamma_{\rm ring}$.

Finally the corresponding BPS states will have DT invariants as follows: \cite{Iwaki:2020efz,Iwaki:2021zif,Kidwai:2024vts} \begin{itemize}
    \item $\Omega(\gamma,u)=1$ for saddle connections connecting two turning points;
   \item $\Omega(\gamma,u)=2$ for saddle connections connecting one turning point and one one regular pole;
   \item $\Omega(\gamma,u)=4$ for saddle connections connecting two regular poles;
    \item $\Omega(\gamma,u)=-2$ for ring domains.
\end{itemize}
Note however that we might find numerous saddle trajectories at the same $\theta_c$. Because of the symmetry of the problem some of the saddle trajectories will correspond to equivalent $\gamma$, i.e.\ giving the same $Z_{\gamma}$; in that case the corresponding DT invariant will be the number of corresponding saddle trajectories.

Scanning all the values of $\theta$ one can thus hope to get the full BPS spectrum of the theory for  given $u$ and $m_i$. For the AD theories the spectrum is indeed finite and we can thus fully describe it using spectral networks as we show in section \ref{sec:ADborelplane}.  

\subsubsection{Kontsevich-Soibelman wall-crossing formula}

In the case of topological string on local Calabi-Yau threefolds such as local $\IP^2$ or local $\IF_0$, a different method can be used to calculate the full spectrum of DT invariants at any target position in the moduli space by exploiting the wall-crossing invariant of Kontsevich-Soibelman, which is constructed in the following manner.

The DT spectrum or the spectrum of BPS states has the property that they can be divided into BPS particles and anti-particles which are CPT duals of each other with opposite charges and more importantly one can find a basis $\{\gamma_i\}_{i=1,\ldots,r}$ of the charge lattice $\Gamma$ such that the charge of any BPS particle can be expressed as an integral linear combination of $\gamma_i$ with non-negative coefficients,
\begin{equation}
    \gamma_{\text{BPS}} = \sum_{i}n_i\gamma_i,\quad n_i\in \IZ_{\ge0}.
\end{equation}
Correspondingly, the central charges of a BPS particle also have a non-negative decomposition
\begin{equation}
    Z_{\gamma_{\text{BPS}}} = \sum_{i} n_i Z_{\gamma_i},\quad n_i \in \IZ_{\ge0}
\end{equation}
All the central charges of BPS particles thus lie in a half-plane $\IH_\phi$ for some $\phi$
\begin{equation}
    \IH_\phi = \{ Z\,|\, \Re(\re^{-\ri\phi}Z) > 0 \}.
\end{equation}

Next, define the twisted algebraic torus for the charge lattice $\Gamma$ with coordinates $X_\gamma$ for each $\gamma\in\Gamma$ which satisfy
\begin{equation}
    X_\gamma X_{\gamma'}= (-1)^{\vev{\gamma,\gamma'}}X_{\gamma+\gamma'}.
\end{equation}
Define furthermore the Kontsevich-Soibelman automorphism $\CK_\gamma$ for each charge $\gamma\in\Gamma$ by its action on the twisted algebraic torus,
\begin{equation}
    \CK_\gamma (X_\beta) = X_\beta (1-X_\gamma)^{\vev{\gamma,\beta}}.
\end{equation}
Then for the half-plane $\IH_\phi$
the Kontsevich-Soibelman wall-crossing invariant is defined to be
\begin{equation}
    \CU = \prod_{Z_\gamma(u)\in \IH_\phi}^{\curvearrowright} \CK_\gamma^{\Omega(\gamma)},
\end{equation}
which is the product of the KS automorphisms for all the BPS particles whose central charges are in the half-plane $\IH_\phi$ ordered by decreasing phases of $Z_\gamma$ from left to right.
When one moves in the moduli space, or more generally in the space of stability conditions where $Z_{\gamma_i}$ for each generator in the basis $\{\gamma_i\}_{i=1,\ldots,r}$ of $\Gamma$ can vary independently as complex variables, two types of wall-crossing may happen.
\begin{itemize}
    \item Wall-crossing of the first kind:\\[1ex]
    There are real co-dimensional one loci in the space of stability conditions known as the wall of marginal stability or stability wall, where the central charges of two BPS states align, i.e.
    \begin{equation}
        \Im (Z_{\gamma_{\text{BPS},1}}/Z_{\gamma_{\text{BPS},2}}) = 0.
    \end{equation}
    Across a stability wall, the ordering of \(\arg Z_{\gamma_i}\) for \(i=1,2\) is reversed, and what's more, these two BPS states may merge or decay, changing the spectrum of BPS states.
    According to the arguments of Kontsevich and Soibelman, the ordered product \(\mathcal{U}\) remains invariant, and what changes is its ordered factorization, rather than \(\CU\) itself.
    It is in this sense that \(\CU\) is a wall-crossing invariant.
    \item Wall-crossing of the second kind:
    \\[1ex]
    There are also co-dimensional one loci in the space of stability conditions, where the central charge of some BPS particle satisfies
    \begin{equation}
        \Re(\re^{-\ri\phi}Z_{\gamma}) = 0,
    \end{equation}
    so that it lies on the boundary of the half-plane $\IH_\phi$. These loci are called walls of the second kind.
    Across such a wall, the central charge $Z_{\gamma}$ of the BPS state exits the half-plane $\IH_\phi$ from one boundary, and the central charge $Z_{-\gamma}$ of the CPT dual BPS state with opposite charge enters across the other boundary at the same time.
    The departing BPS state must have either the highest phase or the lowest phase, and its associated Stokes automorphism $\CK_\gamma$ is at one end of the product $\CU$.
    After $Z_\gamma$ exits ($Z_{-\gamma}$ enters) the half-plane $\IH_\phi$, we need to remove the factor $\CK_\gamma$ from one end of the ordered product and insert the factor $\CK_{-\gamma}$ at the other end, which is realized by 
    \begin{equation}\label{eq:U-crossing}           
    \CU 
    \mapsto\mathcal{K}_\gamma^{-1}\mathcal{U}\mathcal{K}_{-\gamma}
        \quad \text{or} \quad         
        \CU 
        \mapsto\mathcal{K}_{-\gamma}\mathcal{U}\mathcal{K}_\gamma^{-1},
    \end{equation}
    depending on whether $Z_{\gamma}$ has the highest phase or the lowest phase.
    
    In addition, as it is at the boundary of the half-plane $\IH_\phi$, the charge of the departing BPS state is necessarily a basis element, say, $\gamma=\gamma_k$, and after its departure, a new basis has to be chosen, which is related to the old basis by the formula of quiver mutation
    \begin{equation}\label{eq:quiver-mutation}
        \gamma_i'=
        \begin{cases}
            -\gamma_k,\quad i=k,\\
            \gamma_i + [\vev{\gamma_k,\gamma_i}]_+\gamma_k,\quad i\neq k,
        \end{cases}
    \end{equation}
    with \([x]_+ = \text{max}(x,0)\).
\end{itemize}

Given the invariance of the KS ordered product across a stability wall, the BPS spectrum at any place in the moduli space can be calculated as follows. 
One first finds a special locus in the moduli space where the BPS spectrum is relatively simple.
In the case of topological string model on a local Calabi-Yau threefold, this is usually somewhere near the orbifold point where a quiver description can be written down.
The BPS spectrum can be either computed entirely or systematically with respect to the total degree \(d = \sum_i n_i\) of BPS states, so that one can construct the KS ordered product either completely or up to certain degree \(d\). 
One then finds a path from the special locus to the target point.
The path may cross several walls of the second kind, and one needs to change the KS ordered product by \eqref{eq:U-crossing} accordingly, and keep track of how the charge basis is changed at the same time. Finally, one extracts the BPS spectrum from the ordered product following the procedure detailed in \cite[App.~E]{Longhi:2016wtv}, using the charge basis at the target point, degree by degree.



\subsection{Topological string partition function from the holomorphic anomaly equation}\label{sec:HAE}

By coupling the gauge theory to a fixed gravi-photon background with strength $g_s$ one can compute the gravitational correction to the pre-potential $\cF_0$ in the form  of a free energy\begin{equation}
    \cF=\sum_{g\geq 0}\cF_g g_s^{2g-2}.
\end{equation}
The $\cF_g$ are called the topological string free energies associated with the curve. 
These free energies $\cF_g$ (when necessary we will call them  $\cF_g^{\rm HAE}$) can be calculated efficiently by the direct integration approach to the holomorphic anomaly equations that we will now describe 
for the seven theories.
Note that for gauge theories in principle one can also compute the $\cF_g$ by genus expansion of the Nekrasov partition function that we define in section \ref{sec:Nek}. 

For $g\geq 2$, $\cF_g$ can be written as polynomials in a propagator $S$ whose coefficients are rational functions of the masses and of the complex structure parameter $u$. From this point of view, $\cF_g$ is determined recursively by the $\cF_h$ with $h<g$ through the direct integration of the  Holomorphic Anomaly Equation (HAE) \cite{Bershadsky:1993ta,Bershadsky:1993cx,Huang:2006hq,Huang:2006si,Grimm:2007tm,Haghighat:2008gw,Huang:2009md,Krefl:2010fm,Huang:2011qx,Huang:2013yta,Fucito:2023txg}
\begin{equation}\label{eq:hae}
    \frac{\partial \cF_g}{\partial S}=\frac{1}{2}\left(D_u\partial_u \cF_{g-1}+\sum_{h=1}^{g-1}\partial_u \cF_h\,\partial_u\cF_{g-h}\right),
\end{equation}
where $S$ and $u$ are treated as independent variables and $D_u$ is the covariant derivative
\begin{equation}
    D_u=\partial_u-\Gamma_u,
\end{equation}
whose Christoffel symbol is related to the propagator by
\begin{equation}
    \Gamma_u=C_u\bigl(S-\mathfrak{s}(u)\bigr).
\end{equation}
Here $\mathfrak{s}(u)$ is a model-dependent rational function and $C_u$ is the Yukawa coupling,
\begin{equation}
    C_u=\left(\frac{\partial a}{\partial u}\right)^3 \frac{\partial^3 \cF_0}{\partial a^3}=2\pi\ii(\partial_u a\,\partial^2_u a_D-\partial_u a_D\,\partial_u^2 a ).
\end{equation}
The function $\mathfrak{s}$ is chosen so that the genus-one free energy takes the simple form \footnote{In general there should be a ``gauge choice'' of an ambiguous holomorphic function $\mathfrak{h}(u)$ on the right-hand side, which can be set to zero for rank-one models which have a single parameter.}
\begin{equation}\label{eq:F1}
    \partial_u \cF_1= \frac{1}{2}C_u S.
\end{equation}
To integrate \eqref{eq:hae}, one also needs the derivative of $S$ with respect to $u$, which is given by
\begin{equation}
    \partial_u S=C_u\bigl(S^2+2\mathfrak{s}(u)S+\mathfrak{f}(u)\bigr),
\end{equation}
where $\mathfrak{f}$ is another rational function of $u$. Explicit expressions for $C_u$, $\mathfrak{s}$ and $\mathfrak{f}$ are given in table \ref{tab:HAESW}  and table \ref{tab:HAEAD} for the values of $c$, $\Lambda$ and of the mass parameters we consider.

Since the right-hand side of \eqref{eq:hae} only involves the $\cF_h$ with $h<g$, knowing them as polynomials in $S$ allows one to integrate \eqref{eq:hae}, using $\partial_u \cF_1$ in \eqref{eq:F1} as the initial data, which gives
\begin{equation}\label{eq:Fg-int}
    \cF_g=P_g(S,u)+f_g(u),
\end{equation}
where
\begin{equation}
    P_g(S,u)=\int_0^S \mathrm{d}S'\,\Bigl(D_u\partial_u \cF_{g-1}+\sum_{h=1}^{g-1}\partial_u \cF_h\,\partial_u\cF_{g-h}\Bigr)\Big|_{S=S'},
\end{equation}
and $f_g(u)$, called the holomorphic ambiguity, is the $S$-independent part of $\cF_g$. It is not determined by the anomaly equation and must be fixed by additional conditions. Using modularity arguments and the behavior at large $u$, one can take $f_g$ to be a rational function of $u$ with poles only at the conifold points and with bounded degree \cite{Huang:2009md,Huang:2011qx,Krefl:2010fm,Huang:2006si,Fucito:2023txg}, so that only finitely many coefficients remain to be determined. We give the explicit ansatz for $f_g$ in table \ref{tab:HAEAD} and table \ref{tab:HAESW}.

To impose these conditions, one needs $S$ as an explicit function of $u$. This requires a choice of $A$- and $B$-cycles, i.e.\ a choice of frame (or polarization). Given the $A$-period $\nu(u)=\frac{1}{2\pi\ii}\oint_A \lambda$, the propagator is
\begin{equation}
    S(\nu)=\frac{1}{C_u}\frac{\partial^2_u\nu}{\partial_u \nu}-\mathfrak{s}(u),
\end{equation}
and we define the free energies in this frame as
\begin{equation}
    \cF_g(\nu)=\cF_g\bigl(S(\nu),u\bigr).
\end{equation}

The  defining curve of the geometry is singular at the conifold points, i.e.\ at the values $u_c$ of $u$ where a cycle shrinks to zero size. At the level of the periods, this means that some period $t_c$ vanishes at $u=u_c$. The free energies in the corresponding frame, i.e.\ evaluated at $S(t_c)$, are expected to satisfy the gap condition around $u=u_c$:
\begin{equation}\label{eq:gap}
    \cF_g(t_c)=n\,\frac{B_{2g}}{2g(2g-2)}\frac{1}{t_c^{2g-2}}+O(t_c^0),\qquad g\geq 2,
\end{equation}
where $n$ is a model-dependent integer. In other words, apart from the leading term, all poles in $t_c$ must vanish. In some cases the conifold points form orbits under a $\mathbb{Z}_k$ symmetry. The gap conditions within an orbit are then not independent: if the condition holds at one point of the orbit, it automatically holds at the others. This $\mathbb{Z}_k$ can be seen at the level of the vanishing periods: the symmetry $g \in \mathbb{Z}_k $ maps the periods vanishing at the conifold points $ u_c$ to the period vanishing at $g.u_c$. 

Expanding \eqref{eq:Fg-int} as a Laurent series in $t_c$ around each inequivalent conifold point and matching the coefficients with \eqref{eq:gap} gives linear equations for the unknown coefficients of $f_g(u)$. Together with the ansatz above, these conditions fix the holomorphic ambiguity completely.

\begin{table}[h!]
\centering
\footnotesize
\setlength{\tabcolsep}{4pt}
\renewcommand{\arraystretch}{1.7}
\begin{tabular}{lccccc}\toprule
  & $\cH_0$ & $\cH_1$ & $\cH_1$ & $\cH_2$ & $\cH_2$\\
  \midrule
  parameters
  & $c$ & $(c,m)$ & $(c,m)$ & $(c,\tilde m,m_-)$ & $(c,\tilde m,m_-)$\\
chosen values
& $-\tfrac{1}{2^{2/3}}$
& $\big(0,\tfrac{2}{3^{3/4}}\big)$
& $\big(\tfrac12,0\big)$
& $\big(0,0,\tfrac{\sqrt3}{2^{4/3}}\big)$
& $\big(\tfrac{3}{2^{2/3}},0,0\big)$\\
$C_u$
& $\dfrac{2}{u^2-1}$
& $\dfrac{3}{u^3-1}$
& $\dfrac{2}{u(u-1)}$
& $\dfrac{4u}{u^4-1}$
& $\dfrac{1}{u(u-1)}$\\
$\mathfrak s$
& $\dfrac{u}{6}$
& $\dfrac{u^2}{6}$
& $\dfrac{3u-1}{12}$
& $\dfrac{u^2}{6}$
& $\dfrac{4u-3}{6}$\\
$\mathfrak f$
& $\dfrac{7-3u^2}{144}$
& $\dfrac{9u-5u^4}{144}$
& $\dfrac{4+21u-9u^2}{576}$
& $\dfrac{7-3u^4}{144}$
& $\dfrac{9-8u}{36}$\\
$u_c\ (n)$
& $\pm1$
& $e^{2\pi i k/3}$
& $0,\ 1\,(2)$
& $i^k$
& $0\,(3),\ 1$\\
gaps
& $1$ & $1$ & $2$ & $1$ & $2$\\
$f_g$
& $C_u^{2g-2}\sum\limits_{k=0}^{2g-3} a_k u^k$
& $C_u^{2g-2}\sum\limits_{j=0}^{2g-2} a_j u^{3j}$
& $C_u^{2g-2}\sum\limits_{k=0}^{4g-5} a_k u^k$
& $C_u^{2g-2}u^{2-2g}\sum\limits_{j=0}^{2g-2} a_j u^{4j}$
& $C_u^{2g-2}\sum\limits_{k=0}^{4g-5} a_k u^k$\\
\bottomrule
\end{tabular}
\caption{Direct-integration data for $\cH_0$, $\cH_1$ and
  $\cH_2$. Each column corresponds to a particular choice of the
  parameters of the model, whose values are given in the row ``chosen
  values''. The row $u_c\,(n)$ gives the conifold points with their
  multiplicity $n$ in parentheses ($n=1$ when not specified); gaps is
  the number of independent gap conditions. At each conifold point
  $\cF_g\simeq n\,\frac{B_{2g}}{2g(2g-2)}\,t_c^{2-2g}$.}
\label{tab:HAEAD}
\end{table}

\begin{table}[ht]
\centering
\small
\setlength{\tabcolsep}{5pt}
\renewcommand{\arraystretch}{1.7}
\begin{tabular}{cccc}\toprule
& $N_f=1,\ \Lambda^6=-4$
& $N_f=2,\ \Lambda^2=2$
& $N_f=3,\ \Lambda^2=-2$\\ \midrule
$C_u$
& $\dfrac{3u}{u^3-1}$
& $\dfrac{4}{u^2-1}$
& $\dfrac{1}{u(u-1)}$\\ 
$\mathfrak s$
& $\dfrac{u}{6}$
& $\dfrac{u}{6}$
& $\dfrac{5u-4}{6}$\\ 
$\mathfrak f$
& $\dfrac{1}{36\,u}$
& $\dfrac{15+u^2}{576}$
& $\dfrac{16-19u+4u^2}{36}$\\ 
$u_c\ (n)$
& $e^{2\pi i k/3}\ (1)$
& $\pm1\ (2)$
& $0\ (4),\ 1\ (1)$\\ 
$(n_e,n_m)$
& $(k,1)$
& $(0,1),\ (1,1)$
& $(0,1),\ (1,-2)$\\ 
gap cond.
& $1$
& $1$
& $2$\\ 
$f_g$
& $C_u^{2g-2}u^{6-3g}\sum\limits_{n=0}^{2g-3} a_n u^{3n}$
& $C_u^{2g-2}u^{3-g}\sum\limits_{k=0}^{2g-3} a_k u^{2k}$
& $C_u^{2g-2}\sum\limits_{k=0}^{4g-5} a_k u^k$\\
\bottomrule
\end{tabular}
\caption{Direct-integration data for massless SU(2) with $N_f=1,2,3$: conifold points $u_c$
with multiplicity $n$, charges $(n_e,n_m)$ of the vanishing periods (in the same order as $u_c$),
number of independent gap conditions, and ansatz for $f_g$. At each conifold point
$\cF_g\simeq n\,\frac{B_{2g}}{2g(2g-2)}\,t_c^{2-2g}$, with $t_c\propto n_m a_D+n_e a$
(quark $n_e=1$, $W$ boson $n_e=2$).}
\label{tab:HAESW}
\end{table}

\paragraph{Local $\IF_0$}

The data for solving free energies $\CF_g$ from holomorphic anomaly equations for massless local $\IF_0$ are given in Tab.~\ref{tab:HAEF0} \cite{Aganagic:2002wv,Haghighat:2008gw,Drukker:2011zy,Marino:2023gxy}.
The model of local $\IF_0$ has two singular points where the free energies display gap-like asymptotic behavior. 
One is the conifold point located at $z = 1/16$, and it has no discrete symmetry.
The period that vanishes at the conifold point is
\begin{equation}
    t_c(z) = \frac{1}{2\mathrm{i}}\int_0^{\Delta(z)}
    \frac{{}_2F_1(\frac{1}{2},\frac{1}{2};1;y)}{1-y}\rd y.
\end{equation}
The other is the orbifold point\footnote{In other words, there is a conifold point superimposed on the orbifold point.} located at $1/z = 0$, which has a $\IZ_2$ symmetry.
The period that vanishes at the orbifold point is
\begin{equation}
    t_o(z) = \frac{1}{4\sqrt{z}}{}_3F_2\left(\frac{1}{2},\frac{1}{2},\frac{1}{2};1,\frac{3}{2};\frac{1}{16z}\right).
\end{equation}
When analytically continued to near the large radius point,
\begin{equation}
    t_c(z) = 2 t_D,
\end{equation}
and \cite{Closset:2021lhd}
\begin{equation}
    t_o(z) =t - 2\,t_D,
\end{equation}
and therefore the corresponding brane charges are in the massless limit 
\begin{equation}
    \gamma_c = (1,0,0),\quad \gamma_o = (-1,1,0),
\end{equation}
respectively.

\begin{table}[ht]
\centering
\small
\setlength{\tabcolsep}{5pt}
\renewcommand{\arraystretch}{1.5}
\begin{tabular}{cc}\toprule
& Local $\IF_0$\\ \midrule
$C_z$
& $-1/(z^3(1-16z))$\\ 
$\mathfrak s$
& $-\frac{2}{3}z^2(128z-7)$ \\
$\mathfrak f$
& $\frac{4}{9}z^4(256z^2-16z+1)$ \\
$z_c\ (n)$
& $1/16\ (1); \infty\ (2)$\\ 
$\gamma$
& $(1,0,0); (-1,1,0)$\\ 
gap cond.
& $2$\\ 
$f_g$
& $C_z^{2g-2}\sum\limits_{k=0}^{3g-3} a_k z^k$\\
\bottomrule
\end{tabular}
\caption{Direct-integration data for local $\IF_0$: conifold points $z_c$
with multiplicity $n$, brane charges $\gamma$ of the vanishing periods,
number of independent gap conditions, and ansatz for $f_g$.
}
\label{tab:HAEF0}
\end{table}

\subsection{Wave function  and dual partition function}\label{sec:qm}
One defines the topological string partition function $\cZ(\nu)$ as the exponential of the free energies
\begin{equation}
    \cZ(\nu)=\exp\Big(\sum_{g\geq0} \cF_g(\nu)\, g_s^{2g-2}\Big).
\end{equation}
$\cZ$ depends on a choice of A-cycle, but also on a choice of B-cycle through the genus 0 term. We abuse notation and only make the A-dependence explicit through $\nu$, leaving the B-dependence of $\cF_0$ implicit.

The topological string partition function transforms as a wave function under a change of symplectic frame \cite{Witten:1993ed,Aganagic:2006wq,Marino:2024tbx,Douaud:2026jum}.
More precisely, one can interpret $\cZ(\nu)$ as the bracket
\begin{equation}
    \cZ(\nu)=\braket{\nu}{Z},
\end{equation}
where $\bra{\nu}$ is an eigenbra of the operator $\hat{\nu}$,
\begin{equation}
    \bra{\nu}\hat{\nu}=\nu\bra{\nu},
\end{equation}
in the quantization of the phase space whose coordinates are the A-period $\nu$ and the B-period $\rho$. The quantum operators $\hat{\nu}$ and $\hat{\rho}$ satisfy the canonical commutation relation
\begin{equation}
    [\hat{\nu},\hat{\rho}]=-\frac{g_s^2}{2\pi\ii},
\end{equation}
so that, acting on bras, $\hat{\rho}$ is realised as a derivative,
\begin{equation}
    \bra{\nu}\hat{\rho}=\frac{g_s^2}{2\pi\ii}\,\partial_\nu\bra{\nu},
    \qquad\text{hence}\qquad
    \bra{\nu}\,\ee^{2\pi\ii\frac{\hat{\rho}}{g_s}}=\ee^{g_s\partial_\nu}\bra{\nu}=\bra{\nu+g_s}.
\end{equation}
On wave functions $\hat{\rho}$ thus acts as $\frac{g_s^2}{2\pi\ii}\partial_\nu$, and semiclassically $\rho=\frac{1}{2\pi\ii}\partial_\nu\cF_0$.

A different choice of A- and B-cycles, leading to new periods $(\nu',\rho')$ related to $(\nu,\rho)$ by a symplectic transformation $M$, lifts to a quantum transformation given by a unitary operator $U_M$. The eigenbras of the new A-period operator $\hat{\nu}'=U_M^{-1}\hat{\nu}\,U_M$ are
\begin{equation}
    \bra{\nu'}_M=\bra{\nu'}U_M,\qquad \bra{\nu'}_M\,\hat{\nu}'=\nu'\bra{\nu'}_M,
\end{equation}
and expanding them on the old eigenbras,
\begin{equation}
    \bra{\nu'}U_M=\int d\nu\; K_M(\nu',\nu)\,\bra{\nu},
\end{equation}
gives the transformation of the partition function
\begin{equation}
    \cZ(\nu')=\bra{\nu'}_M\ket{Z}=\int d\nu\; K_M(\nu',\nu)\, \cZ(\nu).
\end{equation}
From this point of view, a natural set of bras to consider are the common eigenbras of the commuting operators $\ee^{2\pi\ii\frac{\hat{\nu}}{g_s}}$ and $\ee^{2\pi\ii\frac{\hat{\rho}}{g_s}}$. One easily checks that they are of the form
\begin{equation}
    \bra{\nu,\rho}=\ee^{-\pi\ii\frac{\nu\rho}{g_s^2}}\sum_{n \in \mathbb{Z}}\ee^{-2\pi\ii n\frac{\rho}{g_s}}\bra{\nu +n g_s},
\end{equation}
with eigenvalues
\begin{equation}
    \bra{\nu,\rho}\,\ee^{2\pi\ii\frac{\hat{\nu}}{g_s}} = \ee^{2\pi\ii\frac{\nu}{g_s}}\bra{\nu,\rho},\qquad
    \bra{\nu,\rho}\,\ee^{2\pi\ii\frac{\hat{\rho}}{g_s}} = \ee^{2\pi\ii\frac{\rho}{g_s}}\bra{\nu,\rho},
\end{equation}
and quasi-periodicity
\begin{equation}
    \bra{\nu+g_s,\rho}=\ee^{\pi\ii\frac{\rho}{g_s}}\bra{\nu,\rho},\qquad
    \bra{\nu,\rho+g_s}=\ee^{-\pi\ii\frac{\nu}{g_s}}\bra{\nu,\rho}.
\end{equation}
One then defines the dual partition function $\cZ^D(\nu,\rho)$ simply
as \footnote{Earlier spectral-curve constructions use sums
    over fillings to define a non-perturbative partition function
    \cite{Eynard:2008ap}. The Fourier sum and its quantum-torus
    interpretation also extend to the refined topological string
    \cite{Alexandrov:2023refined}.}
\begin{equation}
    \cZ^D(\nu,\rho)=\braket{\nu,\rho}{Z}=\ee^{-\pi\ii\frac{\nu\rho}{g_s^2}}\sum_{n \in \mathbb{Z}}\ee^{-2\pi\ii n\frac{\rho}{g_s}}\,\cZ(\nu +n g_s).
    \label{eq:Zdual}
\end{equation}

\section{Resurgence of topological string theory and BPS spectrum}\label{sec:resurgence}
\subsection{Resurgence and numerical tools }\label{sec:resurgencetools}
\paragraph{Borel transform, Borel singularities and Stokes automorphism}
Resurgence is concerned with asymptotic series in a small parameter, here $g_s$. We consider formal series $\varphi=\sum_{n\geq 0} a_n g_s^{n+1}$ with zero radius of convergence, whose coefficients are at most factorially divergent, i.e.\ there exist $A,K>0$ such that
\begin{equation}
    \vert a_n \vert \leq K\, n!\, A^n,
    \label{eq:gevrey}
\end{equation}
this is the Gevrey-1 condition \cite{Sauzin}.

To study such a divergent series one considers its Borel transform
\begin{equation}
    \hat{\varphi}(\zeta)=\sum_{n\geq 0}\frac{a_n}{n!}\zeta^n .
\end{equation}
Condition \eqref{eq:gevrey} implies that $\hat{\varphi}$ converges for $|\zeta|<1/A$, so it can be analytically continued away from the origin. The continuation generically develops singularities and branch cuts. We assume they are of the form
\begin{equation}
    \hat{\varphi}(\omega+\xi)=-\frac{1}{2\pi\ii}\sum_{k=1}^{p_\omega}\frac{(-1)^{k-1}(k-1)!\,a_{-k}^{(\omega)}}{\xi^k}-\frac{1}{2\pi\ii}\log(\xi)\, \hat{\varphi}^{(\omega)}(\xi)+\text{(holomorphic at }\xi=0),
    \label{eq:srsing}
\end{equation}
where $\omega$ is a Borel singularity and $\hat{\varphi}^{(\omega)}$ is the Borel transform of a new series $\varphi^{(\omega)}=\sum_{n\geq 0}a_n^{(\omega)}g_s^{n+1}$. A singularity of the type \eqref{eq:srsing} is called simply ramified; we refer to the appendix of \cite{Douaud:2026qfo} for a rigorous definition.\footnote{The data $a_{-k}^{(\omega)}$, $\varphi^{(\omega)}$ depend on the path of analytic continuation when several singularities lie on the same ray. With the conventions below, they are obtained by continuing along the ray and passing to the left (above) of the intermediate singularities.}

To obtain a function whose asymptotic expansion around $g_s=0$ is $\varphi$, one considers the Borel resummation along the ray $C_{\theta}=\ee^{\ii\theta}\mathbb{R}_+$,
\begin{equation}
   s_{\theta}(\varphi)(g_s)= \int_{C_{\theta}}\hat{\varphi}(\zeta)\, \ee^{-\frac{\zeta}{g_s}}\,\mathrm{d}\zeta=\ee^{\ii\theta}\int_0^{\infty}\hat{\varphi}(t\ee^{\ii \theta})\,\ee^{-\frac{t\ee^{\ii\theta}}{g_s}}\,\mathrm{d}t,
\end{equation}
defined for $\mathrm{Re}(\ee^{\ii\theta}/g_s)>1/R$, provided $\hat\varphi$ grows at most exponentially $\sim \re^{|\zeta|/R}$ along $C_\theta$. Because $\hat{\varphi}$ has singularities, $s_{\theta}(\varphi)$ is ill-defined when $C_\theta$ contains one (a Stokes ray). The lateral resummations slightly above and below $\theta$ then differ by the discontinuity of $\hat{\varphi}$:
\begin{equation}
    s_{\theta^+}(\varphi)=s_{\theta^-}\left(\varphi +\sum_{\omega \in C_{\theta}}\ee^{-\frac{\omega}{g_s}}\left( \sum_{k=1}^{p_\omega}a_{-k}^{(\omega)}g_s^{-k+1}+\varphi^{(\omega)}\right)\right),
\end{equation}
where $s_{\theta^-}$ is extended to trans-series by $s_{\theta^-}\big(\ee^{-\omega/g_s}g_s^{m}\psi\big)=\ee^{-\omega/g_s}g_s^{m}\,s_{\theta^-}(\psi)$. Thus $s_{\theta^+}(\varphi)$ and $s_{\theta^-}(\varphi)$ differ by non-perturbative terms weighted by $\ee^{-\omega/g_s}$, with instanton action $\omega$.
Therefore each singular point of the Borel transform encodes a non-perturbative sector, and it can be uncovered either by studying local behavior of the Borel transform in the neighborhood of the singular point or by the discontinuity of the Borel resummation.

To keep track of these non-perturbative terms at the level of formal series, one defines the Stokes automorphism
\begin{equation}
    \mathfrak{S}_{\theta}=s_{\theta^-}^{-1}\circ s_{\theta^+},\qquad
    \mathfrak{S}_{\theta}(\varphi)=\varphi +\sum_{\omega \in C_{\theta}}\ee^{-\frac{\omega}{g_s}}\left( \sum_{k=1}^{p_\omega}a_{-k}^{(\omega)}g_s^{-k+1}+\varphi^{(\omega)}\right),
\end{equation}
 so that
\begin{equation}
    s_{\theta^+} \varphi = s_{\theta^-}\mathfrak{S}_{\theta} \varphi,
\end{equation}
which means that the ambiguity in the prescription of Borel resummation is compensated by the change of the trans-series coefficient.

\paragraph{Numerical tools}
Here we want to answer the question: \begin{center}
  Given $\varphi_N=\sum_{n=0}^Na_n g_s^{n+1}$ a truncation of $\varphi$ to order $N$, how can we approximate numerically the location of its Borel singularities $\omega$ and the Stokes automorphism $\mathfrak{S}_{\theta}(\varphi)$?
\end{center}
We give a short review of the numerical methods we use, and more details can be found in \cite{Douaud:2024khu,Douaud:2026qfo}.

Given such a truncation, a first step is to consider the Padé approximant of the truncated Borel transform $\hat{\varphi}_N=\sum_{n=0}^N\frac{a_n}{n!}\zeta^n$. The Padé approximant of a truncated series is a rational function whose Taylor expansion at order $N$ is the truncated series. More precisely $P(\hat{\varphi}_N)$ is given by \begin{equation}
    P(\hat{\varphi}_N)(\zeta)=\frac{P(\zeta)}{Q(\zeta)}
\end{equation}
where there is some freedom for the degrees of $P$ and $Q$, but in practice the optimal choice is the diagonal one: $\deg(Q)=\deg(P)=\lfloor N/2\rfloor$.

The magic of the Padé approximation is that if the series $\varphi$ has log-type singularities at some $\omega$, the zeros of $Q$ accumulate along the ray of direction $\omega$ starting at $\omega$. So plotting the zeros of $Q$ in the complex plane (the Borel plane) allows one to locate the singularities of $\hat{\varphi}$: at the tip of the lines of points. We show the Borel plane computed numerically for the truncation of $\log(1-x^2)=-\sum_{k=1}^N\frac{x^{2k}}{k}+ O(x^{2N+2})$, which consists of two lines starting at $1$ and $-1$ where the left-hand side is known as the Stokes discontinuity.

\begin{figure}[h!]
    \centering
    \includegraphics[scale=0.7]{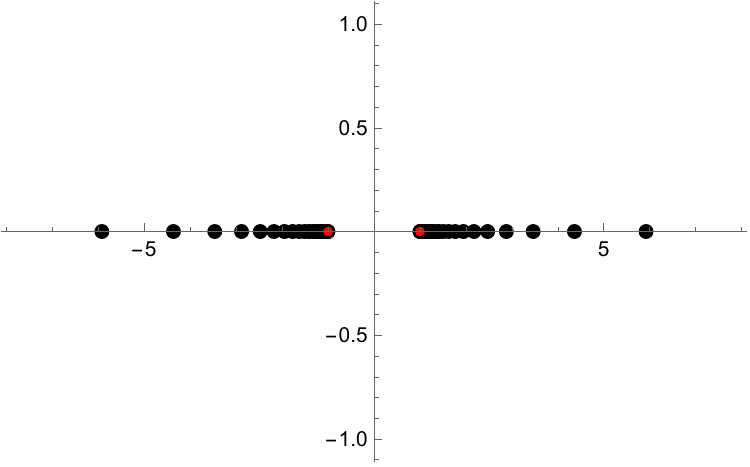}
    \caption{Black points: Poles of the Padé approximation of $\log(1-x^2)$ truncated at order $N=100$. Red points: $\pm 1$.}
    \label{fig:placeholder}
\end{figure}
To approximate the Stokes automorphism one considers the equation \begin{equation}
    (s_{\theta^+}-s_{\theta^-})(\varphi)=s_{\theta^-}\big((\mathfrak{S}_{\theta}-1)(\varphi)\big)
    \label{eq:stokesdisc}
\end{equation}
If one approximates $\hat{\varphi}$ by $P(\hat{\varphi}_N)(\zeta)$ in the definition of $s_{\theta^\pm}$, the Stokes discontinuity will simply capture the residues of $P(\hat{\varphi}_N)(\zeta)$ at its poles $p$, i.e. \begin{equation}
     (s_{\theta^+}-s_{\theta^-})(\varphi)\simeq -2\pi \ii \sum_{\arg(p) \simeq \theta }\text{Res}_p(P(\hat{\varphi}_N))\ee^{-\frac{p}{g_s}}.
\end{equation}
Taking $g_s$ to be very small we can drop the resummation of the right-hand side of \eqref{eq:stokesdisc} to get the approximation \begin{equation}
    (\mathfrak{S}_{\theta}-1)(\varphi)\simeq -2\pi \ii \sum_{\arg(p) \simeq \theta }\text{Res}_p(P(\hat{\varphi}_N))\ee^{-\frac{p}{g_s}}.
\end{equation}
The singularity closest to the origin is called the leading singularity. Numerically this will be the first one we probe. Other singularities can be hidden by the leading singularity.
If one has a guess for the value of the coefficients $a_{-k}^{(\omega)}$ controlling the singular behavior of $\varphi$ around $\omega$, one can try to remove the contribution of the singularity $\omega$ to uncover new singularities numerically. More precisely one can calculate (given some assumption at $\infty$) that each singularity $\omega$ contributes to the coefficient $a_n$ as \begin{equation}
    a_n \supset \frac{1}{2\pi\ii} \sum_{k=1}^p(n+k-1)!\frac{a^{(\omega)}_{-k}}{\omega^{n+k}}+\frac{n!}{2\pi\ii}\int_{C_{\theta_{\omega}^+}}\frac{\hat{\varphi}^{(\omega)}(\zeta)}{(\zeta +\omega)^{n+1}}\,d\zeta
\end{equation}
where $C_{\theta_{\omega}^+}$ is the ray of direction slightly above $\omega$. It leads to the large $n$ behavior of the  $a_n$
\begin{equation}
    \begin{aligned}
    a_n \sim&\sum_{\omega}\frac{1}{2\pi\ii}\sum_{k=-p}^{\infty}(n-k-1)!\,\frac{a^{(\omega)}_{k}}{\omega^{n-k}}\\
    =&\sum_{\omega}\frac{1}{2\pi\ii}\frac{(n+p-1)!}{\omega^{n+p}}\left(a^{(\omega)}_{-p}+\frac{\omega\, a^{(\omega)}_{-p+1}}{n+p-1}+\frac{\omega^2 a^{(\omega)}_{-p+2}}{(n+p-1)(n+p-2)}+\cdots\right),
    \end{aligned}
\end{equation}
We can approximate numerically this contribution by replacing $\hat{\varphi}^{(\omega)}$ by the Padé approximation of its truncation at some $N'$. Therefore one expects that the series with coefficients \begin{equation}
    a_n^{\text{red}}=a_n-\left(\frac{1}{2\pi\ii} \sum_{k=1}^p(n+k-1)!\frac{a^{(\omega)}_{-k}}{\omega^{n+k}}+\frac{n!}{2\pi\ii}\int_{C_{\theta_{\omega}^+}}\frac{P(\hat{\varphi}^{(\omega)}_{N'})(\zeta)}{(\zeta +\omega)^{n+1}}\,d\zeta\right)
\end{equation}
does not have a singularity located at $\omega$ in its Borel plane.

\subsection{The resurgence conjecture}\label{sec:resconj}

The tools of resurgence can apply to the topological string partition
function which famously behaves as $\cF_g\simeq (2g-2)!$, see
e.g.~\cite{Gross:1988ib,Shenker:1990uf}\footnote{In the local models of topological string studied here, this can be inferred from remodeling \cite{Bouchard:2007ys} and analysis from topological recursion \cite{Borot:2024lof}.}. We can legitimately ask what are the Borel singularities of $\hat{\cF}=\sum_{g\geq 2}\frac{\cF_g}{(2g-3)!}\zeta^{2g-3}$ and what are the corresponding Stokes automorphisms. 
This question has been studied in many works through analytical and
numerical arguments on many geometries: For the resolved
  conifold, early studies computed Stokes jumps from the Borel
  transform \cite{Pasquetti:2009stokes}, and these jumps were
  subsequently related to the Donaldson--Thomas invariants
  \cite{Alim:2021structures}. For local $\IP^2$ the trans-series structure was first investigated at the level of the holomorphic anomaly equations in \cite{Couso-Santamaria:2013rsa,Couso-Santamaria:2014iia}. This approach was re-examined through an operator formalism to get a closed and surprisingly simple form for the Stokes automorphism for any local geometry \cite{Gu:2022sqc}\footnote{See also \cite{Codesido:2017jwp} for an application of the operator formalism in quantum mechanics}.  This result was then extended to compact geometries in \cite{Gu:2023mgf}.  Those structural results enabled a deep exploration of the resurgence structure of topological string theory and its relation to DT invariants for local geometries 
\cite{Gu:2023wum,Gu:2022sqc,Marino:2024tbx,Marino:2024yme,Douaud:2026qfo}, and compact Calabi-Yau \cite{Douaud:2024khu,Gu:2023mgf}. 
All those works led to the following conjecture \cite{mm-s2019,Gu:2026yvx}, which we adapt for
the 4-d geometries\footnote{For clarity we take the masses to be zero,
  the non-zero masses result is recovered by setting $p\nu$ to
  $p \nu + k m$}:
\begin{itemize}
    \item  Borel singularities of the topological string partition function are proportional to integral periods of the geometry.  In the right normalization it gives  singularities $\omega_{\gamma}$  for a cycle $\gamma=p\gamma_A+q\gamma_B$\begin{equation}
        \omega_{\gamma}=\oint_{\gamma}\lambda=2\pi\ii(p\nu +q \nu_D).
    \end{equation}
    \item A cycle  $\gamma$ contributes to the Stokes automorphism in  the direction $\arg(\omega_{\gamma})$ via the operator $\mathfrak{S}_{\gamma}$ given by \begin{equation}
        \mathfrak{S}_{\gamma}\cZ(\nu)=\Phi_1^{\Omega(\gamma,u)}\left(-\frac{p \nu+q\frac{ g_s^2}{2\pi\ii}\partial_\nu}{g_s}\right)\cZ(\nu)
        \label{eq:stokesconjecture}
    \end{equation}
    with $\Phi_1$ the quantum di-logarithm \begin{equation}
        \Phi_1(w)
  = \exp\!\left( \frac{i}{2\pi}\,\mathrm{Li}_2\!\left(e^{2\pi i w}\right)
      - w \log\!\left(1 - e^{2\pi i w}\right) \right)=\exp\!\left( \frac{1}{2\pi i} \sum_{n=1}^{\infty} \frac{e^{2\pi i n w}}{n^{2}}
      \left( 2\pi i\, n w - 1 \right) \right)
    \end{equation}
    and $\Omega(\gamma,u)$ the corresponding BPS invariant at $u$. Away from walls of marginal stability only singularities of the form  $\ell\omega_{\gamma}$ for $\gamma$ primitive lie on the ray with direction $\arg(\omega_{\gamma})$. In that case the total Stokes automorphism across the Stokes ray passing through $\ell\omega_\gamma$ is simply the product (with no ordering problem since all the operators commute) of $\mathfrak{S}_{\ell\gamma}$ over all positive integers $\ell$.
\end{itemize}
This conjecture is natural from the point of view of string theory: we expect the non-perturbative effects (in $g_s$) of string theory to be controlled by the D-brane spectrum of the theory. A D-brane has  charge controlled by a cycle $\gamma$ of the homology groups of the background Calabi-Yau. We expect a D-brane to generate an instanton effect with strength $\oint_{\gamma}\Omega$: the periods of the holomorphic form $\Omega$  over the cycle. In the 4d limit this instanton effect is thus controlled by $\oint_{\gamma}\lambda$.

In numerical calculations we will work at the level of the free energy $\cF=\log(\cZ)$ and write \begin{equation}
    \mathfrak{S}_{\gamma}\cF= \cF+\frac{\mathrm{S}_{\gamma}}{2\pi\ii}\ee^{-\frac{\omega_{\gamma}}{g_s}}\cF^{(\gamma)}(g_s)+O(\ee^{-\frac{2\omega_{\gamma}}{g_s}}).
\end{equation}
where $\cF^{(\gamma)}$ is referred to as the one instanton correction (and plays the role of $ \sum_{k=1}^{p_\omega}a_{-k}^{(\omega)}g_s^{-k+1}+\varphi^{(\omega)}$ in the previous section) and is  given by  \cite{Gu:2022sqc,Gu:2023mgf,Douaud:2026qfo},
\begin{equation}
    \cF^{(\gamma)}=\ee^{\frac{\omega_{\gamma}}{g_s}}\times\cZ^{-1}\times (1+D_{\gamma})\ee^{-D_{\gamma}}\cZ,\quad D_{\gamma}=\frac{2\pi\ii p \nu}{g_s}+q g_s \partial_{\nu}.
\end{equation}
$\mathrm{S}_{\gamma}$ is referred to as the Stokes constant and should be equal to $\Omega(\gamma)$ if the conjecture holds.
For local $\IF_0$ we use slightly different normalization conventions. We will make those normalizations explicit in section~\ref{sec:localF0}.

Note that in \cite{Iwaki:2020efz,Iwaki:2021zif} the resurgence of the
topological free energy (as a solution to topological recursion) was compared
analytically with spectral networks for spectral curves of hypergeometric type.
The corresponding BPS structures are uncoupled, i.e.\ all BPS cycles have
vanishing mutual intersection pairing, so that they can simultaneously be taken
to be A-cycles in a suitably chosen frame. In this simple case, their results
imply that \eqref{eq:stokesconjecture} (with $q=0$) holds exactly. In this paper
we tackle curves whose BPS spectrum is coupled, thus extending the conclusions
of \cite{Iwaki:2020efz,Iwaki:2021zif} to a richer setting.

\subsection{Re-deriving $\mathfrak{S} \cZ^D(\nu,\rho)$ using quantum mechanics}\label{sec:stokesZD}

We are now interested in the action of the Stokes automorphism on the
dual partition function $\cZ^D(\nu,\rho)$. This can be computed by
assuming that the Stokes automorphism commutes with the sum over $n$
and with the shift of $\nu$ in the definition of $\cZ^D$
\eqref{eq:Zdual}, as was done in \cite{Iwaki:2023cek}. Here we propose
to re-derive it from a quantum mechanical point of view. Note that a
similar calculation was carried out in the context of studying the
action of symplectomorphism in \cite{Alexandrov:2015xir}. Since
$\bra{\nu}\hat{\nu}=\nu\bra{\nu}$ and
$\bra{\nu}\hat{\rho}=\frac{g_s^2}{2\pi\ii}\partial_\nu\bra{\nu}$, the
Stokes automorphism \eqref{eq:stokesconjecture} can be written as a
quantum operator,
\begin{equation}
  \mS_{\gamma}\cZ(\nu)=\bra{\nu}\hat{\mS}_{\gamma}\ket{Z}=
  \bra{\nu}\Phi_1^{\Omega(\gamma)}\big(\hat{x}_\gamma\big)\ket{Z},\qquad
    \hat{x}_\gamma=-\frac{p\hat{\nu}+q\hat{\rho}}{g_s}.
\end{equation}
The statement that the Stokes automorphism commutes with the sum and the shift then translates into
\begin{equation}
    \mS_{\gamma}\cZ^D(\nu,\rho)=\bra{\nu,\rho}\hat{\mS}_{\gamma}\ket{Z}=\bra{\nu,\rho}\Phi_1^{\Omega(\gamma)}\big(\hat{x}_\gamma\big)\ket{Z}.
\end{equation}
So we are left to study the action of the operator
\begin{equation}
    \Phi_1^{\Omega(\gamma)}\big(\hat{x}_\gamma\big)=\exp\!\left( \Omega(\gamma)\frac{\ii}{2\pi}\,\mathrm{Li}_2\!\left(\ee^{2\pi\ii\hat{x}_\gamma}\right)
      - \Omega(\gamma)\,\hat{x}_\gamma \log\!\left(1 - \ee^{2\pi\ii\hat{x}_\gamma}\right) \right)
    \label{eq:Phiop}
\end{equation}
on the bra $\bra{\nu,\rho}$, on which operators act from the right.

First, since $\bra{\nu,\rho}$ is a common eigenbra of $\ee^{2\pi\ii\frac{\hat{\nu}}{g_s}}$ and $\ee^{2\pi\ii\frac{\hat{\rho}}{g_s}}$, it is also an eigenbra of $\ee^{2\pi\ii\hat{x}_\gamma}$. Since $[-2\pi\ii p\hat{\nu}/g_s,\,-2\pi\ii q\hat{\rho}/g_s]=-2\pi\ii pq$, the BCH formula gives $\ee^{2\pi\ii\hat{x}_\gamma}=(-1)^{pq}\,\ee^{-2\pi\ii p\frac{\hat{\nu}}{g_s}}\ee^{-2\pi\ii q\frac{\hat{\rho}}{g_s}}$, so that
\begin{equation}
    \bra{\nu,\rho}\,\ee^{2\pi\ii\hat{x}_\gamma}=X_{\gamma}\bra{\nu,\rho},\qquad
    X_{\gamma}=\sigma(\gamma)\,\ee^{-2\pi\ii\frac{p\nu+q\rho}{g_s}},\qquad \sigma(\gamma)=(-1)^{pq},
\end{equation}
where $\sigma(\gamma)$ is the usual quadratic refinement (see e.g.\ \cite{Gaiotto:2010okc}).
The $\mathrm{Li}_2$ term in \eqref{eq:Phiop} acting on $\bra{\nu,\rho}$ therefore just becomes multiplication by $\exp\big(\Omega(\gamma)\frac{\ii}{2\pi}\mathrm{Li}_2(X_{\gamma})\big)$. The second term,
\begin{equation}
    \exp\!\left(- \Omega(\gamma)\,\hat{x}_\gamma \log\!\left(1 - \ee^{2\pi\ii\hat{x}_\gamma}\right) \right),
\end{equation}
requires a bit more work. A simple calculation from the definition of $\bra{\nu,\rho}$ gives
\begin{align}
    \bra{\nu,\rho}\,\hat{\nu}&=\left(\frac{1}{2}\nu-\frac{g_s^2}{2\pi\ii}\,\partial_\rho\right)\bra{\nu,\rho},\\
    \bra{\nu,\rho}\,\hat{\rho}&=\left(\frac{1}{2}\rho+\frac{g_s^2}{2\pi\ii}\,\partial_\nu\right)\bra{\nu,\rho}.
\end{align}
Since operators act on bras from the right, products are represented in the same order, $\bra{\nu,\rho}\hat{A}\hat{B}=D_AD_B\bra{\nu,\rho}$, and indeed the two differential operators above have commutator $-\frac{g_s^2}{2\pi\ii}$. Hence
\begin{equation}
    \bra{\nu,\rho}\,\hat{x}_\gamma=\left(-\frac{p\nu+q\rho}{2g_s}+\frac{g_s}{2\pi\ii}\big(p\,\partial_\rho-q\,\partial_\nu\big)\right)\bra{\nu,\rho},
\end{equation}
and, since $p\,\partial_\rho-q\,\partial_\nu$ annihilates $X_\gamma$,
\begin{multline}
    \bra{\nu,\rho}\exp\!\left(- \Omega(\gamma)\,\hat{x}_\gamma \log\!\left(1 - \ee^{2\pi\ii\hat{x}_\gamma}\right) \right)\\
    =\exp\!\Big(-\Omega(\gamma)\log(1-X_{\gamma})\Big(\frac{g_s}{2\pi\ii}\big(p\,\partial_\rho-q\,\partial_\nu\big)-\frac{1}{2g_s}(p\nu+q\rho)\Big)\Big)\bra{\nu,\rho}.
\end{multline}
Then, using that $p\,\partial_\rho-q\,\partial_\nu$ commutes with $-\frac{1}{2g_s}(p\nu+q\rho)=\frac{1}{4\pi\ii}\log(\sigma(\gamma)^{-1}X_{\gamma})$, and that the first term generates a translation in the direction $(q,-p)$, we get
\begin{equation}
    \bra{\nu,\rho}\,\hat{\mS}_{\gamma}=
    \exp\!\Big(\Omega(\gamma)\frac{\ii}{2\pi}\Big(\mathrm{Li}_2(X_{\gamma})+\frac{1}{2}\log(\sigma(\gamma)^{-1}X_{\gamma})\log(1-X_{\gamma})\Big)\Big)\,
    \bra{\nu+q\,\delta_\gamma,\;\rho-p\,\delta_\gamma},
\end{equation}
with
\begin{equation}
    \delta_\gamma=g_s\frac{\Omega(\gamma)}{2\pi\ii}\log(1-X_{\gamma}).
\end{equation}
Note that $X_\gamma$ is invariant under this shift. Pairing with $\ket{Z}$ we directly obtain
\begin{align}
    \mS_{\gamma}\cZ^D(\nu,\rho)=&\exp\!\Big(\Omega(\gamma)\frac{\ii}{2\pi}\Big(\mathrm{Li}_2(X_{\gamma})+\frac{1}{2}\log(\sigma(\gamma)^{-1}X_{\gamma})\log(1-X_{\gamma})\Big)\Big)\,\times \\
    &\cZ^D\Big(\nu+g_s\frac{\Omega(\gamma)}{2\pi\ii}\,q\log(1-X_{\gamma}),\;\rho-g_s\frac{\Omega(\gamma)}{2\pi\ii}\,p\log(1-X_{\gamma})\Big),
    \label{eq:stokesdual}
\end{align}
which reproduces the result of \cite{Iwaki:2023cek}.

\section{Stokes automorphism from isomonodromic system}\label{sec:isostokes}

\subsection{The Painlevé/topological string correspondence}\label{sec:painlevé}

The Painlevé equations are nonlinear second-order ordinary differential equations in a variable $t$ of the form
\begin{equation}
    \frac{d^2q}{dt^2}=F\left(q,\frac{dq}{dt};t,\{x^i\}\right),
\end{equation}
where $F$ is rational in $q$ and $\frac{dq}{dt}$, and $\{x^i\}$ is a set of additional parameters. Since the equation is of second order, its general solution depends on two integration constants.

Being rational is, however, not what makes these equations special. The solutions of a generic nonlinear ODE have \emph{movable} singularities, i.e.\ singularities whose position depends on the initial conditions, and these can be branch points or essential singularities, which makes the solutions very hard to define globally. The Painlevé equations are singled out by the \emph{Painlevé property}: the only movable singularities of their solutions are poles. Painlevé and his collaborators showed that, up to changes of variables, there are only finitely many second-order equations with this property whose solutions cannot be expressed in terms of previously known functions. In the presentation we use there are ten of them, denoted
PI, PII$_{\text{JM}}$, PII$_{\text{FN}}$, PIII$_1$, PIII$_2$, PIII$_3$, PIV, PV$_{\text{deg}}$, PV and PVI.
Their solutions, the \emph{Painlevé transcendents}, can be thought of as nonlinear analogues of classical special functions.

The subscripts deserve a comment. JM and FN refer to two different formulations of PII, due to Jimbo--Miwa and Flaschka--Newell respectively, which differ by the associated linear system (see Section~\ref{sec:iso}). The three versions of PIII are also denoted PIII$^{D_6}$, PIII$^{D_7}$ and PIII$^{D_8}$, after the type of their space of initial conditions in Sakai's classification \cite{MR1882403}. The ten equations are related by a \emph{coalescence} procedure: starting from PVI, merging singular points of the associated linear system and taking suitable limits of the parameters $x^i$ produces the other equations, all the way down to PI.  The Painlevé equations have been extensively studied and play an important role in mathematics; for a summary of their history and applications, see \cite{Bonelli:2016qwg} and references therein.

\paragraph{Hamiltonian formulation and $\tau$-function.}
Each Painlevé equation is equivalent to a pair of Hamilton equations
\begin{align}
    \frac{dq}{dt}&=\frac{\partial H}{\partial p}, \\
    \frac{dp}{dt}&=-\frac{\partial H}{\partial q},
\end{align}
where the Hamiltonian $H(q,p,t)$ is rational in $q$, $p$ and $t$. Note that $H$ depends explicitly on $t$: the system is non-autonomous, so that along a solution $\frac{dH}{dt}=\frac{\partial H}{\partial t}\neq 0$ and $H$ is \emph{not} conserved.

The simplest example is PI, which has no additional parameters $x^i$ (it sits at the bottom of the coalescence scheme). Its Hamiltonian is
\begin{equation}
    H_{\text{I}}=\frac{p^2}{2}-2q^3-tq,
\end{equation}
and Hamilton's equations give $\frac{dq}{dt}=p$ and $\frac{dp}{dt}=6q^2+t$, that is
\begin{equation}
    \frac{d^2q}{dt^2}=6q^2+t.
\end{equation}

\paragraph{The $\tau$-function.}
To make the link with the dual topological string partition function, one defines the $\tau$-function via \cite{Bonelli:2016qwg}
\begin{equation}
    \frac{d}{dt}\ln\tau=H(q(t),p(t),t).
    \label{eq:tau}
\end{equation}
Since $H$ is not conserved, $\ln\tau$ is a non-trivial function of $t$. This definition holds for all the equations except PV, which requires a slight modification described in Appendix~A of \cite{Bonelli:2016qwg}. Note also that \eqref{eq:tau} only fixes $\tau$ up to a multiplicative constant independent of $t$; this ambiguity will be  hidden in the equations in the $\propto$ symbol.

\paragraph{Integration constants and the parameter $g_s$.}
The $\tau$-function is an explicit function of $t$ and of the $x^i$. Solving the Painlevé equation requires, in addition, specifying two integration constants $a_1$ and $a_2$, so that $\tau$ also depends on them. As we will see in Section~\ref{sec:iso}, a natural choice for $a_1$ and $a_2$ is provided by the monodromy data of an associated linear problem.

To solve the Painlevé equations perturbatively, one introduces an expansion parameter $g_s$. It can be absorbed by simultaneously rescaling $t$, $a_1$, $a_2$ and the $x^i$, so one may wonder why it is introduced at all. The reason is that $g_s$ plays the role of a Planck constant $\hbar$: the small-$g_s$ expansion is a semiclassical (WKB) expansion, which on the topological string side matches the genus expansion
\begin{equation}
    \ln \cZ=\sum_{g\geq 0} g_s^{2g-2}\cF_g .
\end{equation}
Moreover, at $g_s=0$ the linear problem associated with the Painlevé equation degenerates to a classical curve, which will be identified with the curve $Q$ of the corresponding geometry. From now on we therefore work with the $\tau$-function $\tau(a_1,a_2,t,\{x^i\},g_s)$.

\paragraph{The correspondence.}
As explained in detail in \cite{Bonelli:2016qwg}, topological string
theory on the geometries discussed above is intimately linked to the
Painlevé equations. The first instance of this link was found in
\cite{Gamayun:2012ma}, where it was shown that the $\tau$-function of
Painlevé VI can be written as a discrete Fourier series of $c=1$ Virasoro
conformal blocks or, equivalently through the AGT
  correspondence \cite{Alday:2009aq}, of Nekrasov partition function
of the four-dimensional $\mathcal{N}=2$ $SU(2)$ gauge theory with four
flavours, which in turn are identified with topological string partition function by geometric engineering \cite{Katz:1996fh}. This result was then extended to the other Painlevé
equations in \cite{Bonelli:2016qwg,Gamayun:2013auu}.  The
correspondence states that the $\tau$-function is proportional to the
dual topological string partition function:
\begin{equation}
    \tau(a_1,a_2,t,\{x^i\},g_s)\propto \cZ^D\left(\nu=a_1,\, \rho=a_2,\, \Lambda (c)\propto t,\, \{m_i\}=\{x^i\}\right).
    \label{eq:tauZD}
\end{equation}
Recall that the dual partition function is a discrete Fourier transform of the partition function $\cZ$ in the variable $\nu$,
\begin{equation}
    \cZ^D(\nu,\rho,\Lambda,\{m_i\})=\ee^{-\ii \pi \frac{\nu \rho}{g_s^2}}\sum_{n\in\mathbb{Z}}\ee^{-2\pi \ii n\rho/g_s}\,\cZ(\nu+n g_s,\Lambda,\{m_i\}),
\end{equation}
so that $\rho$ is the variable conjugate to $\nu$. 
 This structure, in which $\nu$ and $\rho$ play symmetric roles, will reappear in Section~\ref{sec:iso}, where both turn out to be monodromy parameters. The Painlevé equations which relate to the realization of  the curves we discussed in section \ref{sec:geometries} are given in table \ref{tab:thvspain}
\begin{table}[h!]
    \centering
    \begin{tabular}{cccccccc}\toprule
        Theory & $\cH_0$&$\cH_1$&$\cH_2$&$N_f=0$ &$N_f=1$&$N_f=2$&$N_f=3$\\ \midrule
        Painlevé equation &  I&II$_{JM}$&IV&III$_3$&III$_2$&III$_1$&V\\
        \bottomrule
    \end{tabular}
    \caption{Correspondence between Painlevé equations and the gauge theories we study. }
    \label{tab:thvspain}
\end{table}

Let us be more precise about the meaning of the proportionality sign in \eqref{eq:tauZD}. Since $\tau$ is only defined up to a $t$-independent factor, \eqref{eq:tauZD} should be understood as an equality up to a normalisation that does not depend on $t$, but may depend on $a_1$, $a_2$, the $x^i$ and $g_s$ (and, depending on conventions, up to elementary $t$-dependent prefactors). 
The non-trivial content of the correspondence is that the \emph{full} $t$-dependence of $\tau$, to all orders in $g_s$ and including all instanton corrections in $\Lambda$, is captured by $\cZ^D$. Equivalently, combining \eqref{eq:tau} and \eqref{eq:tauZD}, the Painlevé Hamiltonian evaluated on a solution is computed by the logarithmic derivative of the dual partition function.

\subsection{Painlevé equations from isomonodromic deformations}\label{sec:iso}

The correspondence is best understood by viewing the Painlevé equations as isomonodromic deformation equations. A linear ODE in $x$ with singular points has monodromy (and, at irregular singularities, Stokes) data. If its coefficients also depend on a parameter $t$, requiring these data to stay fixed as $t$ varies forces the coefficients to obey a nonlinear ODE in $t$; for $2\times 2$ systems with the appropriate singularity structure, these are precisely the Painlevé equations \cite{Bonelli:2016qwg, Coman:2018uwk, Coman:2020qgf}.

Concretely, consider the linear system for $\psi\in GL(2,\mathbb{C})$
\begin{equation}
    g_s\,\partial_x\psi=A\,\psi, \qquad g_s\,\partial_t\psi=B\,\psi,
\label{eq:iso}
\end{equation}
where $A,B\in\mathfrak{sl}_2(\IC)$ depend on $x$, $t$ and on $q(g_s,t)$, $p(g_s,t)$. The explicit matrices are given in \cite{Bonelli:2016qwg}; for Painlevé I one has
\begin{equation}
A = \begin{pmatrix}
-p & x^2 + q\,x + q^2 + \tfrac{t}{2} \\
4\,(x-q) & p
\end{pmatrix}, \qquad
B = \begin{pmatrix}
0 & \tfrac{x}{2} + q \\
2 & 0
\end{pmatrix}.
\end{equation}
The first equation is the linear problem whose monodromy data we preserve; the second says that varying $t$ leaves them unchanged. Compatibility of the two gives the zero-curvature condition
\begin{equation}
    g_s\,\partial_t A-g_s\,\partial_x B+[A,B]=0,
\end{equation}
which is equivalent to the Hamilton equations above (for Painlevé I: $g_s\dot q=p$, $g_s\dot p=6q^2+t$, i.e.\ $g_s^2\ddot q=6q^2+t$). In this framework the $\tau$-function also has a natural definition, due to Jimbo, Miwa and Ueno \cite{Jimbo:1981tov},
in terms of the residues of $A$ at its singular points; it coincides (up to normalisation) with the $\tau$-function defined by \eqref{eq:tau}.

\paragraph{Construction via topological recursion.}
Building on \cite{Iwaki:2019zeq}, it was shown in \cite{Marchal:2019bia}\footnote{See also \cite{Eynard:2021sxg,Bouchard:2016obz,Eynard:2023fil}.} that topological recursion constructs a solution 
\begin{equation}
    \psi=\begin{pmatrix}
        \hat{\Psi}_+ & \hat{\Psi}_-\\
        \Psi_+ & \Psi_-
    \end{pmatrix}
\end{equation}
of \eqref{eq:iso} whose $\tau$-function is proportional to the dual partition function $\cZ^D$. Its two columns are independent solutions, labeled by the sheet of the spectral curve. The first row is not independent: the lower row of the equation \eqref{eq:iso} expresses $\hat\Psi_\pm$ in terms of $\Psi_\pm$. 
Eliminating $\hat\Psi_\pm$ yields the quantum curve
\begin{equation}
    \left[g_s^2\partial_x^2-\phi_{g_s}+O(g_s)\right]\Psi_{\pm}=0, \label{eq:qcurve}
\end{equation}
where
\begin{equation}
    \phi_{g_s}=Q\big(x,\,\Lambda \propto t,\,\{m^i\},\, u=H(q,p,t,g_s)\big),
\end{equation}
i.e.\ the classical curve with the Coulomb branch parameter $u$ replaced by the Painlevé Hamiltonian. The $O(g_s)$ terms have a pole at the apparent singularity $x=q$. For Painlevé I the quantum curve reads explicitly
\begin{equation}
    \left[g_s^2\,\partial_x^2-\big(4x^3+2t\,x+2H\big)-\frac{g_s^2}{x-q}\,\partial_x+\frac{g_s\,p}{x-q}\right]\Psi_\pm=0,
    \label{eq:qcurve-PI}
\end{equation}
with
\begin{equation}
    H=\frac{p^2}{2}-2q^3-t\,q=g_s^2\,\partial_t\log\cZ^D.
\end{equation}

Thus $\phi_{g_s}$ has the form of $Q$ for any $g_s$; the content of the classical limit is that $H\to u$. Indeed, $\tau\propto\cZ^D$ gives $\log\tau\simeq \cF_0/g_s^2$, and with $\partial_t\cF_0=u$ (the analogue of Matone's relation) one finds $H=u+O(g_s)$. At leading order the WKB solutions are $\Psi_{\pm}\sim \exp\big(\pm\frac{1}{g_s}\int^x y\,dx'\big)$ with $y^2=Q$, so $\Psi_\pm$ correspond to the two sheets of the curve.

\paragraph{Monodromies and the parameters $\nu$, $\rho$.}
In all cases considered here, $y^2=Q$ has genus one, with cycles $\gamma_A$, $\gamma_B$. The parameters $\nu$ and $\rho$ are the monodromies of $\Psi_{\pm}$ along these cycles:
\begin{equation}
\begin{aligned}
    \Psi_{\pm}(g_s,t, M_A\cdot x;\nu,\rho)&=\ee^{\pm\frac{2\pi\ii\nu}{g_s}}\,\Psi_{\pm}(g_s,t,x;\nu,\rho), \\
    \Psi_{\pm}(g_s,t, M_B\cdot x;\nu,\rho)&=\ee^{\pm\frac{2\pi\ii\rho}{g_s}}\,\Psi_{\pm}(g_s,t,x;\nu,\rho).
    \label{eq:monodromy}
\end{aligned}
\end{equation}
For the autonomous equation $[g_s^2\partial_x^2-Q]\Psi=0$, these factors would be Voros symbols, i.e.\ $g_s$-series depending on $u$ and $t$. Adding the terms of \eqref{eq:qcurve} that depend on $q(t,g_s)$, $p(t,g_s)$ and $g_s$ (through $u=H$ and the $O(g_s)$ part) modifies the WKB recursion order by order in $g_s$, in such a way that the monodromies of the full formal solution are fixed: the equation becomes isomonodromic, and the Voros symbols are replaced by the constants in \eqref{eq:monodromy}. For this to hold, the new terms cannot be arbitrary: $q$ and $p$ must satisfy the Painlevé equations and, by construction, $\cZ^D$ is then the corresponding $\tau$-function.

This closes the logic of the correspondence. A second-order ODE has two integration constants, a genus-one curve has two cycles, and $\cZ^D$ depends on two variables. These are the same data: the integration constants $(a_1,a_2)$ of the Painlevé equation label the monodromies of the linear system along the $A$- and $B$-cycles, which are in turn the variables $(\nu,\rho)$ of $\cZ^D$.

\subsection{A heuristic derivation of the Stokes automorphism}\label{sec:stokesfromiso}

\paragraph{Getting almost the Stokes automorphism}

\begin{figure}[h!]
    \centering
    \includegraphics[scale=0.3]{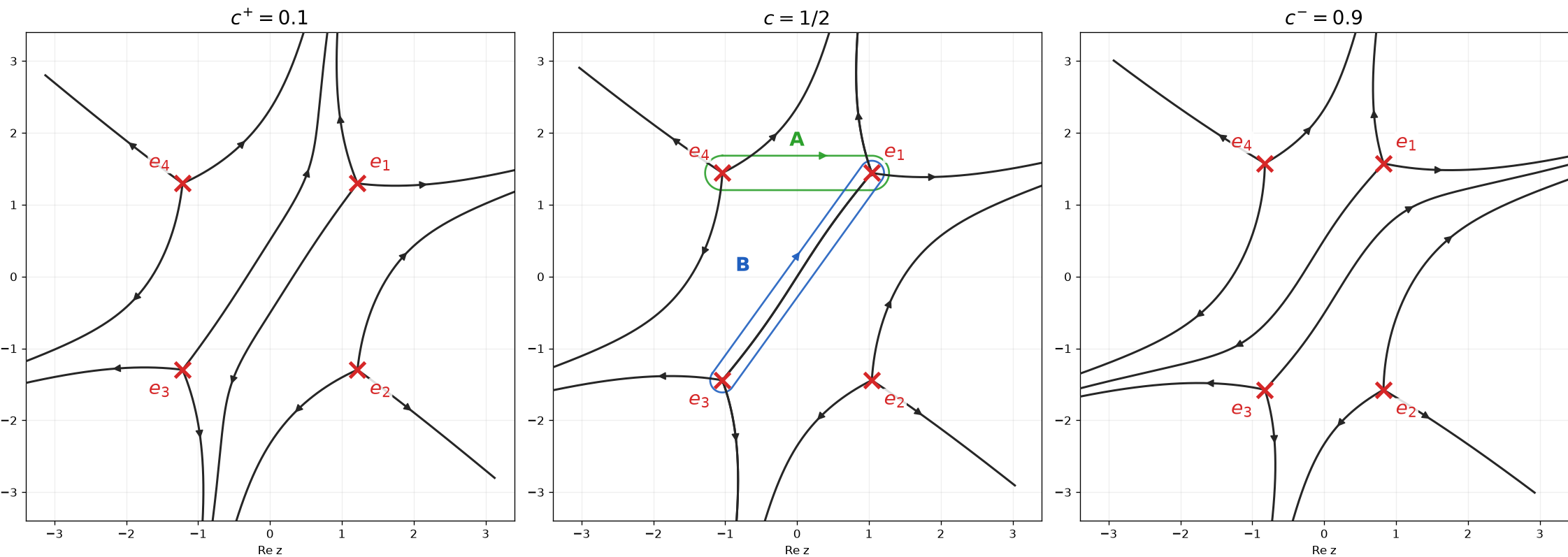}
    \caption{The spectral network $\mathcal{W}_{\theta_c}^{u,m,t=c}$  at $u=10,m=0,\theta_c\simeq2.58$  and varying $t=c\in \{c_0^+,c_0,c_0^-\}= \{0.1,1/2,0.9\}$. The network $\mathcal{W}_{\theta_c}(c_0^\pm)$ has the same topology as $\mathcal{W}_{\theta_c^\pm}(c_0)$.}
    \label{fig:H1flip}
\end{figure}

In \cite{Iwaki:2023cek,Iwaki:2025tmq} the quantum curve \eqref{eq:qcurve} for the Painlevé I  equations was used to give arguments towards the Stokes automorphism of the dual partition function \eqref{eq:stokesdual}. Here we will review their line of argument and extend the philosophy of the argument to all the rest of the Painlevé equations. Let us emphasize that our argument is only heuristic (and actually less rigorous than the one exposed in \cite{Iwaki:2023cek,Iwaki:2025tmq}), our main goal here is to show how evidence for the conjecture \eqref{eq:stokesconjecture} arises in this set-up. 
Naively one can interpret  $\ee^{-\frac{2\pi\ii\nu}{g_s}}$,  $\ee^{-\frac{2\pi\ii\rho}{g_s}}$ as the Voros symbols of the quantum curve problem.  As usual in the WKB story (see for instance \cite{Gaiotto:2009hg,Iwaki:2025tmq,Iwaki:2014vad}), the Stokes automorphism is expected to be fully controlled by the spectral networks associated to the classical curve, denoted in this context as the Stokes graph. More precisely for a critical angle $\theta_c$ where the spectral network $\mathcal{W}_{\theta_c}$  exhibits some set of critical trajectories  with cycle $\gamma=p \gamma_A+q\gamma_B$ one expects the Voros symbols to jump under the Stokes automorphism  as \begin{align}
   &" \mathfrak{S}_{\theta_c}(\ee^{-2\pi\ii\frac{\nu}{g_s}})=\ee^{-2\pi\ii\frac{\nu}{g_s}}\left(1-\sigma(\gamma)\ee^{-2\pi\ii\frac{p\nu+q\rho}{g_s}}\right)^{q\Omega(\gamma)}\\
   & \mathfrak{S}_{\theta_c}(\ee^{-2\pi\ii\frac{\rho}{g_s}})=\ee^{-2\pi\ii\frac{\rho}{g_s}}\left(1-\sigma(\gamma)\ee^{-2\pi\ii\frac{p\nu+q\rho}{g_s}}\right)^{-p\Omega(\gamma)}",
   \label{eq:stokesVoros}
\end{align}
with $\sigma(\gamma)=(-1)^{pq}$ the quadratic refinement.\\ 
For the case of saddle connections this is the usual DDP formula \cite{Delabaere:1993voros,Delabaere:1999resurgent,Delabaere:1997exact}, for ring domains, it is the more general jumps discussed in \cite{Gaiotto:2009hg,Gaiotto:2012rg}.
Relation \eqref{eq:stokesVoros} can not rigorously hold since here the
Voros symbols are not asymptotic series. One way of thinking about this relation would be to view it as a transformation
$f_\gamma^{-1}$ of the space of monodromy data $(\nu,\rho)$. As usual, it then acts on
functions of $(\nu,\rho)$ by composition with its inverse, so that the Stokes
automorphism maps the solution with monodromy data $\nu,\rho$ to a solution with
monodromy data $f_\gamma(\nu,\rho)$ given by
\begin{equation}
  f_{\gamma}(\nu,\rho)=
  \left(\nu+q\,g_s\frac{\Omega(\gamma)}{2\pi\ii}
    \log(1-\sigma(\gamma)\ee^{-2\pi\ri\frac{p\nu+q\rho}{g_s}}),
    \rho-p\,g_s\frac{\Omega(\gamma)}{2\pi\ii}
    \log(1-\sigma(\gamma)\ee^{-2\pi\ri\frac{p\nu+q\rho}{g_s}})\right).
\end{equation}
A more precise argument was given in \cite{Iwaki:2023cek}, using the isomonodromic time, let us sketch the argument here. Take a reference  $t_0$ for which the problem has a critical spectral network $\mathcal{W}_{\theta_c}(t_0)$ at $\theta_c=\theta_c(t_0)$. Then keep $\theta_c$ fixed and change slightly $t_0$ in two directions $t_0^\pm$ such that we end up with two regular spectral networks $\mathcal{W}_{\theta_c}(t_0^\pm)$ with two inequivalent topologies, related by the flip (of WKB triangulation) at $t_0$. \footnote{Similar studies were done in for instance \cite{Misumi:2024gtf, Misumi:2025ijd} in the context of quantum mechanics.} In other words $t_0^\pm$ are chosen such that the topology of $\mathcal{W}_{\theta_c}(t_0^\pm)$ is equivalent to the topology of $\mathcal{W}_{\theta_c^\pm}(t_0)$. In figure \ref{fig:H1flip}  we show the flip of topologies for the $\cH_1$   theory for the angle $\theta_c\simeq2.58$ and $t_0=\frac{1}{2}=c_0$ at $m=0,u=10$. 
\\
The flip  of the network is exactly the one induced by slightly changing $\theta_c$ to $\theta_{\pm}$ at fixed parameter.
So from the analysis done in \cite{Gaiotto:2009hg,Gaiotto:2012rg} one
should be able to relate the monodromy parameters $\nu,\rho$ after the
flip of topology. One should end up with  monodromy parameters related
via \footnote{\cite{Iwaki:2023cek} actually works with the Stokes
  matrices of the problem and explicitly computes them from the
  Spectral-Network, this computation leading to \eqref{eq:nurhotof}}
\begin{equation}
    (\nu^-,\rho^-)=f_{\gamma}(\nu^+,\rho^+).
    \label{eq:nurhotof}
\end{equation}
This computation was done explicitly for the Painlevé  I case in \cite{Iwaki:2023cek} using the analysis of \cite{Iwaki:2019zeq}.
For the example of figure \ref{fig:H1flip} and $\gamma=(0,1)$,
$\Omega(\gamma)=1$ (one saddle connection) thus
\begin{equation}
  f_{\gamma}(\nu,\rho)=\left(\nu+\frac{g_s}{2\pi\ii}\log(1-\ee^{-\frac{2\pi\ii \rho}{g_s}}),\rho\right),
\end{equation}
which was also found in \cite{Iorgov:2026oiz}. 
\footnote{Our conventions are related to theirs by $\rho \to -\rho$, and their Stokes jump is the inverse of ours because the Stokes ray is crossed in the opposite direction.}
Then taking  $t_0^\pm $ to $t_0$  on each side should leave the
monodromies invariant since $t$ is the isomonodromic time, in other
words the two solutions should be glued up to an overall
normalization
\begin{equation}
  \lim_{t_0^+\rightarrow t_0} s_{\theta_c} \Psi(g_s,\nu^+,\rho^+,t_0^+)\propto  \lim_{t_0^-\rightarrow t_0} s_{\theta_c} \Psi(g_s,\nu^-,\rho^-,t_0^-).
\end{equation}
However, since at $t_0$, $\theta_c$ is a singular angle, upon taking
the limit we end up with the re-summation below and above the ray, so
we get by continuity in $t$
\begin{equation}
  "s_{\theta_c^+}\Psi(g_s,\nu,\rho,t_0)\propto
  s_{\theta_c^-}\Psi(g_s,f_{\gamma}(\nu,\rho),t_0) ",
\end{equation}
so 
\begin{equation}
  "\mathfrak{S}_{\theta_c}\Psi(g_s,\nu,\rho,t_0)
  \propto
  \Psi\left(g_s,\nu+q\,g_s\frac{\Omega(\gamma)}{2\pi\ii}
    \log(1-\sigma(\gamma)\ee^{-2\pi\ri\frac{p\nu+q\rho}{g_s}}),
    \rho-p\,g_s\frac{\Omega(\gamma)}{2\pi\ii}
    \log(1-\sigma(\gamma)\ee^{-2\pi\ri\frac{p\nu+q\rho}{g_s}}),t_0\right) ".\\
\end{equation}
In other words: changing $t$ induces a change of the
monodromy parameters that must be compensated by the Stokes
automorphism.  The $\tau$ function should also satisfy this continuity
property so by the correspondence we can assume that
\begin{align*}
  \mathfrak{S}_{\theta_c}\cZ^D(g_s,\nu,&\rho,t_0)
  \propto\\
 & \cZ^D\left(g_s,\nu+q\,g_s
    \frac{\Omega(\gamma)}{2\pi\ii}
    \log(1-\sigma(\gamma)\ee^{-2\pi\ri\frac{p\nu+q\rho}{g_s}}),
    \rho-p\,g_s
    \frac{\Omega(\gamma)}{2\pi\ii}
    \log(1-\sigma(\gamma)\ee^{-2\pi\ri\frac{p\nu+q\rho}{g_s}}),t_0\right).
\end{align*}

\paragraph{The missing factor from quantum mechanics}
The previous equation is missing one important piece of formula \eqref{eq:stokesdual}: the multiplication by
\begin{equation}
    \exp\!\Big(\Omega(\gamma)\frac{\ii}{2\pi}\Big(\mathrm{Li}_2(X_{\gamma})+\frac{1}{2}\log(\sigma(\gamma)^{-1}X_{\gamma})\log(1-X_{\gamma})\Big)\Big).
\end{equation}
To get this factor, \cite{Iwaki:2023cek,Coman:2018uwk,Coman:2020qgf} use the fact that $\tau$ is not an ordinary function of the monodromy data $(\nu,\rho)$, but is normalized with respect to a specific differential form. Here we use some intuition from the quantum mechanical point of view of section \ref{sec:qm} to recover this factor.

Recall that $\cZ^D$ can be interpreted as the overlap
\begin{equation}
    \cZ^D(\nu,\rho)=\braket{\nu,\rho}{Z}.
\end{equation}
In the bra $\bra{\nu,\rho}$ we made a choice of phase/normalization. This choice can be seen through the action of the derivatives on the bra,
\begin{align}
    \frac{g_s^2}{2\pi\ii}\,\partial_{\nu}\bra{\nu,\rho}&=\bra{\nu,\rho}\hat{\rho}-\frac{1}{2}\rho\bra{\nu,\rho},\\
    \frac{g_s^2}{2\pi\ii}\,\partial_{\rho}\bra{\nu,\rho}&=-\bra{\nu,\rho}\hat{\nu}+\frac{1}{2}\nu\bra{\nu,\rho},
\end{align}
or, in terms of differential forms,
\begin{equation}
    \frac{g_s^2}{2\pi\ii}\, d\bra{\nu,\rho}= \bra{\nu,\rho}\hat{\delta}+A\bra{\nu,\rho},
\end{equation}
with
\begin{equation}
    \hat{\delta}=d\nu\,\hat{\rho}-d\rho\, \hat{\nu},\qquad
    A=\frac{1}{2}(\nu\, d\rho-\rho\, d\nu),\qquad dA=d\nu\wedge d\rho .
\end{equation}
Another choice of phase, $\bra{\nu,\rho}_{\alpha}=\ee^{\frac{2\pi\ii\alpha}{g_s^2}}\bra{\nu,\rho}$, gives a new $A_{\alpha}$,
\begin{equation}
    A_{\alpha}=A+d\alpha.
\end{equation}
So a choice of phase of the bras $\bra{\nu,\rho}$ is equivalent to a choice of a one-form $A$, and we can define a family of bras $\bra{\nu,\rho}_A$ with a specified $A$.

The Stokes automorphism acts on the monodromy data through the map
\begin{equation}
    f_{\gamma}(\nu,\rho)=\big(\nu+q\,\delta_\gamma,\;\rho-p\,\delta_\gamma\big),\qquad \delta_\gamma=g_s\frac{\Omega(\gamma)}{2\pi\ii}\log(1-X_\gamma),
\end{equation}
which is symplectic, $f^*_{\gamma}(d\nu\wedge d\rho)=d\nu\wedge d\rho$. One legitimate condition on the Stokes automorphism is to ask that it does not change $A$. More precisely, we ask that $\bra{\nu,\rho}_A\hat{\mathfrak{S}}_{\gamma}$ be proportional to $\bra{f_{\gamma}(\nu,\rho)}_A$, with the proportionality factor chosen such that, as a function of $(\nu,\rho)$, it is again a family with the same $A$. Since the family $(\nu,\rho)\mapsto\bra{f_{\gamma}(\nu,\rho)}_A$ has one-form $f^*_{\gamma}A$, this gives
\begin{equation}
    \bra{\nu,\rho}_A\hat{\mathfrak{S}}_{\gamma}=\ee^{-\frac{2\pi\ii\alpha_{\gamma}}{g_s^2}}\bra{f_{\gamma}(\nu,\rho)}_A,
    \qquad d\alpha_{\gamma}=f^*_{\gamma}A-A,
    \label{eq:eqalpha}
\end{equation}
which has a solution since $f_{\gamma}$ is symplectic. Pairing with $\ket{Z}$, we get
\begin{equation}
    \mathfrak{S}_{\gamma}\cZ^D(\nu,\rho)=\ee^{-\frac{2\pi\ii\alpha_{\gamma}}{g_s^2}}\cZ^D\big(f_{\gamma}(\nu,\rho)\big).
\end{equation}
For our choice of $A=\frac{1}{2}\left(\nu\,d\rho-\rho\,d\nu\right)$, and writing the components of the map as $f_{\gamma}=(f_1,f_2)$ with
$f_1=\nu+q\,\delta_\gamma$ and $f_2=\rho-p\,\delta_\gamma$, the pull-back\footnote{For a map $f:(\nu,\rho)\mapsto\big(f_1(\nu,\rho),f_2(\nu,\rho)\big)$ and a one-form $A=A_\nu(\nu,\rho)\,d\nu+A_\rho(\nu,\rho)\,d\rho$, the pull-back is
$f^*A=A_\nu(f_1,f_2)\,df_1+A_\rho(f_1,f_2)\,df_2$, with $df_i=\partial_\nu f_i\,d\nu+\partial_\rho f_i\,d\rho$.} reads
\begin{equation}
\begin{split}
    f^*_{\gamma}A&=\frac{1}{2}\left(f_1\,df_2-f_2\,df_1\right)\\
    &=\frac{1}{2}\Big[(\nu+q\,\delta_\gamma)\,(d\rho-p\,d\delta_\gamma)-(\rho-p\,\delta_\gamma)\,(d\nu+q\,d\delta_\gamma)\Big]\\
    &=A+\frac{1}{2}\Big[\delta_\gamma\,(p\,d\nu+q\,d\rho)-(p\nu+q\rho)\,d\delta_\gamma\Big].
\end{split}
\end{equation}
Writing $u=p\nu+q\rho$, so that $X_\gamma=\sigma(\gamma)\ee^{-2\pi\ii u/g_s}$ and $\delta_\gamma$ is a function of $u$ only, the right-hand side of \eqref{eq:eqalpha} becomes
\begin{align}
    2(f^*_{\gamma}A-A)&=\delta_\gamma\,du-u\,d\delta_\gamma
    =g_s\frac{\Omega(\gamma)}{2\pi\ii}\Big(\log(1-X_\gamma)\,du-u\,d\log(1-X_\gamma)\Big)\nn
    &=-\Omega(\gamma)\left(u\,\frac{X_\gamma}{1-X_\gamma}-\frac{g_s}{2\pi\ii}\log(1-X_\gamma)\right)du .
    \label{eq:fA-A}
\end{align}
This is a function of $u$ only times $du$, hence exact. Integrating with $u=-\frac{g_s}{2\pi\ii}\log(\sigma(\gamma)^{-1}X_\gamma)$, and fixing the constant by $\alpha_{\gamma}\to0$ when $X_\gamma\to0$ (the perturbative limit), gives
\begin{equation}
    \alpha_{\gamma}=\frac{g_s^2}{(2\pi\ii)^2}\,\Omega(\gamma)\left(\mathrm{Li}_2(X_\gamma)+\frac{1}{2}\log(\sigma(\gamma)^{-1}X_\gamma)\log(1-X_\gamma)\right),
\end{equation}
so that
\begin{equation}
    \ee^{-\frac{2\pi\ii\alpha_{\gamma}}{g_s^2}}=\exp\!\Big(\Omega(\gamma)\frac{\ii}{2\pi}\Big(\mathrm{Li}_2(X_\gamma)+\frac{1}{2}\log(\sigma(\gamma)^{-1}X_\gamma)\log(1-X_\gamma)\Big)\Big)
\end{equation}
is exactly the prefactor found in $\bra{\nu,\rho}\hat{\mathfrak{S}}_{\gamma}$. In other words, the twisted dilogarithm appears as the generating function of the symplectomorphism $f_{\gamma}$.

Let us give another justification for our argument, using one-parameter families of bras.
For generic values of $\nu$ and $\rho$ the dual partition function is a non-perturbative expansion, with a genus 0 term given by $\ee^{\frac{\cF_0(\nu)-\pi\ii\nu\rho}{g_s^2}}$ and instanton terms of the form
\begin{equation}
    \ee^{n\frac{\partial_\nu\cF_0(\nu)-2\pi\ii\rho}{g_s}},\qquad n\in\mathbb{Z}.
\end{equation}
These exponentials disappear on the one-dimensional locus
\begin{equation}
    \mathcal{L}=\big\{(\nu,\rho_{\rm cl}(\nu))\big\},\qquad \rho_{\rm cl}=\frac{1}{2\pi\ii}\partial_\nu\cF_0,
\end{equation}
which is the classical relation between the A- and B-periods. We therefore restrict the family of bras $\bra{\nu,\rho}$ to $\mathcal{L}$.

On a one-parameter family every one-form is closed, so the one-form $A$ of the previous discussion can be set to zero by a choice of normalization. On $\mathcal{L}$ we have
\begin{equation}
    A\big|_{\mathcal{L}}=\frac{1}{2}\big(\nu\,d\rho_{\rm cl}-\rho_{\rm cl}\,d\nu\big)=-\frac{1}{4\pi\ii}\,d\big(2\cF_0-\nu\,\partial_\nu\cF_0\big),
\end{equation}
so the family
\begin{equation}
    \bra{\widetilde{\nu,\rho_{\rm cl}}}=\ee^{\frac{2\cF_0-\nu\,\partial_\nu\cF_0}{2g_s^2}}\bra{\nu,\rho_{\rm cl}(\nu)}
\end{equation}
satisfies
\begin{equation}
    \frac{g_s^2}{2\pi\ii}\,d\bra{\widetilde{\nu,\rho_{\rm cl}}}=\bra{\widetilde{\nu,\rho_{\rm cl}}}\,\hat{\delta},
\end{equation}
i.e.\ for this family $A=0$. So $\bra{\widetilde{\nu,\rho_{\rm cl}}}$ is a distinguished family, determined up to an overall constant. (Its overlap with $\ket{Z}$ is $\ee^{\frac{2\cF_0-\nu\partial_\nu\cF_0}{2g_s^2}}\cZ^D|_{\mathcal{L}}$. For a prepotential homogeneous of degree two the prefactor is trivial and this is simply $\cZ^D|_{\mathcal{L}}$.)

The Stokes automorphism maps $\mathcal{L}$ to the curve $f_{\gamma}(\mathcal{L})$. On $f_{\gamma}(\mathcal{L})$ there is again a distinguished family of bras with $A=0$, which we denote $\bra{\widetilde{f_{\gamma}(\nu,\rho_{\rm cl})}}$, and whose overall constant we fix by requiring that it reduces to $\bra{\widetilde{\nu,\rho_{\rm cl}}}$ when $X_\gamma\to0$. We can thus ask the Stokes automorphism to map the distinguished family on $\mathcal{L}$ to the distinguished family on $f_{\gamma}(\mathcal{L})$,
\begin{equation}
    \bra{\widetilde{\nu,\rho_{\rm cl}}}\,\hat{\mathfrak{S}}_\gamma=\bra{\widetilde{f_{\gamma}(\nu,\rho_{\rm cl})}}.
\end{equation}
This requirement is fulfilled by our previous analysis. Choose the normalization $A$ of the two-dimensional family such that $A|_{\mathcal{L}}=0$. Then, restricted to $\mathcal{L}$, the right-hand side of $\bra{\nu,\rho}_A\hat{\mathfrak{S}}_\gamma=\ee^{-\frac{2\pi\ii\alpha_{\gamma}}{g_s^2}}\bra{f_{\gamma}(\nu,\rho)}_A$, with $d\alpha_{\gamma}=f^*_{\gamma}A-A$, is a family on $f_{\gamma}(\mathcal{L})$ whose one-form $f^*_{\gamma}A-d\alpha_{\gamma}=A$ vanishes. Since $\alpha_{\gamma}\to0$ when $X_\gamma\to0$, it coincides with $\bra{\widetilde{f_{\gamma}(\nu,\rho_{\rm cl})}}$. The Stokes automorphism therefore maps a family with $A=0$ to the corresponding family with $A=0$.

\subsection{A discussion of Local $\IF_0$ and $q$-Painlevé III}

The $q$-Painlevé equations are a class of $q$-difference equations which reduce to the usual Painlevé equations when the shift parameter $q$ goes to 1. Let us take a look at the $q$-Painlevé III$_3$ equation, which reads (where we used different notations from the previous paragraph $(q,t)\rightarrow (w,T)$)

\begin{equation}\label{eq:qPIII3}
    w(qT)\,w(q^{-1}T)=\frac{\big(w(T)-g_s^2T\big)^2}{\big(1-g_s^2w(T)\big)^2},\qquad q=e^{-g_s}.
\end{equation}
Taking the logarithm, the left-hand side is $2\log w+g_s^2\big(T\frac{d}{dT}\big)^2\log w+O(g_s^4)$ and the right-hand side is $2\log w+2g_s^2\big(w-T/w\big)+O(g_s^4)$, so that at order $g_s^2$ we get the Painlevé III$_3$ equation 
\begin{equation}\label{eq:PIII3}
    \ddot w=\frac{\dot w^2}{w}-\frac{\dot w}{T}+\frac{2w^2}{T^2}-\frac{2}{T},
    \qquad \dot{}=\frac{d}{dT}.
\end{equation}
The $\tau$ function of  Painlevé III$_3$ is defined through $\sigma_{\rm III_3}(T)=T\frac{d}{dT}\log\tau$, with
\begin{equation}\label{eq:wtau}
    w=-T\,\dot\sigma_{\rm III_3}=-\Big(T\frac{d}{dT}\Big)^2\log\tau,
\end{equation}
and satisfies the $\sigma$-form of Painlevé III$_3$ \cite{Bonelli:2016qwg}
\begin{equation}\label{eq:sigma}
    \big(T\ddot\sigma_{\rm III_3}\big)^2=4\dot\sigma_{\rm III_3}^2\big(\sigma_{\rm III_3}-T\dot\sigma_{\rm III_3}\big)-4\dot\sigma_{\rm III_3}.
\end{equation}
Differentiating \eqref{eq:sigma} and using \eqref{eq:wtau} gives back \eqref{eq:PIII3}.
The $\tau$ function of $q$-Painlevé III$_3$ is defined by
\begin{equation}\label{eq:qwtau}
    \frac{\tau(qT)\,\tau(q^{-1}T)}{\tau(T)^2}=1-g_s^2\,w(T),
\end{equation}
which reduces to \eqref{eq:wtau} since the left-hand side is $1+g_s^2\big(T\frac{d}{dT}\big)^2\log\tau+O(g_s^4)$. In terms of $\tau$, equation \eqref{eq:qPIII3} becomes
\begin{equation}\label{eq:qsigma}
    \big[\tau(qT)^2-\tau(q^2T)\tau(T)\big]\big[\tau(q^{-1}T)^2-\tau(T)\tau(q^{-2}T)\big]
    =\big[\tau(T)^2-\tau(qT)\tau(q^{-1}T)-g_s^4T\,\tau(T)^2\big]^2 .
\end{equation}
Expanding in $g_s$, the order $g_s^4$ cancels identically and the order $g_s^6$ gives the derivative of \eqref{eq:sigma},
\begin{equation}\label{eq:sigma3}
    T^2\big(\dot\sigma_{\rm III_3}\dddot\sigma_{\rm III_3}-\ddot\sigma_{\rm III_3}^2\big)
    +T\dot\sigma_{\rm III_3}\ddot\sigma_{\rm III_3}
    +2T\dot\sigma_{\rm III_3}^3-2\dot\sigma_{\rm III_3}=0,
\end{equation}
which integrates to \eqref{eq:sigma}, the integration constant being fixed by the normalization $\tau\to T^\alpha\tau$. In our normalization, the $q$-Painlev\'e III$_3$ equation in $\tau$ form of
\cite{Bershtein:2016aef,Bonelli:2017gdk} reads\footnote{%
This is eq.~(3.6) of \cite{Bonelli:2017gdk}, under the identifications
$q=e^{4\pi^2 i/\hbar}=e^{-g_s}$, i.e.\ $g_s=-4\pi^2 i/\hbar$;
$Z=e^{-\xi}=Q_B/Q_F=g_s^4\,T$, with $Z^{1/2}=-g_s^2\,T^{1/2}$;
$u=Q_F=e^{-2\nu}$, so that $u\to uq^{\pm1}$ corresponds to
$\nu\to\nu\pm g_s/2$; and
$\tau(\nu;T)=e^{A_p(\xi,\hbar)}\,\tau_{C_0}(u,q,Z)$.
The factor $e^{A_p}$ removes the prefactor $Z^{1/4}$ on the left-hand side
of (3.6), by eq.~(C.10) there.}
\begin{equation}\label{eq:BGTtau}
  \tau(\nu;qT)\,\tau(\nu;q^{-1}T)
  =\tau(\nu;T)^2-g_s^2\,T^{1/2}\,
   \tau\big(\nu+\tfrac{g_s}{2};T\big)\,\tau\big(\nu-\tfrac{g_s}{2};T\big).
\end{equation}
Comparing with \eqref{eq:qwtau} gives
$w(T)=T^{1/2}\,\tau(\nu+\tfrac{g_s}{2};T)\,\tau(\nu-\tfrac{g_s}{2};T)/\tau(\nu;T)^2$,
and eliminating the $\nu$-shifted $\tau$ functions gives \eqref{eq:qsigma},
in which $\nu$ only enters as a fixed parameter. To go in the inverse direction one has to assume the semi-periodicity of $\tau$.

As stated earlier  the $\tau$ function for Painlevé III$_3$ is proportional to the dual partition function of the corresponding gauge theory. Here it is the pure $SU(2)$, $N_f=0$ theory 
\begin{equation}
     \tau_{\text{III}_3} \propto \cZ^D_{N_f=0}=\sum_{n \in \mathbb{Z}} \ee^{-\frac{2\pi \ii n\rho}{g_s}}\cZ_{N_f=0}(\nu+ n g_s,\Lambda\propto T),
\end{equation}
where $\nu$ should be identified with the usual SW period $a$.  The
$\tau$ function for $q$-Painlevé III$_3$ is thus naturally
proportional to the dual partition function of the 5d lift of the
$SU(2)$ theory: the topological string theory on local $\IF_0$
\cite{Bershtein:2016aef,Bonelli:2017gdk} 
\begin{equation}
  \tau_{\text{q-III}_3} \propto \cZ^D_{\IF_0}=
  \sum_{n \in \mathbb{Z}} \ee^{-\frac{n 2\pi\ii\rho}{g_s}}
  \cZ_{\IF_0}(\nu+n  g_s,m=\log (T g_s^4)).
\end{equation}
This correspondence was later extended to include Wilson loops in the gauge theory \cite{Gu:2026sai}.
 
 \paragraph{Towards an extension of the argument}
 Given this last equality one legitimate question would be to try to extend our previous argument to the $q$-Painlevé story. This is beyond the scope  of our work but let us discuss what it would require to do. First one would use topological recursion (from the remodeling the B model point of view \cite{Bouchard:2007ys}) to construct a solution of the quantum curve \cite{DelMonte:2022kxh} of local $\IF_0$ \begin{equation}
   [ \Sigma_{\IF_0}(x,y=g_s\partial_x,z=H) +O(g_s)]\Psi=0
 \end{equation}
 with $H=z+O(g_s)$ the equivalent of the Hamiltonian which should be built out of $\cZ^D_{\IF_0}$.
The monodromy of $\Psi$ around the $A$ and $B$ cycles of the classical curve should be fixed as in \eqref{eq:monodromy}.

Since this equation is now a difference equation one would need more control on its resurgence analysis, some progress in this direction has been made in \cite{DelMonte:2024dcr}. Eventually we could hope that the Stokes automorphism for this case is fully controlled by the  spectral network of the problem, denoted as an exponential network \cite{Banerjee:2018syt,Banerjee:2019apt,Banerjee:2020moh}. For simpler geometries the relation between the Borel singularities of local solutions of the quantum mirror curve and exponential networks has already been investigated \cite{Grassi:2022zuk}.

\section{ AD theories: Borel Plane vs BPS spectrum} \label{sec:ADborelplane}
\subsection{ Conventions for the BPS spectrum and summary of results}
\begin{figure}[h!]
    \centering
    \includegraphics[scale=0.3]{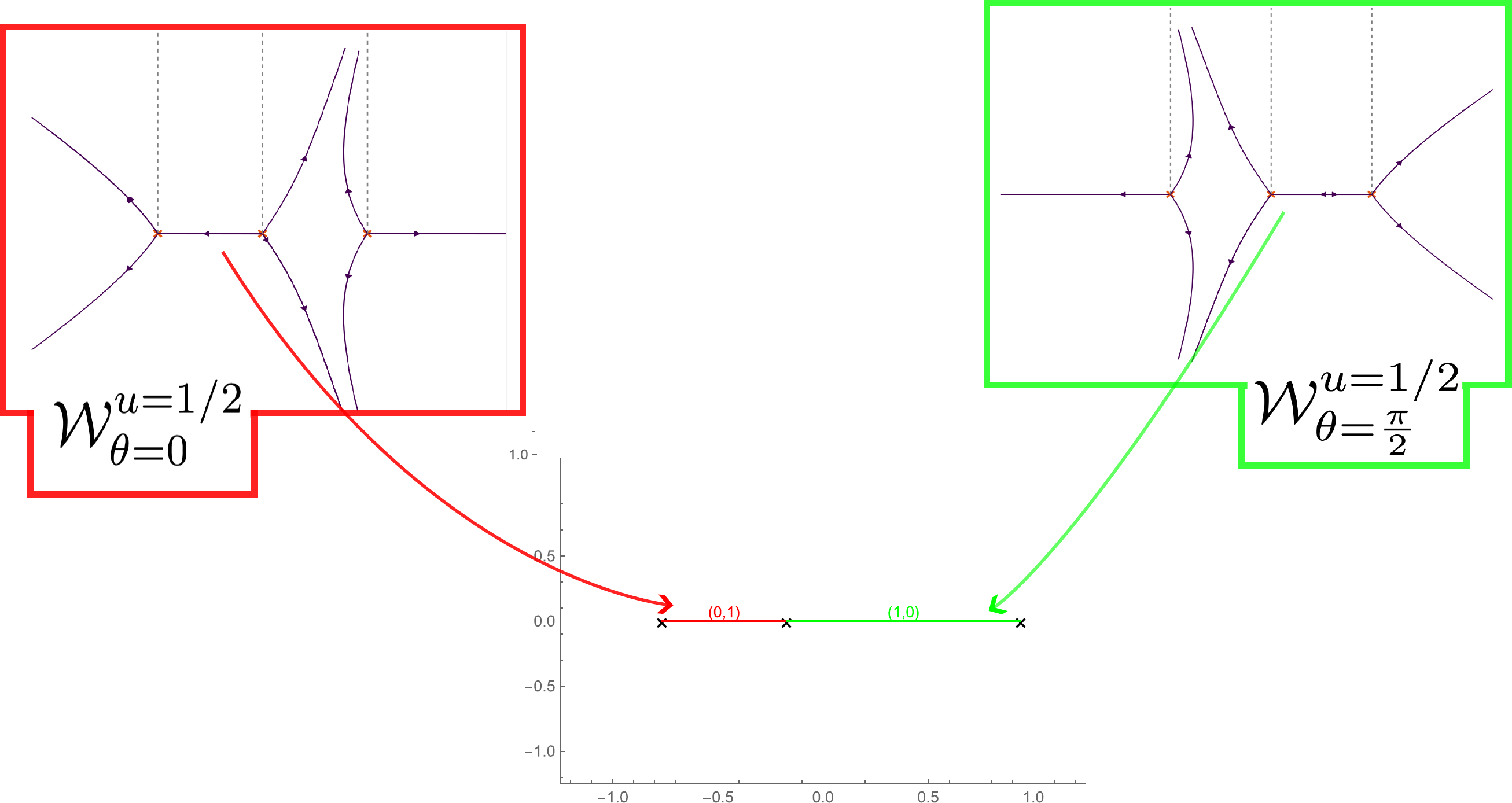}
    \caption{BPS spectrum of the $\cH_0$ theory at $u=1/2,c=2^{-2/3}$ }
    \label{fig:H0BPSSN}
\end{figure}

In this section we use the numerical  resurgence tools of section \ref{sec:resurgencetools} to verify numerically the conjecture  given in section \ref{sec:resconj} at some values of $u$.
For all calculations we use $\cF_g$ in the frame  associated to the distinguished period $a$ (see section~\ref{sec:geometries}).
To compute the BPS spectrum we use  the spectral network techniques developed in Section \ref{sec:SN}. Note that those BPS spectra were already explored in e.g.\ \cite{Gaiotto:2009hg,Marchal:2019bia,1309.3050,1304.0614}. To simplify the exposition  we will describe the BPS spectrum in pictures unifying the spectral networks. More precisely we will just draw each saddle connection appearing in our exploration and the corresponding charge  in terms of the distinguished basis of periods $(a,a_D)$ we gave in section~\ref{sec:geometries}. The simplest example is the  BPS spectrum of the $\cH_0$ theory at $u=\frac{1}{2}$ which consists of only two saddle trajectories corresponding to the charges $(1,0)$ and $(0,1)$. We show the way we represent the BPS spectrum  in figure \ref{fig:H0BPSSN}.

For the three massless choices of parameters in table \ref{tab:ADdata} we find that the conjecture \eqref{eq:stokesconjecture} holds numerically. More precisely \begin{itemize}
    \item For those choices the BPS spectrum consists of two finite chambers.
    \item For given values of $u$ in each chamber we manage to find the full BPS spectrum of the chamber in the Borel plane.
    \item Using the tools of Section \ref{sec:resurgencetools} we manage to check the conjecture on the Stokes automorphism, in particular all DT invariants computed numerically agree with the ones computed from spectral networks.
\end{itemize}
At non-zero mass the chambers are more intricate but still finite and we manage to check the conjecture in two chambers for $\cH_1$ and one chamber for $\cH_2$.

\subsection{Resurgence at zero masses}
For the three theories at zero masses there is a single closed wall of marginal stability which passes through the conifold points. There are thus only two BPS chambers. In analogy with the SW theories we will refer to the inner region as the strong coupling region and to the outer region as the weak coupling one.

\paragraph{$\cH_0$\\}

\begin{figure}[h!]
    \centering
    \includegraphics[scale=0.35,valign=c]{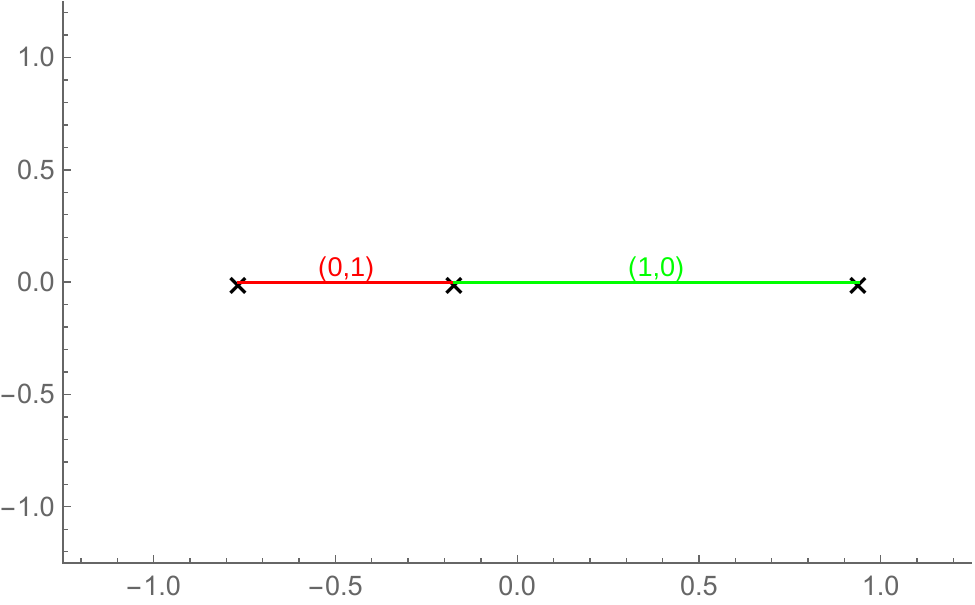}
      \includegraphics[scale=0.5,valign=c]{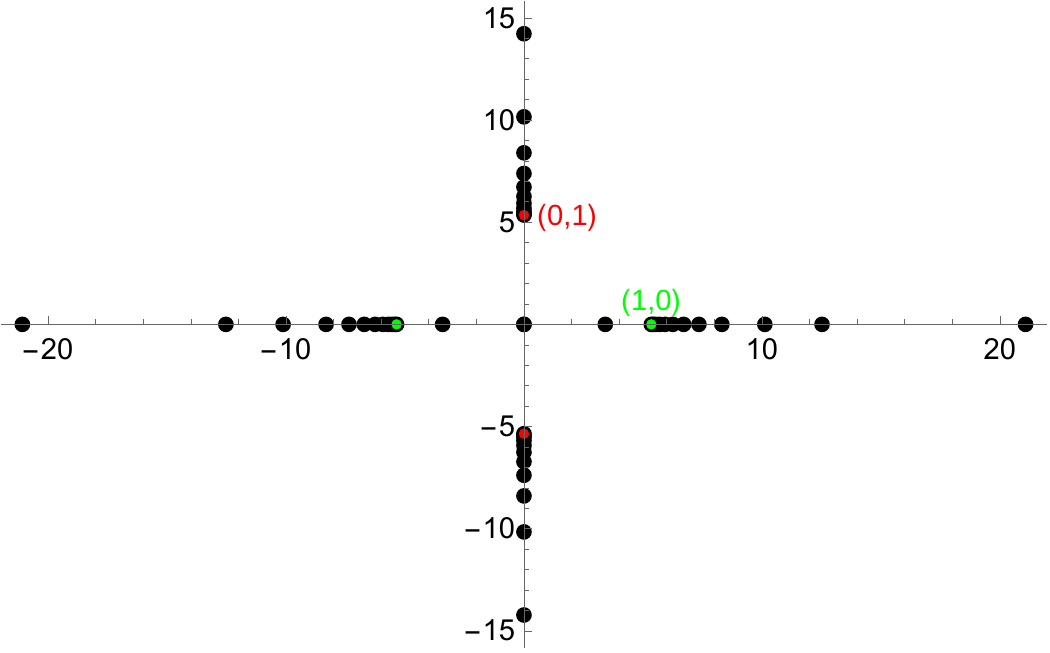}
    \caption{Left: The BPS spectrum of the $\cH_0$ theory at $u=0$. Right: The Borel plane of the topological string free energy at $u=0$. Each colored point corresponds to a charge in the BPS spectrum.}
    \label{fig:H0BPSSu=0}
\end{figure}

Let us first study the strong coupling spectrum, for instance at $u=0$. The BPS spectrum is the one we gave just above. As shown in figure \ref{fig:H0BPSSu=0} we directly get the corresponding singularities in the Borel plane of the topological string free energy.

\begin{figure}[h!]
    \centering
    \includegraphics[scale=0.35,valign=c]{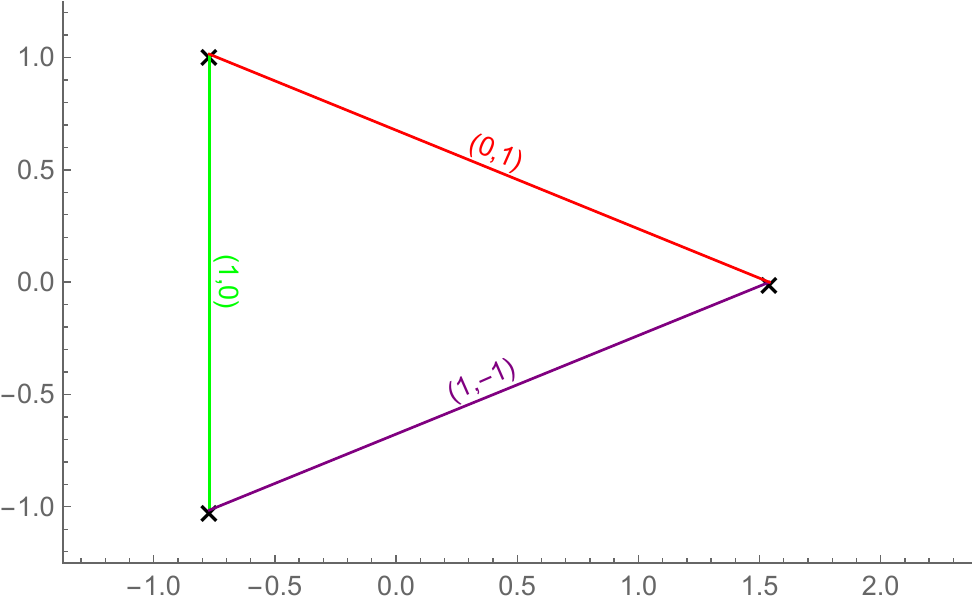}
      \includegraphics[scale=0.5, valign=c]{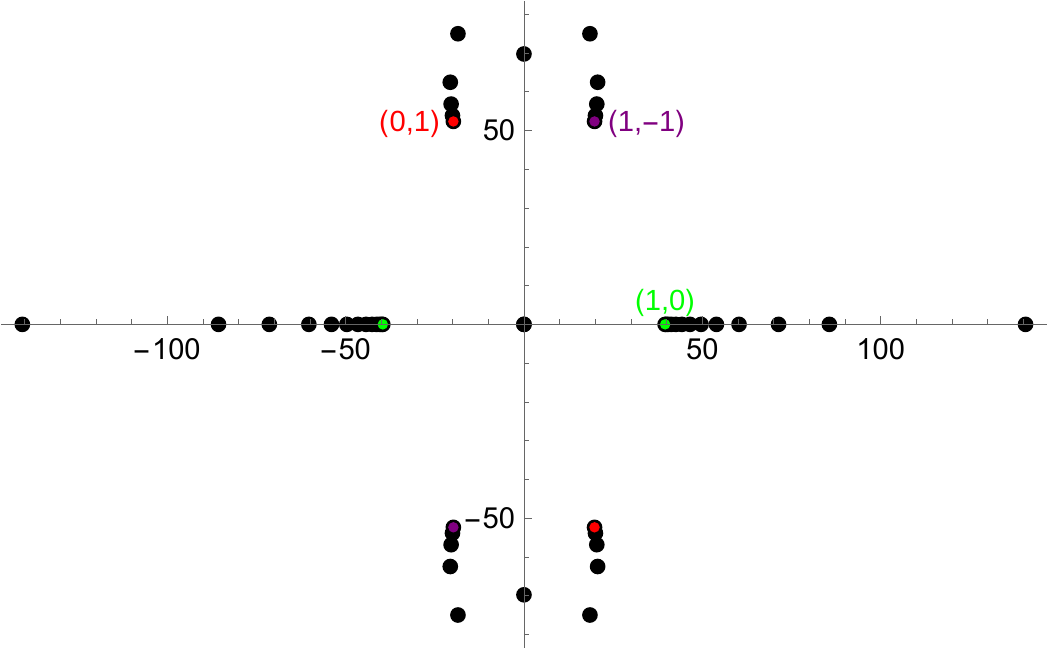}
    \caption{Left: The BPS spectrum of the $\cH_0$ theory at $u=10$. Right: The Borel plane of the topological string free energy at $u=10$.}
    \label{fig:H0BPSSu=10}
\end{figure}

Let us now turn to the weak coupling spectrum at $u=10$. There is a third state created by wall-crossing. Again as pictured in figure~\ref{fig:H0BPSSu=10} we find the three states in the Borel plane without the need of removing leading singularities.

\begin{figure}[h!]
    \centering
    \includegraphics[scale=0.35, valign=c]{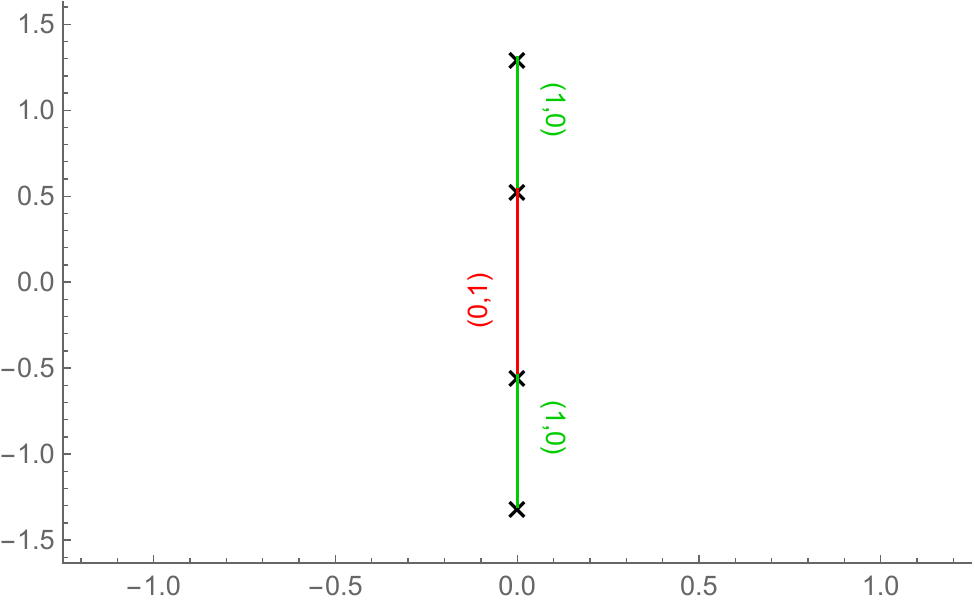}
    \includegraphics[scale=0.5, valign=c]{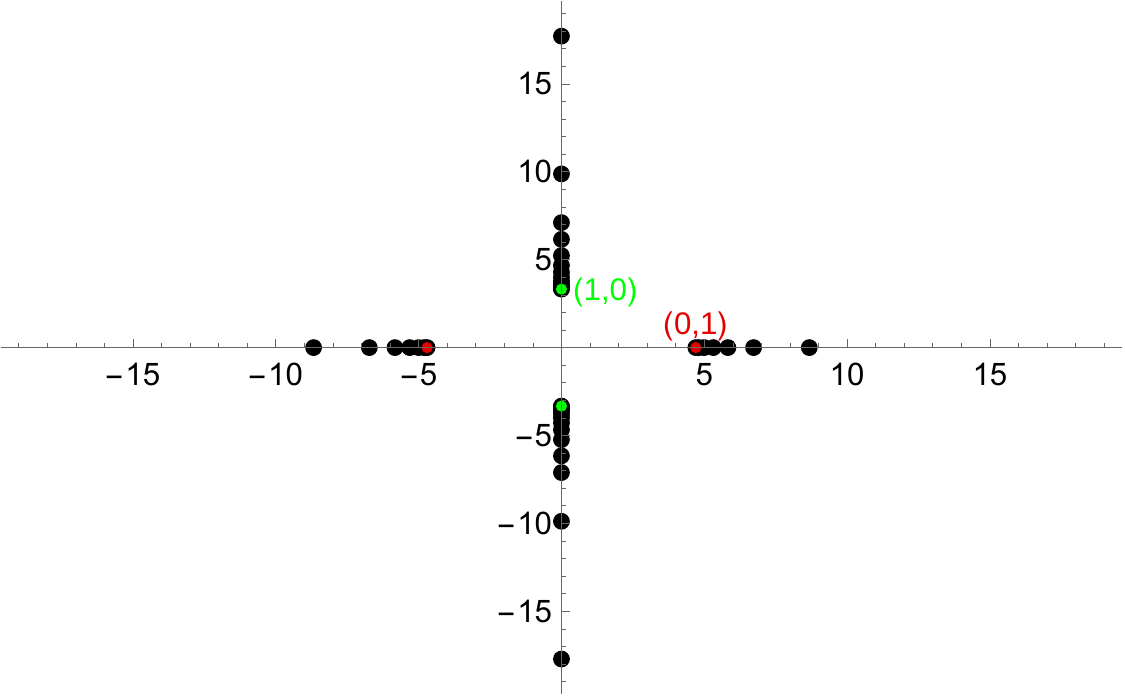}  
    \caption{Left: The BPS spectrum of the $\cH_1$ theory at $u=1/2$. Right: The Borel plane of the $\cH_1$ theory at $u=1/2$.}
    \label{fig:H1BPSvsBorelu=0}
\end{figure}

\begin{figure}[h!]
    \centering
    \includegraphics[scale=0.5]{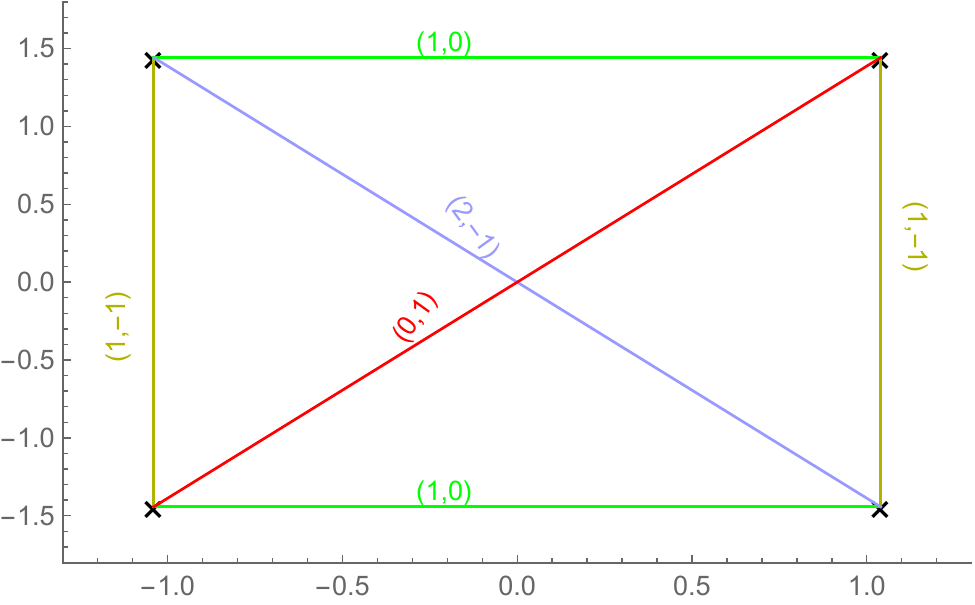}
    \caption{The BPS spectrum of the $\cH_1$ theory at $u=10$.}
    \label{fig:H1BPSSu=10}
\end{figure}

\begin{figure}[h!]
    \centering
    \includegraphics[scale=0.4]{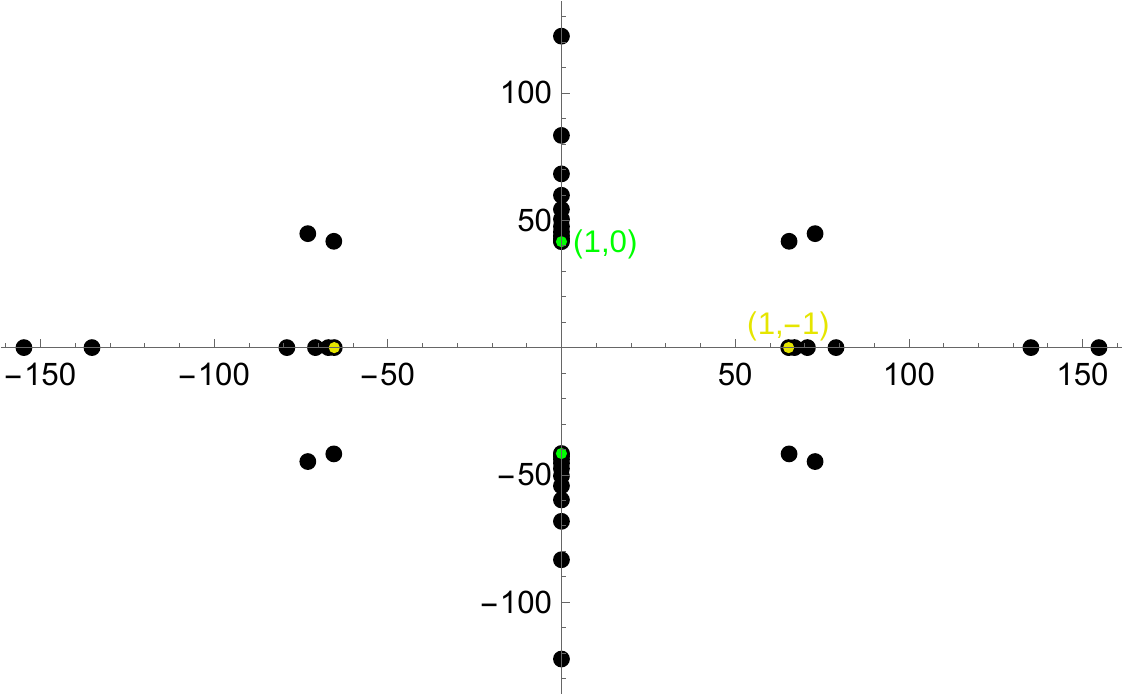}
     \includegraphics[scale=0.4]{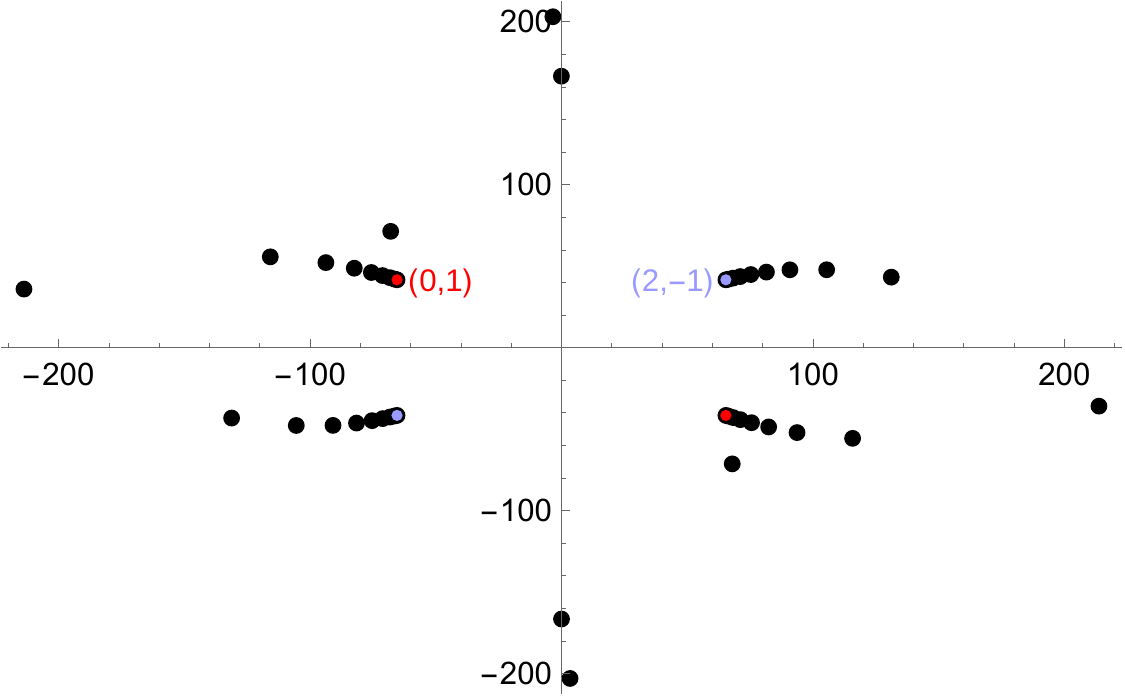}
    \caption{Borel plane  of the topological string of the massless $\cH_1$ theory  at $u=10$. On the right plot we removed the leading singularity to uncover the two new BPS states.}
    \label{fig:BPH1u=10}
\end{figure}

\newpage
\paragraph{$\cH_1$\\}
The situation for $\cH_1$ at strong coupling (here we chose $u=1/2$ between the conifold points at $0$ and $1$) is similar to $\cH_0$. We give the BPS spectrum and the Borel plane in figure \ref{fig:H1BPSvsBorelu=0}. Note that the state $(1,0)$ comes with a DT invariant of 2.
\\
Let us now turn to weak coupling at $u=10$. The BPS spectrum at $u=10$ is depicted in figure \ref{fig:H1BPSSu=10}.  As depicted in figure \ref{fig:BPH1u=10} we need to remove the leading singularities to uncover all the BPS states of the spectrum in the Borel plane.

\begin{figure}[h!]
    \centering
    \includegraphics[scale=0.3,valign=c]{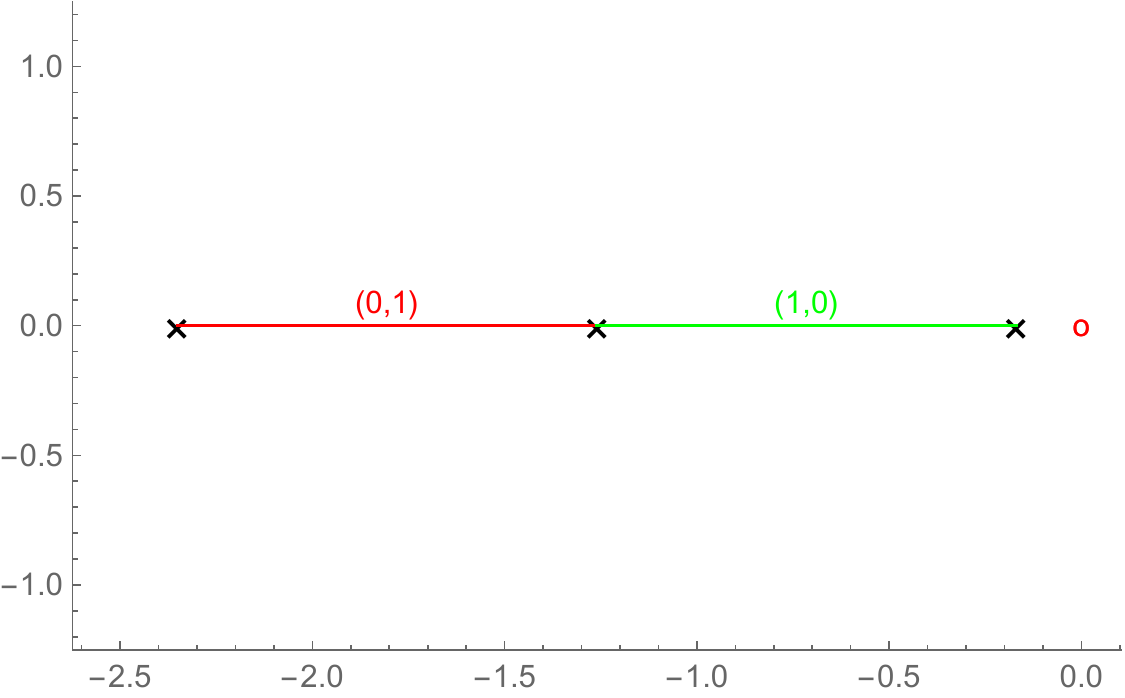}
       \includegraphics[scale=0.5, valign=c]{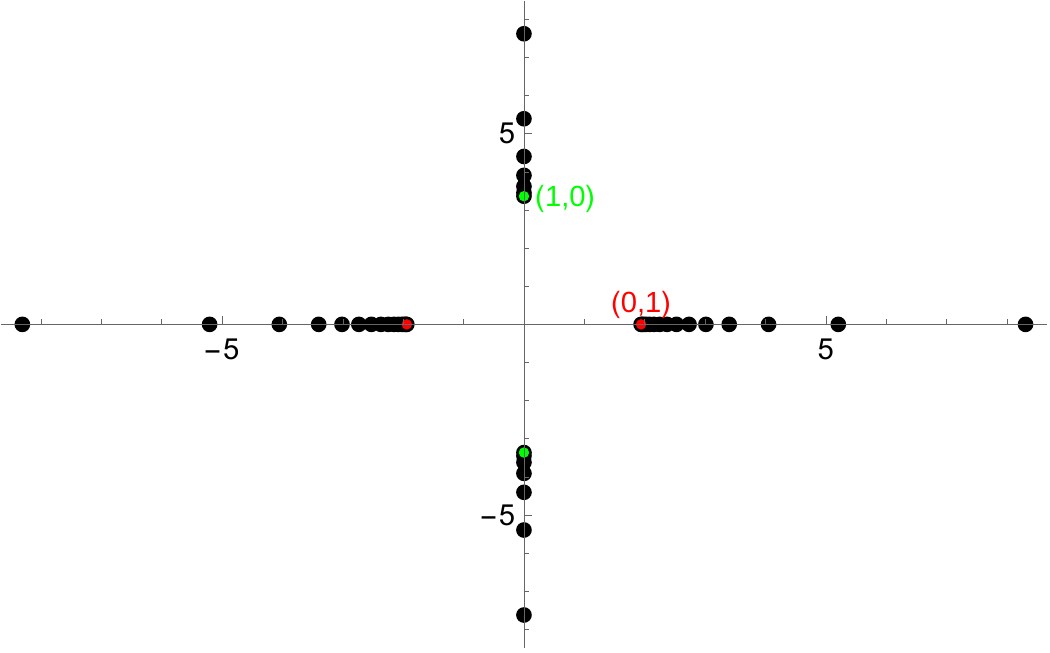}
    \caption{Left: The BPS spectrum of the massless $\cH_2$ theory at $u=1/2$. Right: Borel plane  of the topological string of the massless $\cH_2$ theory  at $u=1/2$}
    \label{fig:H2BPSSu=onehalf}
\end{figure}

\newpage
\paragraph{$\cH_2$}
The $\cH_2$ theory at strong coupling (we take $u=1/2$) has two BPS states as pictured in figure \ref{fig:H2BPSSu=onehalf}. The Borel plane matches the spectrum.

\begin{figure}[h!]
    \centering
    \includegraphics[scale=0.5]{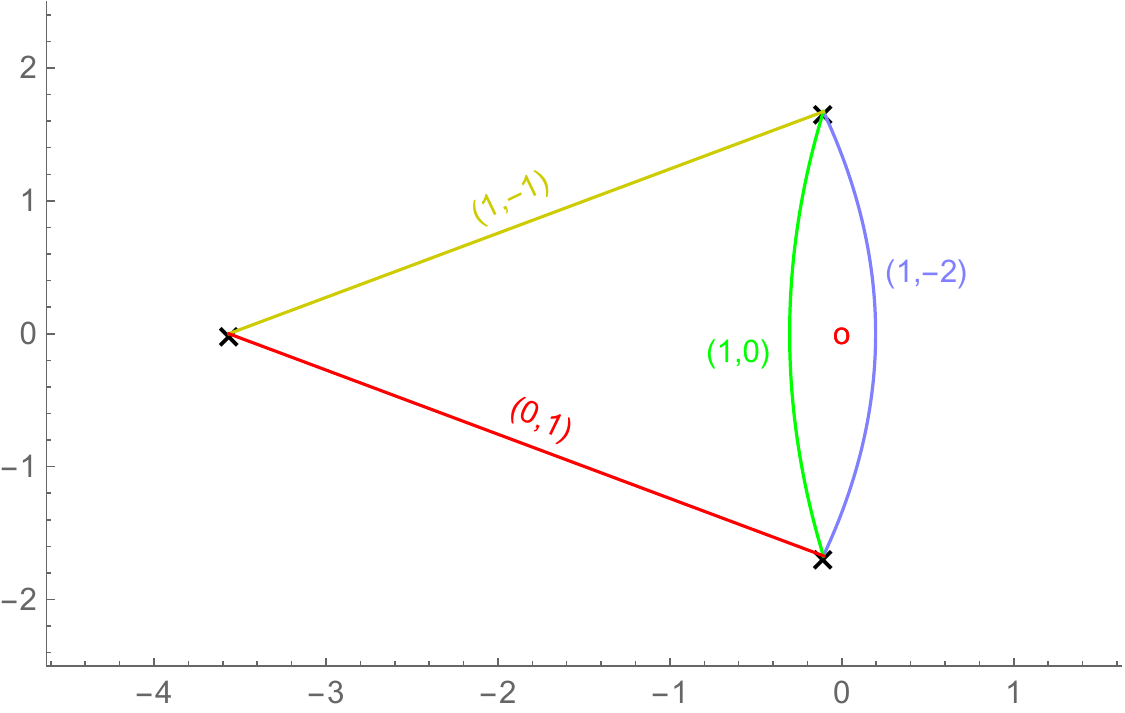}
    \caption{The BPS spectrum of the massless $\cH_2$ theory at $u=10$.}
    \label{fig:H2BPSSu=10}
\end{figure}

\begin{figure}[h!]
    \centering
    \includegraphics[scale=0.4]{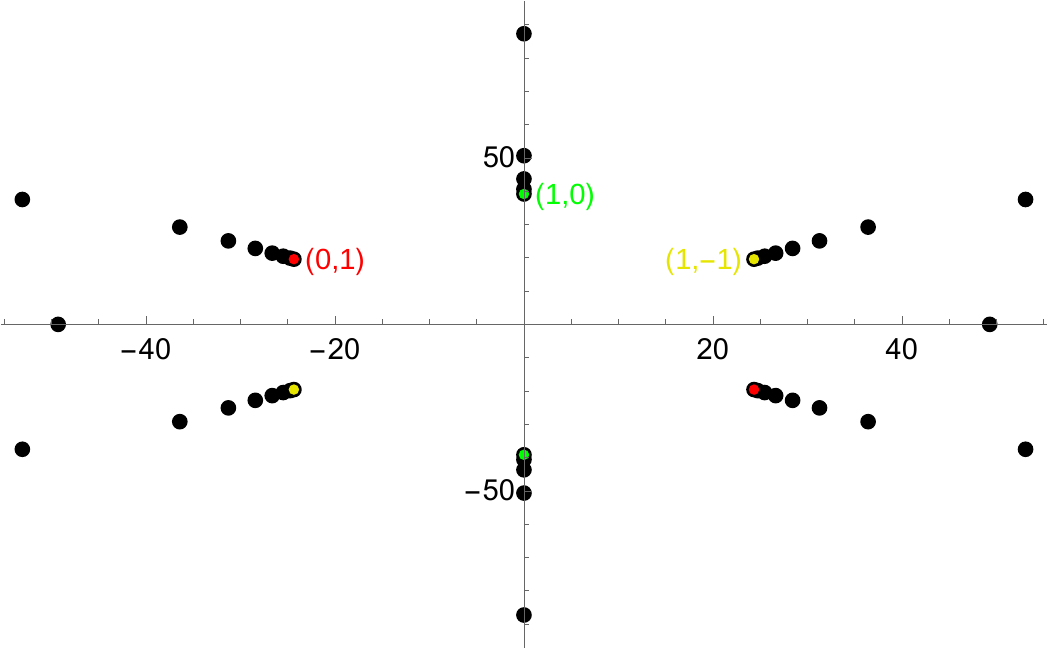}
     \includegraphics[scale=0.4]{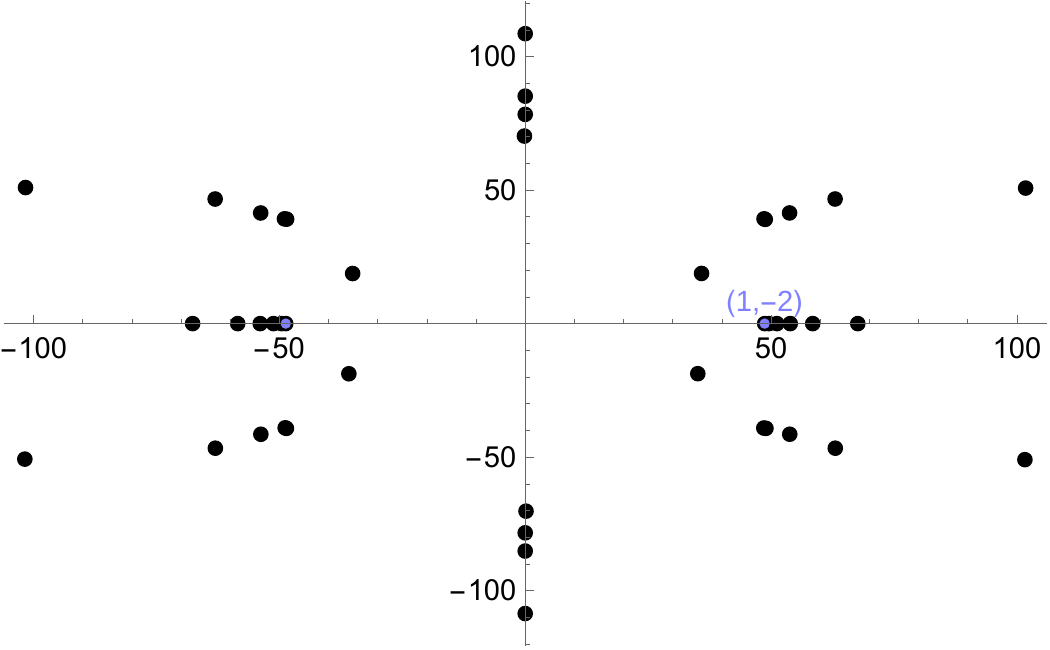}
    \caption{Borel plane  of the topological string  free energy of the massless $\cH_2$ theory  at $u=10$. On the right plot we removed the leading singularity to uncover the new BPS states }
    \label{fig:BPH2u=10}
\end{figure}

The spectrum at weak-coupling (say $u=10$) has a new feature:  as shown  in figure \ref{fig:H2BPSSu=10} the presence of the singularity of the curve at $0$ gives two inequivalent saddle connections between the two turning points. By subtracting the leading singularities we managed to see  the full BPS spectrum in the Borel plane as shown in figure \ref{fig:BPH2u=10}.


\subsection{Turning on the masses for $\cH_1$ and $\cH_2$}
\paragraph{$\cH_1$\\}
Already for this theory the chamber structure is more intricate and it  will be easier to give the BPS spectrum point-wise rather than to describe the full chamber structure. As for the previous theory  we will study the BPS spectrum and the resurgence at two points $u$ separated by a wall. As stated in section \ref{sec:geometries} we chose $m$ such that there are three singular points for $u$ located at the three cubic roots of unity.

For this theory the central charge of the BPS states will be described  by the triplet $(p,q,k)$ corresponding  in our conventions to a central charge $Z_{(p,q,k)}=2\pi \ii(p a +q a_D+ k m )$. The state $(1,0,0)$ will be massless at $u=1$ while the state $(0,1,0)$ will be massless at $u=\ee^{\ii 4\pi/3}$. In particular we expect that the spectrum for $u$ real at $0<u<1$ will be different from the one at $u>1$.

\begin{figure}[H]
    \centering
    \includegraphics[scale=0.5]{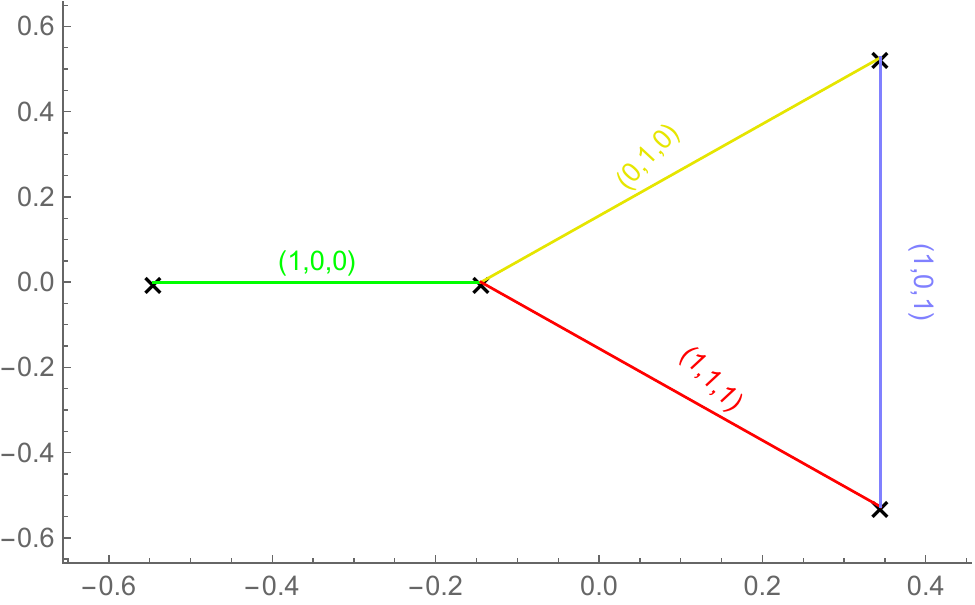}
    \caption{BPS spectrum of $\cH_1$ at $c=0,u=1/2$ with non zero mass. }
    \label{fig:BPSH1u=onehalf}
\end{figure}

\begin{figure}[H]
    \centering
    \includegraphics[scale=0.4]{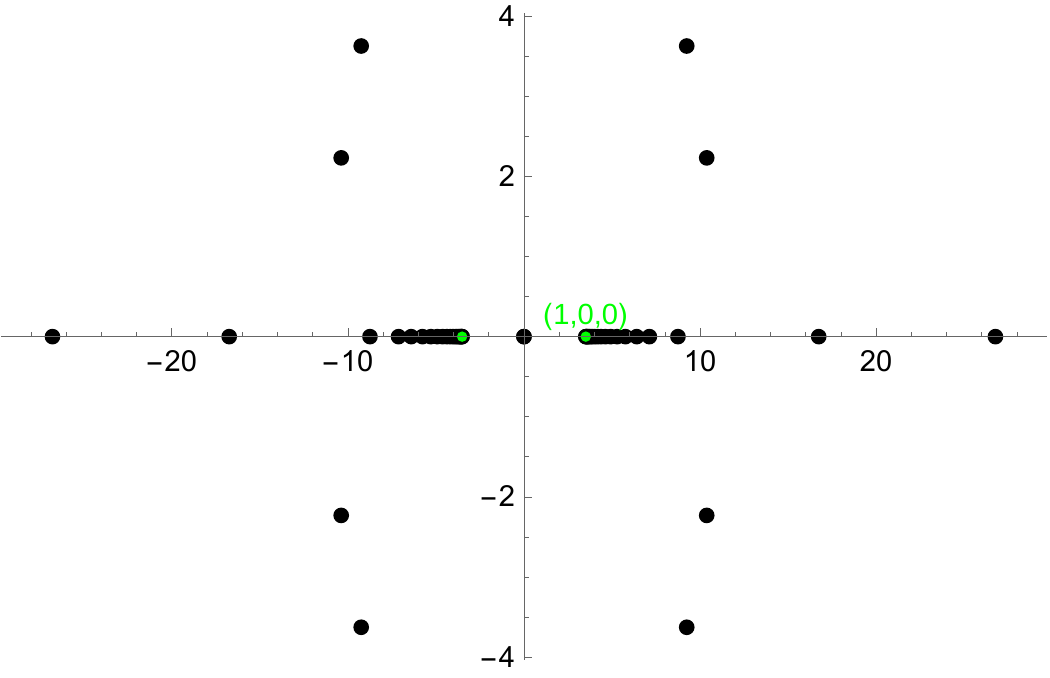}
     \includegraphics[scale=0.4]{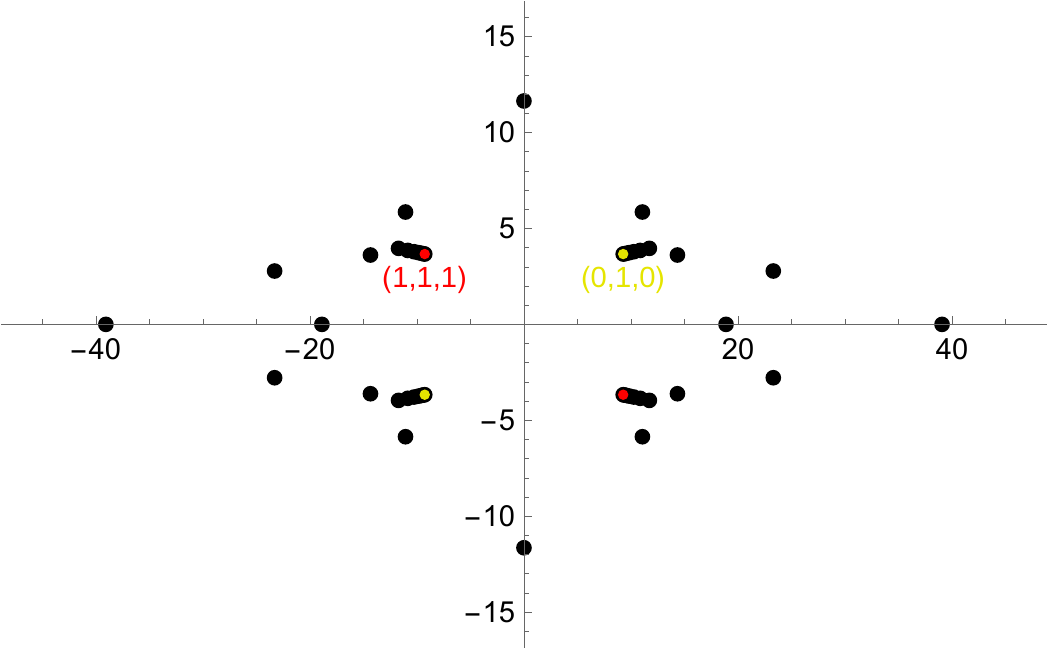}
      \includegraphics[scale=0.4]{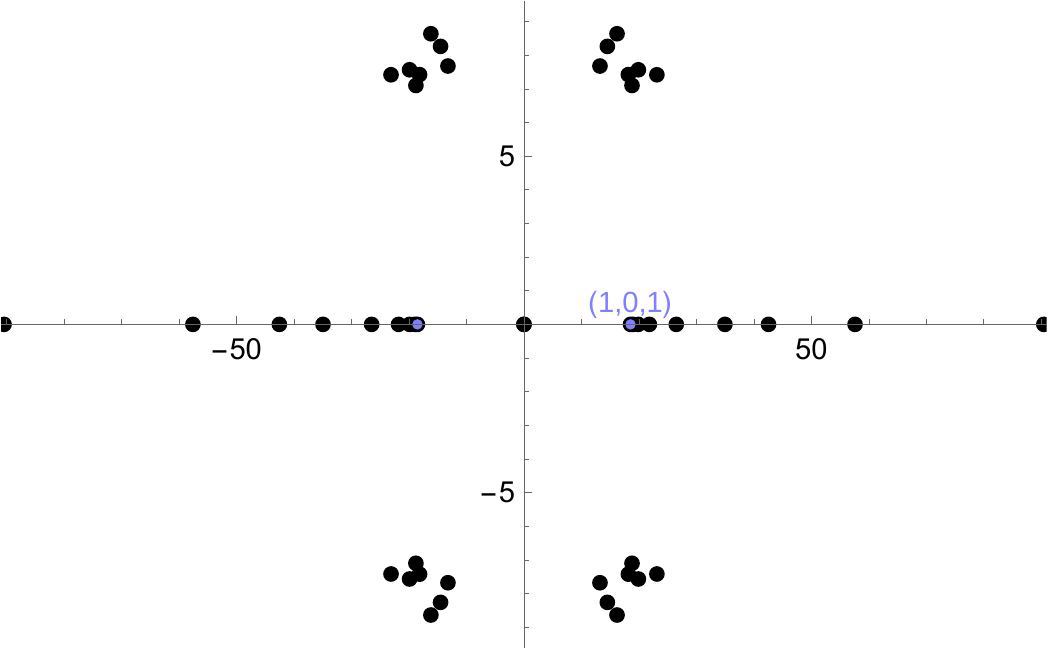}
    \caption{Borel plane of the $\cH_1$ theory at $u=1/2,c=0$ with non zero mass. From left to right we removed the previous singularities. }
    \label{fig:BPH1u=onehalf}
\end{figure}

\begin{figure}[H]
    \centering
    \includegraphics[scale=0.4]{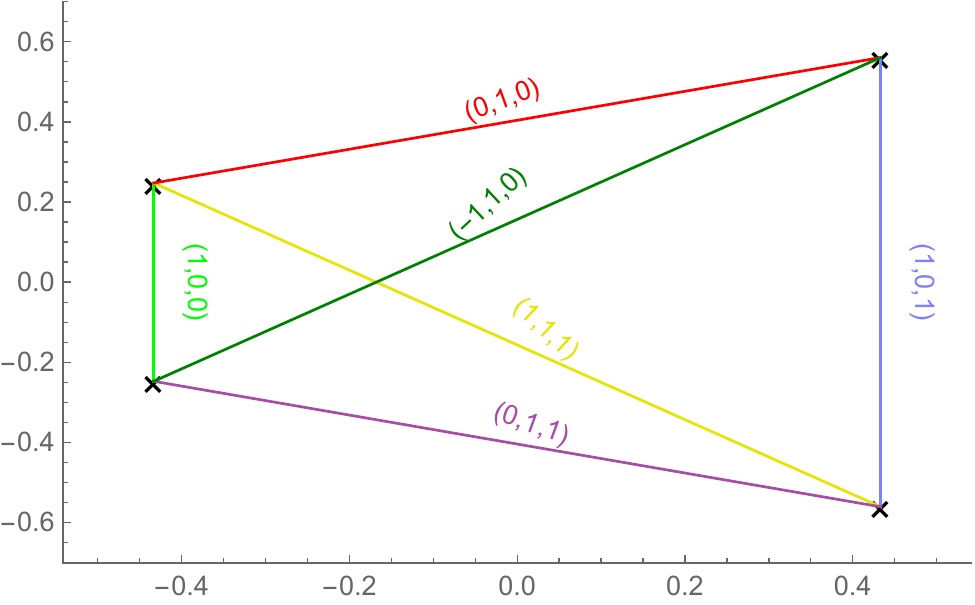}
   \caption{BPS spectrum of $\cH_1$ at $u=2,c=0$ and non zero mass.}
    \label{fig:H1BPSu=2}
\end{figure}

Our first exploration will be at $u=\frac{1}{2}$. At this point we find $4$ BPS states depicted in figure \ref{fig:BPSH1u=onehalf}. We can remove  the leading singularities in the Borel plane  and we indeed see the corresponding four singularities as depicted in  figure \ref{fig:BPH1u=onehalf}.
We next turn to the point $u=2$ for which we find $6$ BPS states as depicted in figure \ref{fig:H1BPSu=2}.

\begin{figure}[H]
    \centering
    \includegraphics[scale=0.4]{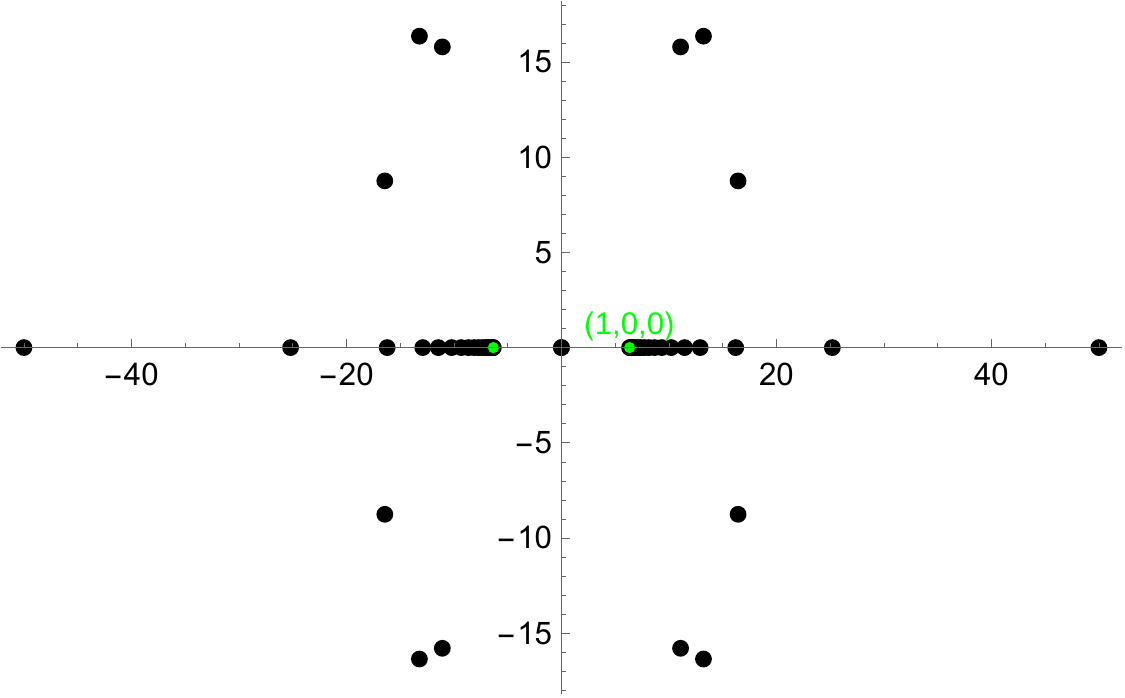}
    \includegraphics[scale=0.4]{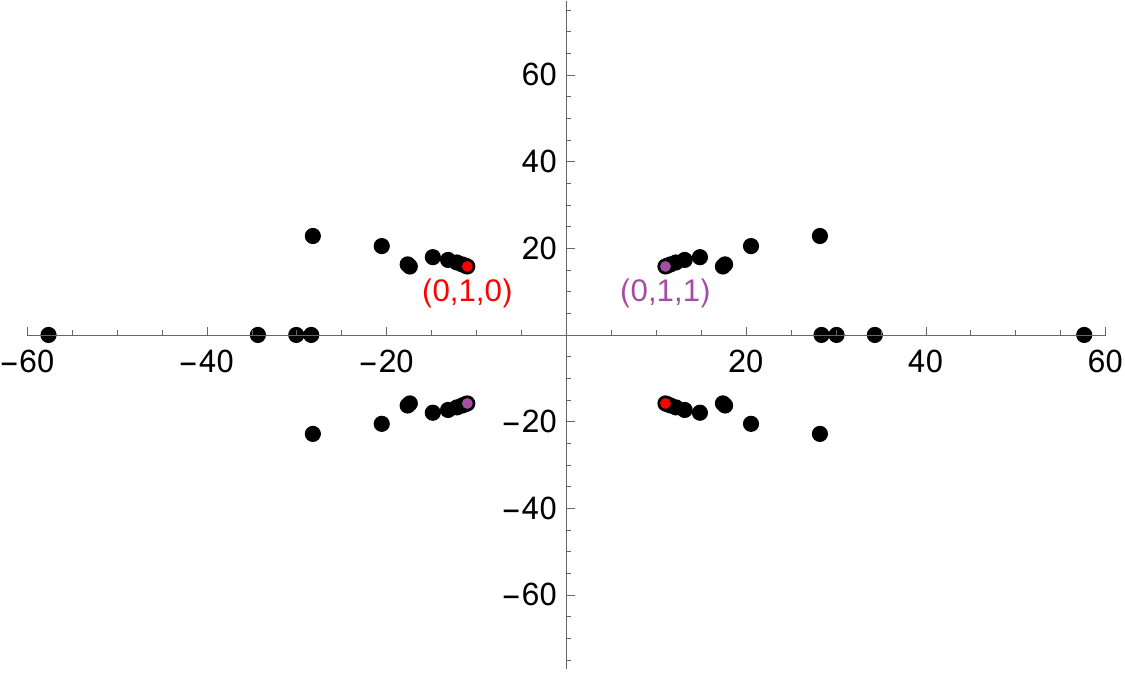}
    \includegraphics[scale=0.4]{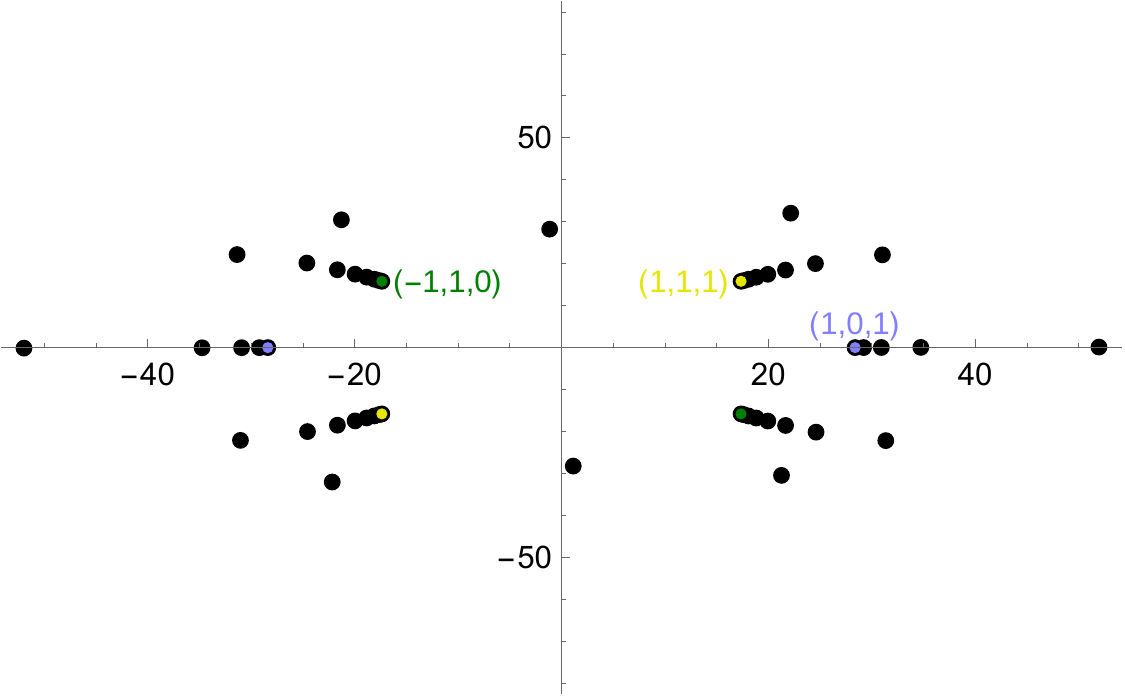}
   \caption{Borel plane of $\cH_1$ at $u=2,c=0$  and non zero mass. From left to right we removed the previous singularities}
    \label{fig:BPH1u=2}
\end{figure}

Now looking at the Borel plane we indeed spot all the corresponding singularities as depicted in figure \ref{fig:BPH1u=2}.

\newpage
\paragraph{$\cH_2$\\}

\begin{figure}[H]
    \centering
    \includegraphics[scale=0.9]{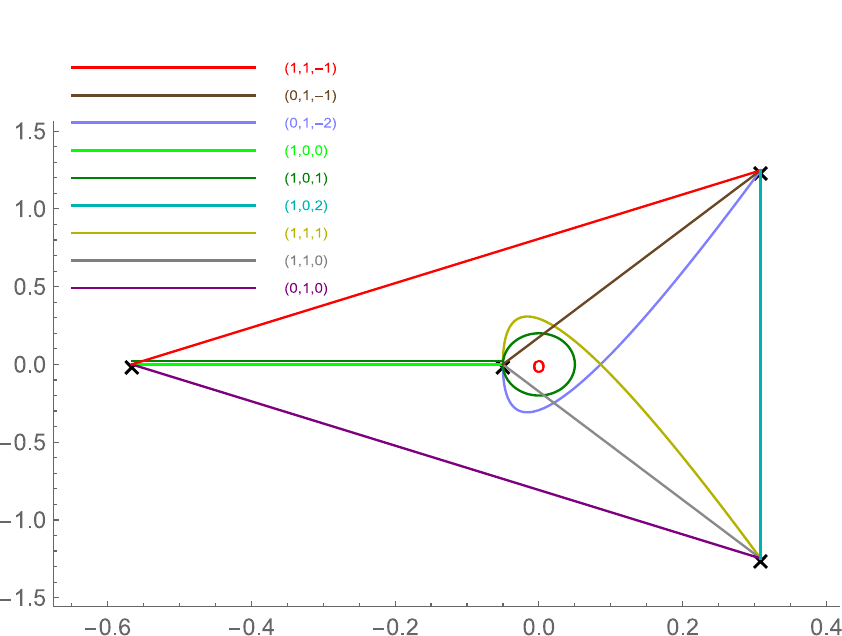}
   \caption{BPS spectrum of $\cH_2$ at $u=2,c=0$ and non zero masses. The central charges are given by $Z_{(p,q,k)}=2\pi \ii(pa+qa_D+km)$}
    \label{fig:H2BPSu=2}
\end{figure}

\begin{figure}[H]
    \centering
    \includegraphics[scale=0.4]{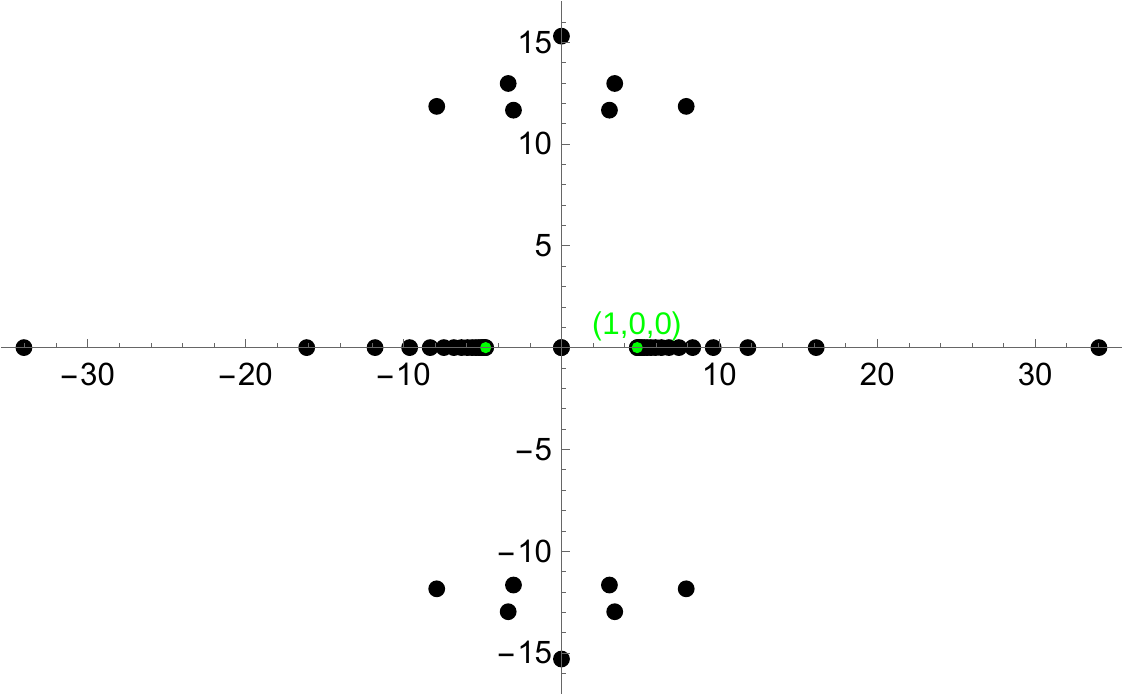}
    \includegraphics[scale=0.4]{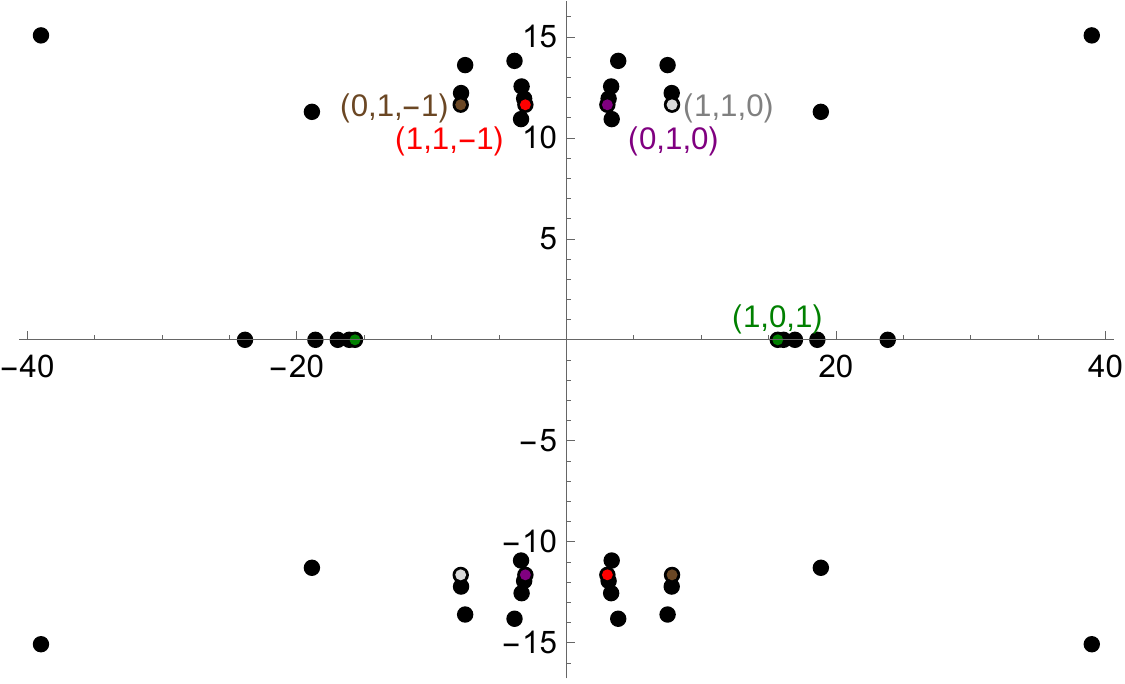}
    \includegraphics[scale=0.4]{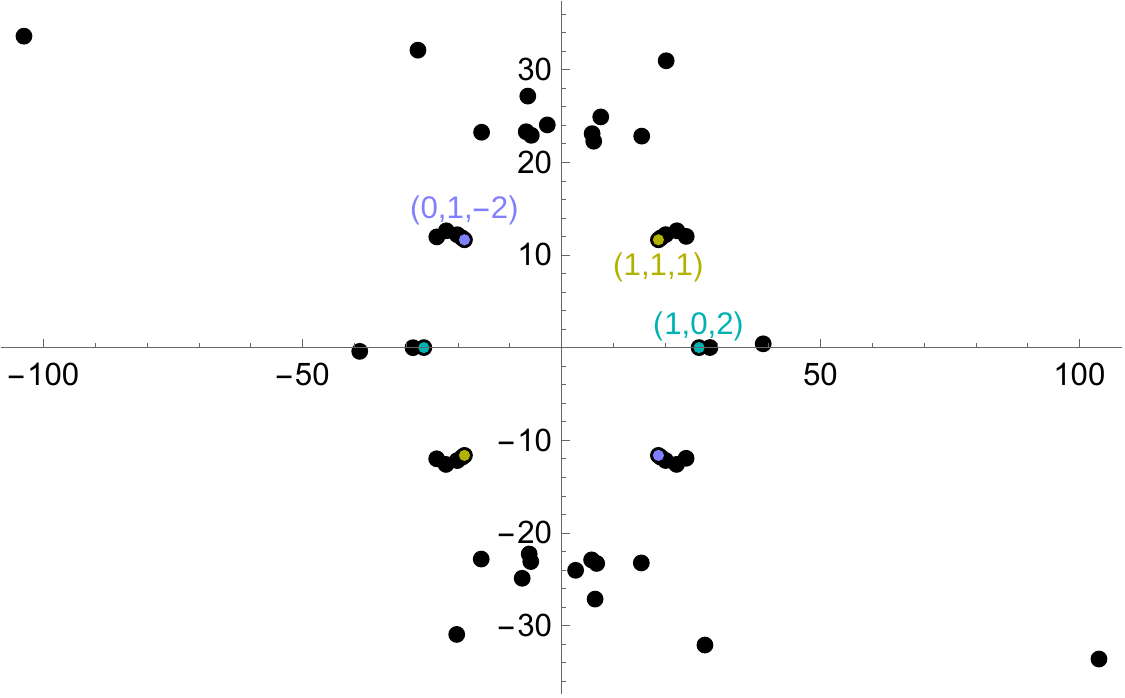}
   \caption{Borel plane of $\cH_2$ at $u=2,c=0$ and non zero masses. From left to right we removed the previous singularities  }
    \label{fig:BPH2u=2}
\end{figure}

Here we  chose the masses such that the singular points in the $u$-plane correspond to $u^4=1$. We will study the BPS spectrum and the resurgence at the point $u=2$. 
The BPS spectrum depicted in figure \ref{fig:H2BPSu=2} deserves some comments: 
\begin{itemize}
    \item The Seiberg-Witten differential of the curve has now a residue at $0$ (shown in red in  fig \ref{fig:H2BPSu=2}). Therefore two saddle connections approaching 0 differently are not equivalent, this is why there are now  two different saddle-connections linking  some pairs of zeroes.\\
    \item The loop in the Spectral network needs to be addressed: a careful study of the topology tells us that this loop is made of two types of trajectories : a two way street (thus a saddle connection) around  0 contributing to $\Omega(\gamma)=1$ and a one way  street looping around 0 which then does not contribute. Therefore all the expected Stokes constants are equal to 1.
\end{itemize}
Finally  as shown in  figure \ref{fig:BPH2u=2} we managed to spot the $9$ corresponding Borel singularities in the Borel plane and verify that the Stokes constants are indeed  equal to $1$.
\section{ Resurgence of  Seiberg-Witten theories at zero masses}\label{sec:SW}
In this section we analyse the resurgence conjecture of the massless Seiberg-Witten theories at $N_f=1,2,3$. We start by describing the BPS spectrum in section~\ref{sec:BPSspecSW}. We show in section \ref{sec:SWstronggap} that the strong coupling spectrum is completely contained in the gap conditions of the holomorphic anomaly equations. In section \ref{sec:Nek} we describe the Nekrasov formula that will be useful for the rest of the section. The section \ref{sec:1loop} studies the resurgence of the one loop factor of the Nekrasov formula. In section \ref{sec:dyons} we explore the tower of dyons in the Borel plane of the free energies. Finally in section~\ref{sec:RvsNek} we compare the Nekrasov formula and the Borel re-summation.
\subsection{BPS spectrum}\label{sec:BPSspecSW}
The full BPS spectrum of SW theories has been computed in various works such as \cite{hep-th/9602082,hep-th/9605101,hep-th/9706145,1112.3984}. In this part we recall those results  and their computations from the spectral networks point of view of \cite{Gaiotto:2012rg}.
For the massless $N_f$ theories there are exactly two BPS chambers delimited by a closed curve, the curve $ u\::\: \Im(\frac{a_D(u)}{a(u)})=0$, passing through the conifold points. The outer region is the weak coupling chamber while the inner one is the strong coupling chamber. A BPS state $\gamma$ will be described by its electric and magnetic charges $(n_e,n_m)$  such that its central charge reads $Z_{\gamma}=n_e a+n_ma_D$.
\paragraph{Strong coupling chamber}

\begin{itemize}
  \item $N_f=1$: $(n_e,n_m) = (0,1),\ (1,1),\ (2,1)$, with $\Omega = 1$ for each.
        These are permuted by the $\mathbb{Z}_3$ symmetry acting on the $u$-plane.

  \item $N_f=2$: $(n_e,n_m) = (0,1)$ and $(1,1)$ with $\Omega = 2$. They are related by the $\mathbb{Z}_2$ symmetry acting on the $u$-plane.

  \item $N_f=3$: $(n_e,n_m) = (0,1)$ with $\Omega = 4$ and $(1,-2)$
    with $\Omega = 1$.
\end{itemize}

\begin{figure}[h!]
    \centering
    \includegraphics[scale=0.3,valign=c]{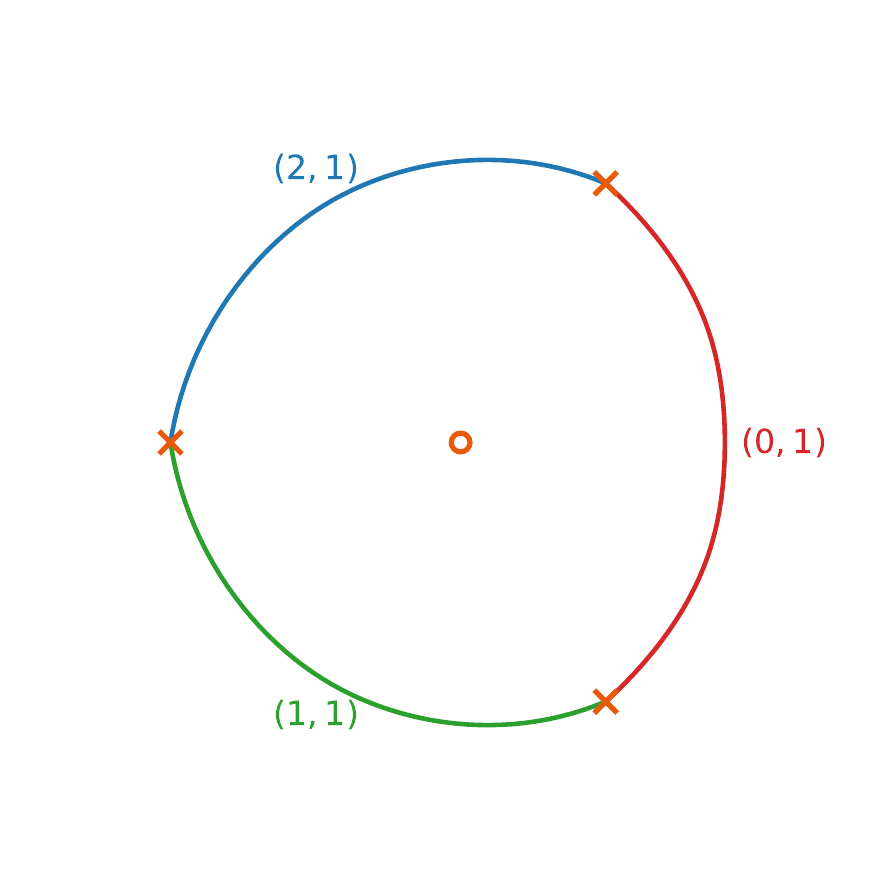}
    \includegraphics[scale=0.3,valign=c]{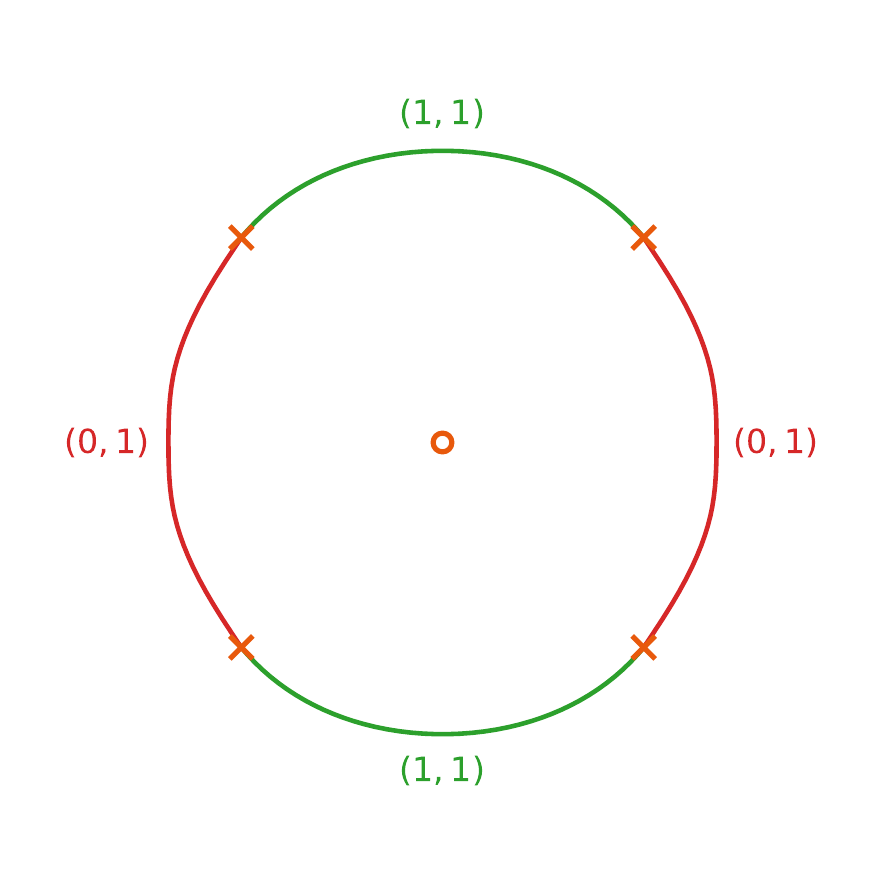}
    \includegraphics[scale=0.3,valign=c]{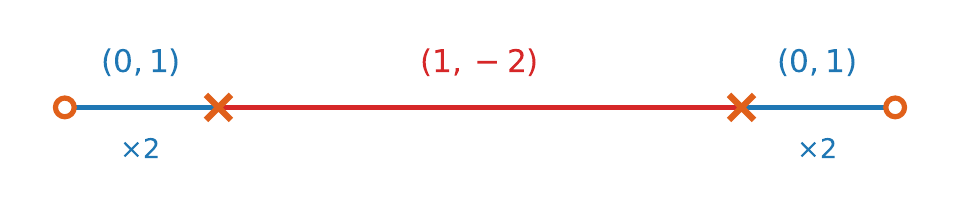}
    \caption{The strong coupling BPS spectrum of massless SW theories $N_f=1,2,3$ in terms of saddle connections.}
    \label{fig:strongspecSW}
    
\end{figure}

\begin{figure}[h!]
    \centering
    \includegraphics[trim=180 180 150 110,clip, scale=0.15]{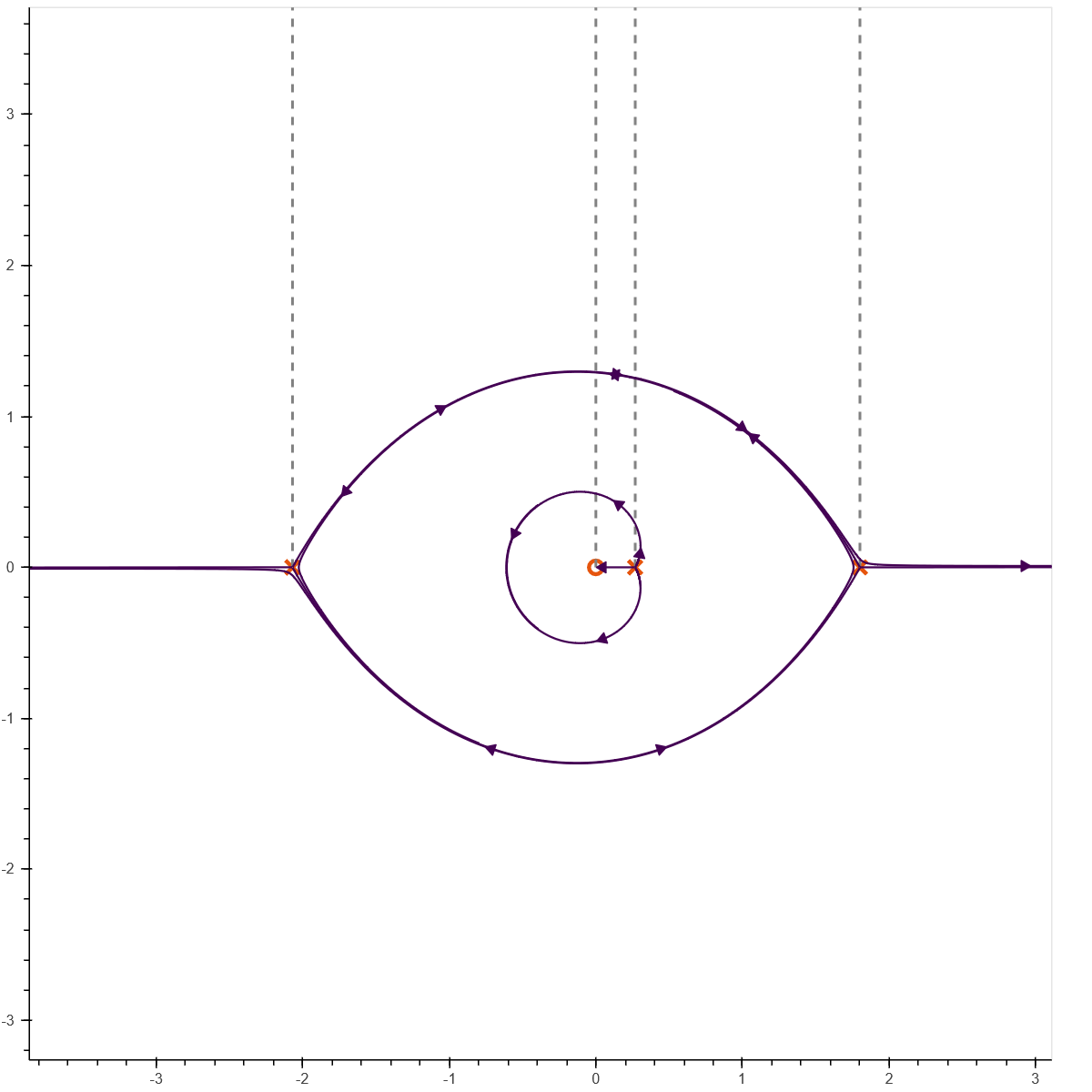}
     \includegraphics[scale=0.07]{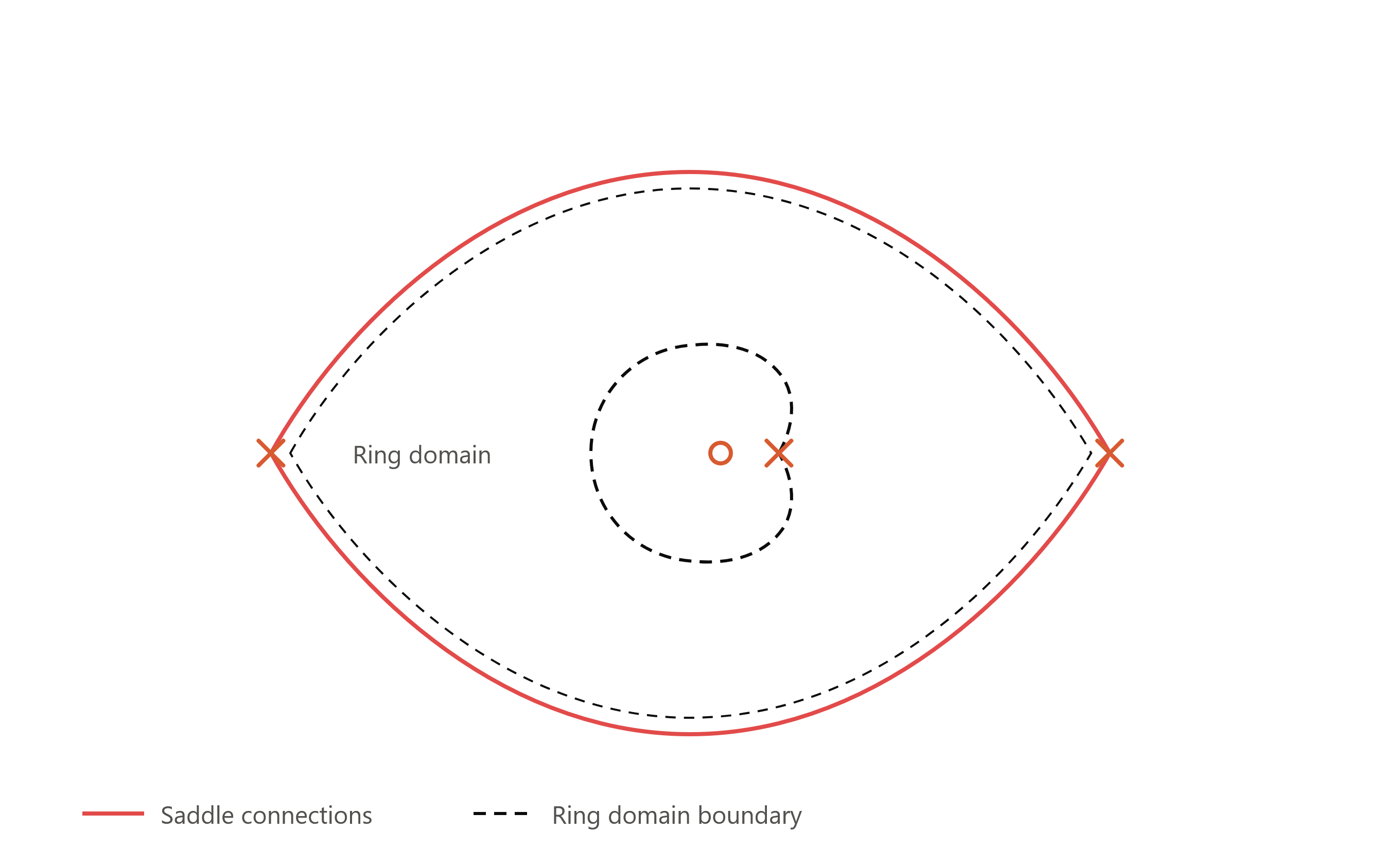}
    \caption{Left: The spectral network for $N_f=1$ at weak coupling. Right: Its representation.  The red lines are the saddle connections contributing to the state $(1,0)$.}
    \label{fig:ringNf=1}
\end{figure}

All those states arise from saddle connections.
The corresponding BPS spectrum pictured  using saddle connections (following the conventions of section \ref{sec:ADborelplane}) is given in figure \ref{fig:strongspecSW}. Note that for $N_f=3$ the  red saddle  connections  (with end points being  the regular punctures at $0,1$) come with a multiplicity 2 leading to a DT invariant of $4$ for $(0,1)$. To see this multiplicity one can take the zero mass limit from the  spectral network at small masses, we show that in appendix \ref{ap:massesNf3}.
\paragraph{The weak coupling chamber}
The weak coupling chambers  differ from the previous chambers we studied by two important facts:  \begin{itemize}
    \item The chamber is not finite.
    \item The BPS chambers contain a ring domain corresponding to the $W$-Boson of charge $(2,0)$. In the massless case the same spectral network contains saddle connections all carrying the gauge boson charge $(1,0)$.
\end{itemize}
In our normalizations the ring domains appear at $\theta=0\,(N_f=1,2),\  \pi/2\, (N_f=3)$  for $u=2$. Let us discuss a bit more the corresponding spectral networks and the states they contain for the three theories. First, as for the AD case, we will simplify the network by showing only the saddle connections as full colored lines with the associated charge and the boundaries of the ring domain as dashed lines. For $N_f=1$ we show in figure \ref{fig:ringNf=1}  how we go from the spectral network to this simplified picture. 

\begin{figure}[h!]
    \centering
    \includegraphics[scale=0.1]{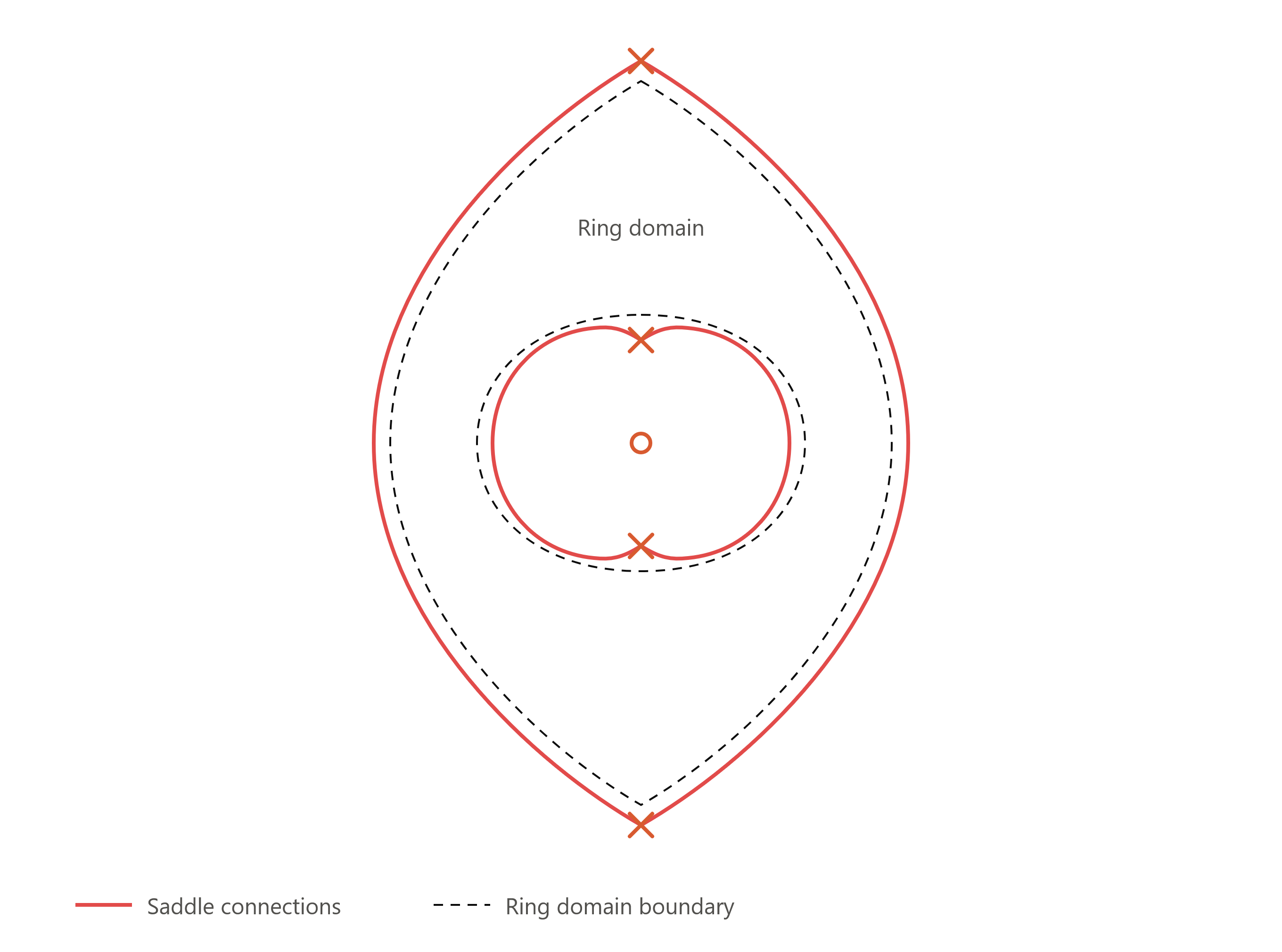}
    \caption{The simplified spectral network at $\theta=0$ at weak coupling for the massless $N_f=2$ theory. The red lines are the saddle connections contributing to the state $(1,0)$}
    \label{fig:ringNf=2}
\end{figure}

The $N_f=2$  spectral network at $\theta=0$, pictured in figure \ref{fig:ringNf=2}, is almost the same as the $N_f=1$ but with extra saddle connections as the inner boundaries.

\begin{figure}[h!]
    \centering
    \includegraphics[scale=0.1]{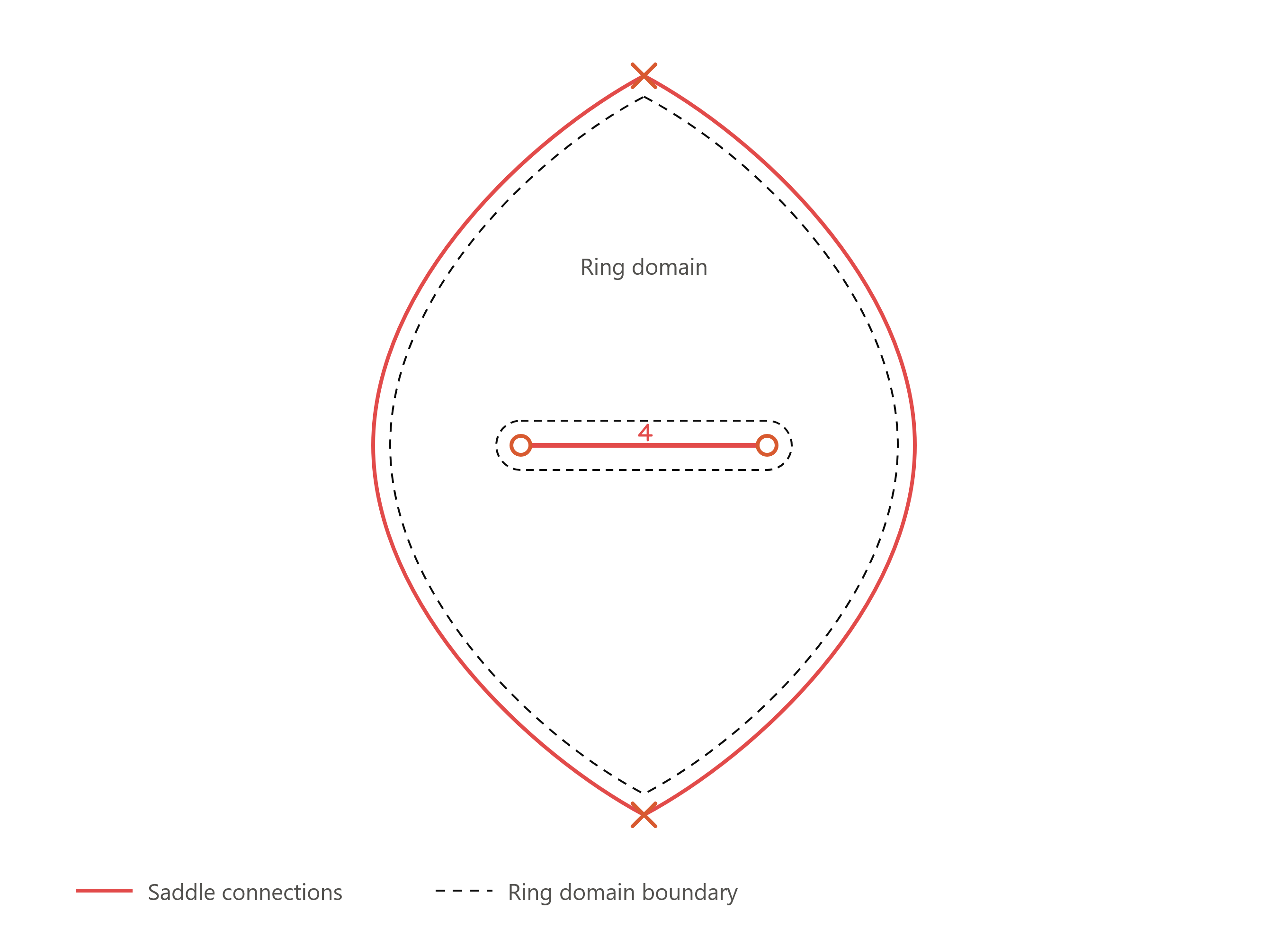}
    \caption{The simplified spectral network at $\theta=\pi/2$ at weak coupling for the massless $N_f=3$ theory. The red lines are the saddle connections contributing to the state $(1,0)$. The inner line comes with a multiplicity of 4 as explained in \ref{ap:massesNf3}.}
    \label{fig:ringNf=3}
\end{figure}

As in the strong coupling spectrum the $N_f=3$ case deserves some care: $\lambda$  also has regular punctures  at $0,1$ which are also branch points from which saddle connections can emanate.  In appendix \ref{ap:massesNf3}  we take the limit from the  massive theory  to the massless one and show that at $\theta=\frac{\pi}{2}$ there are 4 saddle trajectories between $0$ and $1$ as expected from our exposition in section \ref{sec:SN}. The resulting picture is given in figure \ref{fig:ringNf=3}.

In the end the BPS multiplicities for the Gauge bosons can be easily read from those pictures and they equal 
\begin{equation}
    \Omega(\gamma_{\text{gauge}})=2N_f.
\end{equation}

\begin{figure}[h!]
    \centering
    \includegraphics[scale=0.15]{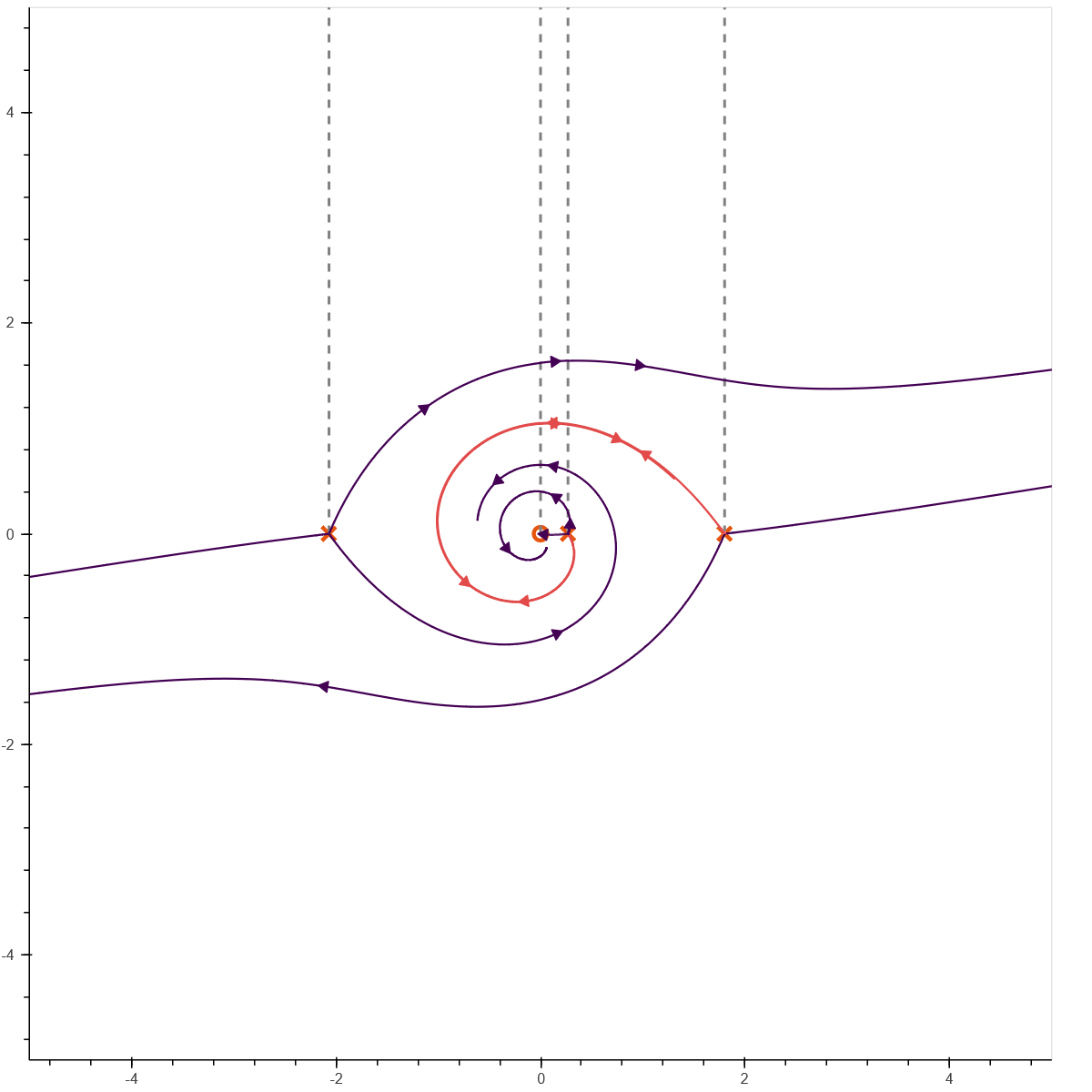}
    \includegraphics[scale=0.15]{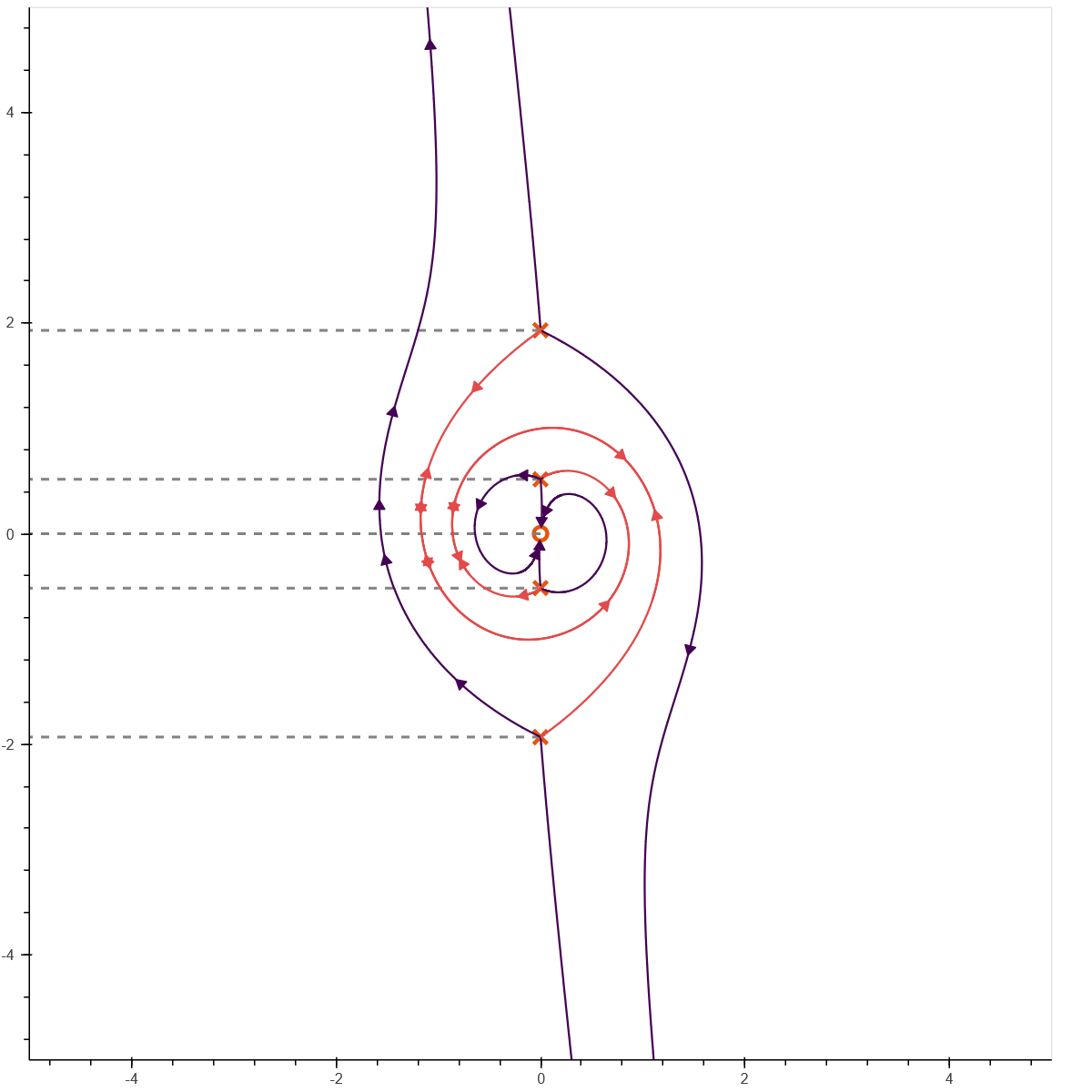}
    \caption{Spectral networks corresponding to the states $(2,1)$ at $u=2$ for $N_f=1$(left) and $N_f=2$(right). The saddle connections are colored in red. }
    \label{fig:dyonsNf12}
  \end{figure}

Varying the angle $\theta$ one ends up with infinite families  of critical angles $\theta_n$ corresponding to saddle trajectories wrapping $n$ times around the singular points. Those BPS states correspond to towers of dyons whose charges and multiplicities in the massless cases  are given by \begin{itemize}
\item $N_f=1$: the states $\gamma=(n,1)$ for $n\in\mathbb{Z}$, which come with multiplicity $\Omega=1$.
\item $N_f=2$: the states $\gamma=(n,1)$ for $n\in\mathbb{Z}$, which come with multiplicity $\Omega=2$.
\item $N_f=3$: the states $\gamma=(n,1)$ for $n\in\mathbb{Z}$, which come with multiplicity $\Omega=4$, and the states $\gamma=(2n+1,2)$ for $n\in\mathbb{Z}$, which come with multiplicity $\Omega=1$.
\end{itemize}
As an illustration we show the spectral networks for the states $(2,1) $  of $N_f=1$ and $(2,1) $  of $N_f=2$ in figure \ref{fig:dyonsNf12}.
  
\subsection{The Strong coupling spectrum and the gap
  conditions}\label{sec:SWstronggap}

Looking at  table \ref{tab:HAESW}, the spectrum of BPS states we found in the strong coupling regions are exactly the set of BPS states having zero mass at some of the conifold points.  Moreover the number $n$ for  the corresponding gap condition exactly equals the BPS invariant of the vanishing cycle, i.e.\ \begin{align}
    &\textit{In a frame where the corresponding conifold cycle $\gamma_c$ is an A-period:} \nn
    &\cF_g(t_{\gamma_c})=\Omega(\gamma_c)\frac{B_{2g}}{2g(2g-2)}\frac{1}{(t_{\gamma_c})^{2g-2}}+\text{reg},\quad t_{\gamma_c}=\frac{Z_{\gamma_c}}{2\pi\ii}.
\end{align}
It is easy to study the resurgence of the explicit term of this
equation: it has singularities at
$\omega= \pm \ell  Z_{\gamma_c}$ and assuming the regular part
does not contribute to those singularities we can easily compute (see
for instance
\cite{Pasquetti:2009stokes,Bridgeland:2016nqw,Alim:2021structures})
that the corresponding Stokes automorphism reads \begin{equation}
  \mathfrak{S}_{\gamma_c}(\cF)=\cF+\Omega(\gamma_c)\log(\Phi_1(-t_{\gamma_c}/g_s))\Rightarrow
  \mathfrak{S}_{\gamma_c}(\cZ)=\Phi_1(-t_{\gamma_c}/g_s)^{\Omega(\gamma_c)}\cZ,
    \label{eq:stokesgap}
\end{equation}
which is compatible with the conjecture on the resurgence of topological string \eqref{eq:stokesconjecture}. 
Under the assumption that the Stokes action is transported by
  the wave-function transformation between frames \footnote{This assumption is proven in the coming paper \cite{Douaud:2026jum}}, the conifold jump
  \eqref{eq:stokesgap} takes the following operator form in the new
  frame \cite{Iwaki:2023cek,Marino:2024tbx, Douaud:2026jum},
\begin{equation}
   \mathfrak{S}_{\gamma_c}\cZ(\nu)=\Phi_1^{\Omega(\gamma_c)}\left(-\frac{p_c \nu+q_c\frac{ g_s^2}{2\pi\ii}\partial_\nu}{g_s}\right)\cZ(\nu),         \label{eq:stokesc}
\end{equation}
where $\gamma_c=p_c \gamma_A+ q_c\gamma_B$ in the given frame. 
The gap conditions thus predict the  non-perturbative contributions of the cycles that vanish at the conifold points which give the complete strong-coupling Stokes spectrum.

\subsection{Nekrasov partition function}\label{sec:Nek}

One can compute the partition function of the SW theories using instanton counting. The  Nekrasov instanton partition function is given by \begin{equation}
    \cZ^{\text{Nek}}(a,\epsilon_1,\epsilon_2,\Lambda,m_i)=\cZ^{\text{1-loop}}(a,\epsilon_1,\epsilon_2,\Lambda,m_i)\cZ^{\text{inst}}(a,\epsilon_1,\epsilon_2,\Lambda,m_i),
\end{equation}
where $a$ is the A-period in the weak coupling frame, $\epsilon_{1,2}$ are the Omega background parameters, $\Lambda$ and $m_i$ the usual scale and mass parameters.

We will be interested in the topological string phase, i.e. the self dual phase: $\epsilon_1=-\epsilon_2=g_s$.
In that phase the one loop partition function reads  \cite{Nekrasov:2002qd,Nekrasov:2003rj}:\begin{equation}
\cZ^{\text{1-loop}}=\exp\!\left[-\gamma_{g_s}(2a;\Lambda)-\gamma_{g_s}(-2a;\Lambda)
+\sum_{f=1}^{N_f}\Big(\gamma_{g_s}(a+m_f;\Lambda)+\gamma_{g_s}(-a+m_f;\Lambda)\Big)\right],
\end{equation}
where $\gamma_{g_s} $ has an expansion in $g_s$ given by
\begin{equation}
\gamma_{g_s}(x;\Lambda)
=\frac{1}{g_s^{2}}\left(\frac{1}{2}\,x^{2}\log\frac{x}{\Lambda}-\frac{3}{4}\,x^{2}\right)
-\frac{1}{12}\log\frac{x}{\Lambda}
+\sum_{g\ge 2}\frac{B_{2g}}{2g\,(2g-2)}\left(\frac{g_s}{x}\right)^{2g-2}.
\end{equation}
The instanton term is more complicated, it takes the form  \cite{Nekrasov:2002qd,Nekrasov:2003rj}\begin{equation}
    \cZ^{\text{inst}}=\sum_{Y_1,Y_2}\Lambda^{(4-N_f)(\abs{Y_1}+\abs{Y_2})}Z_{Y_1Y_2}(a,g_s,m_i),
\end{equation}
where $Y_{1,2}$ are Young diagrams.

We give the explicit form for the coefficients $Z_{Y_1,Y_2}$  in appendix \ref{ap:Nek}. Let us just note that $Z_{Y_1,Y_2}$ is a rational function of $g_s$, $a$ and $m_i$ with poles in $g_s$ located at \begin{equation}
    g_s^*=2a/k,\quad k\in \mathbb{Z}.
 \end{equation}
 Finally in the right normalizations, the $g_s$ expansion of $\log\cZ^{\text{Nek}}$ gives the topological string free energies in the $a$ frame when $u$ is in the weak coupling chamber i.e.\begin{equation}
     \log\cZ^{\text{Nek}}(a(u),g_s,\Lambda,m_i)\simeq \sum_{g\geq 0}g_s^{2g-2}\cF^{\text{HAE}}_g(a(u),\Lambda,m_i), \quad \text{$u$ in the weak coupling chamber}.
 \end{equation}
 \subsection{Resurgence of the one loop factor}\label{sec:1loop}
The Borel singularities of the one loop factor are easy to compute. The $g\geq 2$ terms are of the same form as the gap formula \begin{equation}
    \sum_{g\ge 2}\frac{B_{2g}}{2g\,(2g-2)}\left(\frac{g_s}{x}\right)^{2g-2}.
\end{equation}
So as discussed in section \ref{sec:SWstronggap}, the Borel singularities of $\cF^{\text{1-loop}}=\log(\cZ^{\text{1-loop}})$ are located at multiples of the primitive singularities  $\omega_{\gamma}$ located at \begin{equation}
  \omega_{\gamma}\in 2\pi \ii\{ \pm 2a,\pm (a+ m_i),\pm(a- m_i)\}=\pm Z_{\gamma}\quad \text{for} \,\gamma \in \{(2,0,0),(1,0,0)\pm\gamma_f^i\}
\end{equation}
and the Stokes automorphism is simply given by \begin{equation}
    \mathfrak{S}_{\gamma}(\cF^{\text{1-loop}})=\cF^{\text{1-loop}}+\mathrm{S}_{\gamma}\log(\Phi_1(-\frac{\omega_{\gamma}}{2\pi \ii g_s})),
\end{equation}
with $\Phi_1$ the quantum di-logarithm as defined in \eqref{eq:stokesconjecture} and the Stokes constants are given by \begin{align}
    &\mathrm{S}_{\gamma}=-2 \quad\text{if}\quad\gamma=(2,0,0) \\
    & \mathrm{S}_{\gamma}= 1\quad \text{else}.
\end{align} 
The $-2$ is the DT invariant of the $W$ Boson which in terms of spectral network is realized as the ring domain. $1$ also corresponds to the DT invariants of the gauge bosons states  which are represented as saddle connections in the spectral network framework. 

Note that in the massless limit the singularities at $\ell(a\pm m_i)$ all come together into one ray of singularities located at $\pm \ell a $  with Stokes constant $2\times N_f$, which is the result we found in the analysis of section \ref{sec:BPSspecSW}.

So as in the case of the gap conditions, the one-loop terms "contain" the part of the conjecture \eqref{eq:stokesconjecture} concerning the W and gauge bosons.

\subsection{$s_{\theta}\cF^{\textnormal{HAE}}\overset{?}{=}\cF^{\textnormal{Nek}}$}\label{sec:RvsNek}

The Nekrasov  partition function gives $\cF$ as an expansion in $\Lambda$ with coefficients exact in $g_s$. $\cF^{\text{Nek}}$ is a well defined function of $g_s$, i.e.\ evaluating the coefficients of the $\Lambda$-expansion at  a value of $g_s$ outside their poles and doing the (convergent \footnote{see \cite{Arnaudo:2022ivo, Felder:2017rgg} for a discussion on the convergence of the Nekrasov formula}) sum in powers of $\Lambda$ gives a finite result.  So $\cF^{\text{Nek}}$ is a non-perturbative completion of $\cF^{\text{HAE}}$: it is a well defined function of $g_s$ whose Taylor's expansion around $g_s=0$ does not converge and equals $\cF^{\text{HAE}}$ as an asymptotic series.
As discussed in section \ref{sec:resurgencetools}, Resurgence theory provides a natural completion of an asymptotic series: the Borel re-summation along a non-critical angle $\theta$, $s_{\theta}(\cF^{\text{HAE}})$.
Given those two facts a natural question is: Is there at weak coupling  an angle $\theta(u)$ such that $s_{\theta(u)}(\cF^{\text{HAE}})=\cF^{\text{Nek}}$?
 
For pure $SU(2)$ and for $N_f=1$, analogous comparisons have been made for Borel-resummed quantum periods and instanton calculus in the Nekrasov--Shatashvili limit \cite{Grassi:2019coc,Grassi:2021wpw}. Trans-series solutions of the Nekrasov--Shatashvili holomorphic anomaly equations give a broader framework for the resurgence of quantum periods \cite{Gu:2022periods}. These comparisons motivate testing the self-dual free energy on the $W$-boson ray $\theta_b(u)=\arg(2\pi\ii a(u))$. \footnote{We thank A. Grassi for suggesting a comparison in the self-dual limit.}
 
 On this  ray the Borel re-summation of the one-loop part is ambiguous  so to simplify the discussion we will remove it from the discussion on both sides of the equation. Finally the genus $1$ and genus $0$ terms should not enter the discussion so we will compare in the massless limit 
 \begin{equation}
   \tilde{\cF}^{\text{Inst}}(a(u),g_s)\quad\text{against}\quad s_{\theta_b(u)}\left(\sum_{g\geq 2}g_s^{2g-2} \tilde{\cF}^{\text{HAE}}_g(a(u))\right),
      \label{eq:instvsres}
\end{equation}
where 
\begin{equation}
   \tilde{\cF}^{\text{Inst}}=\cF^{\text{Inst}}-\frac{\cF_0}{g_s^2}-\cF_1,\quad  \tilde{\cF}^{\text{HAE}}_g=\cF^{\text{HAE}}_g-\cF_g^{\text{1-loop}}.
\end{equation}
If they are not equal we should expect  physically those two completions to differ by non-perturbative terms of the form $\ee^{-\frac{2\pi \ii( n a + q a_D)}{g_s}}$. For the values of $u$ and $g_s$  we will use, we will evaluate the order of magnitude of such terms. In particular taking $\vert g_s\vert $ to be large at fixed $u$ will send the non-perturbative term to order $O(1)$.
In table \ref{tab:tab:instvsres} we show the comparison for the three theories for various combinations of $g_s$ and $u$.
\begin{table}[h!]
    \centering
    \resizebox{\linewidth}{!}{
    \begin{tabular}{cccccc}\toprule
     Theory & $u$ & $g_s$ & $\tilde{\cF}^{\text{Inst}}$ & $O\big(\tilde{\cF}^{\text{Inst}} - s_{\theta_b(u)}\tilde{\cF}^{\text{HAE}}\big)$ & $O\big(\ee^{-\frac{2\pi \ii (n a + q a_D)}{g_s}}\big)$ \\
     \midrule
     \multirow{2}{*}{$N_f=1$} & $1000$ & $100$ & $-6.99\times 10^{-12}$ & $10^{-21}$ & $10^{-2}$ \\
                              & $100\,\ii$ & $10\,\ee^{\ii\theta_b(u)}$ & $3.43\times 10^{-15} - 1.20\times 10^{-9}\,\ii$ & $10^{-32}$ & $10^{-6}$ \\
     \hline
     \multirow{2}{*}{$N_f=2$} & $100\,\ee^{\ii \pi/3}$ & $10$ & $3.34\times 10^{-7} + 1.26\times 10^{-8}\,\ii$ & $10^{-27}$ & $10^{-7}$ \\
                              & $10^6$ & $1000$ & $-3.27\times 10^{-15}$ & $10^{-58}$ & $10^{-8}$ \\
     \hline
     \multirow{2}{*}{$N_f=3$} & $10^6$ & $-1000$ & $1.77\times 10^{-8}$ & $10^{-31}$ & $10^{-6}$ \\
                              & $100\,\ee^{\ii \pi/7}$ & $10\,\ee^{\ii\theta_b(u)}$ & $1.60\times 10^{-4} - 7.69\times 10^{-5}\,\ii$ & $10^{-58}$ & $10^{-8}$ \\
     \bottomrule
    \end{tabular}}
    \caption{Comparison between $\tilde{\cF}^{\text{Inst}}$ and $s_{\theta_b(u)}\tilde{\cF}^{\text{HAE}}$ for the $N_f=1,2,3$ SW theories and for various values of $g_s$ and $u$. $\tilde{\cF}^{\text{Inst}}$ is computed up to order $10$ in $\Lambda$ and $s_{\theta_b(u)}\tilde{\cF}^{\text{HAE}}$ is computed with $\cF_g^{\text{HAE}}$ up to $g_{\max}=50$.}
    \label{tab:tab:instvsres}
\end{table}

 We indeed find a very good numerical agreement between the two sides of  \eqref{eq:instvsres}. This leads to the natural conjecture \begin{equation}
    \tilde{\cF}^{\text{Inst}}(a(u),g_s)= s_{\theta_b(u)}(\sum_{g\geq 2}g_s^{2g-2} \tilde{\cF}^{\text{HAE}}_g(a(u))).
\end{equation}

One could ask whether such a comparison can be carried out in the 5d case of local $\IF_0$, where the Nekrasov partition function lifts to a K-theoretic partition function. However, the 5d uplift comes with a dense set of poles on the real axis of the string coupling, at $g_s \in 2\pi\IQ$, as is evident from the Gopakumar-Vafa formula of topological string free energy \cite{Gopakumar:1998ii}, which makes the
partition function an ill-defined candidate for a non-perturbative completion. In fact, curing this pole problem was one of the motivations that led to the TS/ST correspondence \cite{Grassi:2014spectral}. The TS/ST correspondence provides a well-defined non-perturbative completion of the topological string partition function  on local $\IF_0$. The Borel resummation of the genus expansion was compared in details with the TS/ST partition function  for local $\IP^2$ in \cite{Couso-Santamaria:2016vwq}. We expect the observation made for local $\IP^2$ to extend naturally to local
$\IF_0$: the two non-perturbative partition functions, namely the Borel
resummation and the TS/ST partition function, should differ by exponentially
small terms of the form $\ee^{-\frac{\omega}{g_s}}$.
\newpage
\subsection{The tower of dyons in the Borel plane}\label{sec:dyons}

\begin{figure}[h!]
    \centering
        \includegraphics[scale=0.5]{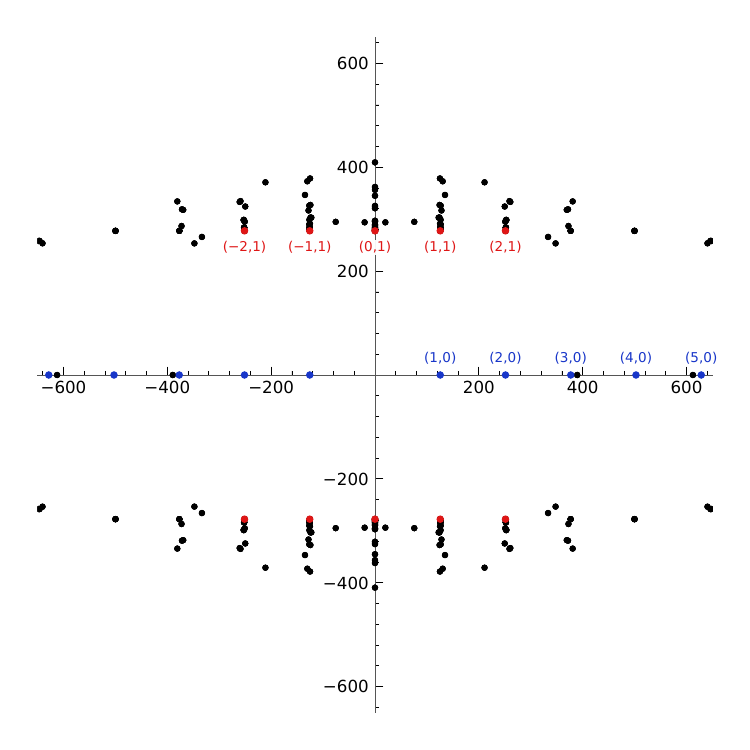}
    \includegraphics[scale=0.5]{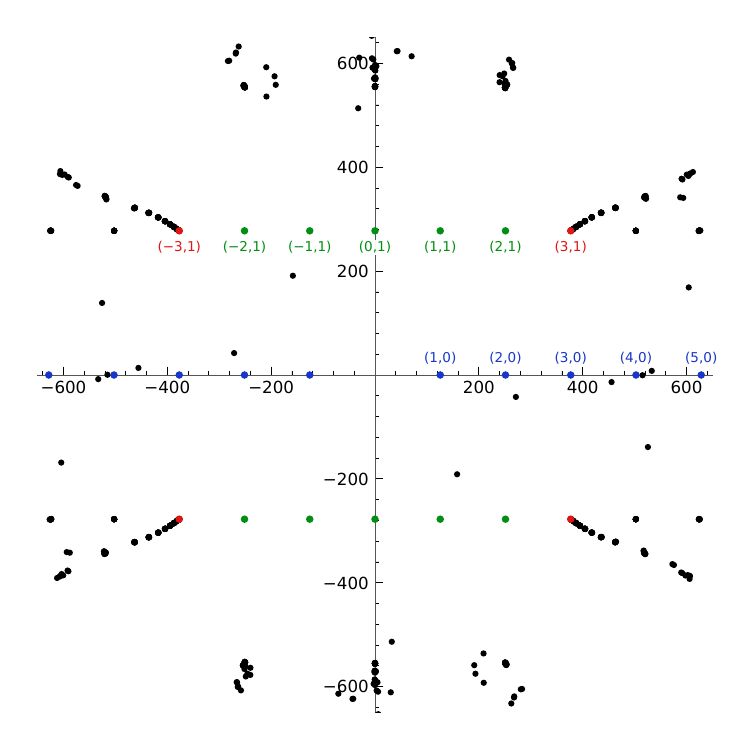}
    \caption{Borel plane of $\cF^{\rm Inst}$ for SW $N_f=1$ at $u=100$, with maximum genus $90$. Red points are singularities associated to the charges $(\pm n,1)$ with $n=0,1,2,3$.  The right panel is obtained by removing the contributions of the singularities (up to $\abs{n}=2$) of the left panel.}
    \label{fig:dyonsBP}
\end{figure}

\begin{figure}[h!]
    \centering
    \includegraphics[width=0.8\linewidth]{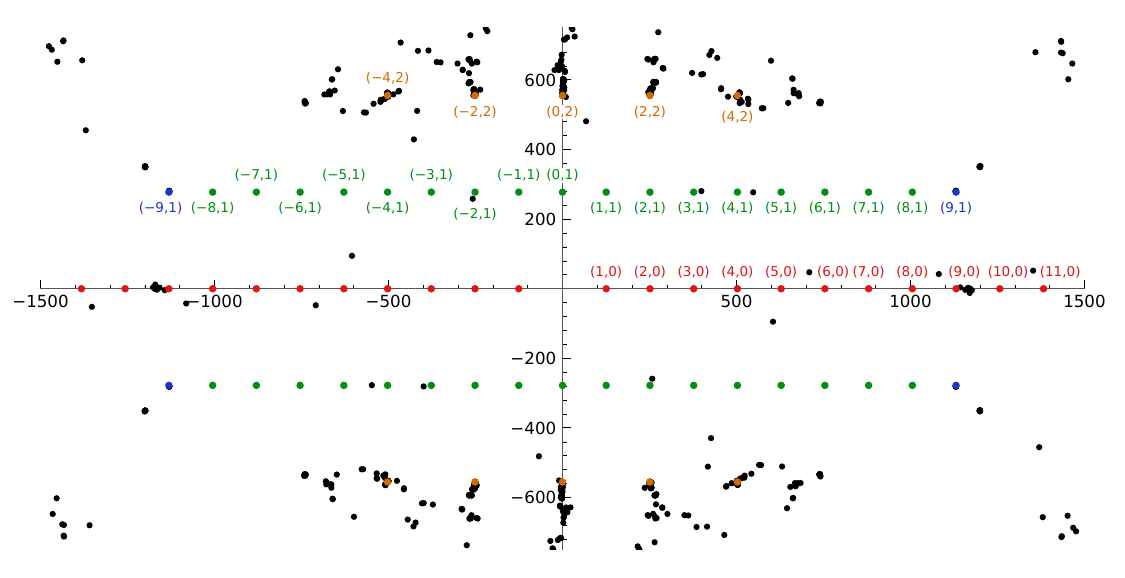}
    \caption{Borel planes of $N_f=1$ at $u=100$ and $g_{\text{max}}=90$. The singularities of charges $\pm(\pm n, 1)$ are removed up to $n=8$, and the associated Stokes constants are all equal to 1. }
    \label{fig:Nf=1BPdyonsfinal}
\end{figure}

As seen in section \ref{sec:1loop} the one loop factor already provides the contributions to the conjecture from the $W$-boson and the gauge bosons for which the central charges are multiples of $a$. In particular in the weak-coupling frame (the frame where $a$ is an A period) those singularities have a particularly simple Stokes automorphism (no derivative in \eqref{eq:stokesconjecture}). If the conjecture on the resurgence of topological string theory is true we should be able to see in the Borel plane the contributions from the dyons discussed in section \ref{sec:BPSspecSW}, which should have a non trivial Stokes automorphism. Those singularities come from the Borel analysis of the $g_s$ expansion of $\log(\cZ^{\text{inst}})$. Let us take $N_f=1$ as an example. Before removing any singularities we can see the singularities associated to $\pm(n,1)$ with $n=0,\pm1,\pm2$ as pictured in the left panel of figure \ref{fig:dyonsBP}. We can verify that their Stokes constants are indeed 1 as expected. Then we can remove the contributions from those singularities to uncover the ones sitting at $\pm(\pm3,1)$ as pictured in the right panel of figure \ref{fig:dyonsBP}. By using more values for  the $\cF_g$ we can get more precision and see the towers of dyons up to $\abs{n}=8$. The final Borel plane where all those values are removed is given in figure \ref{fig:Nf=1BPdyonsfinal}. 

We find similar results for $N_f=2$ and $N_f=3$, the final Borel planes are given in appendix \ref{app:dyons}.
\newpage
\section{The lift to $5$-d gauge theory: Resurgence of local $\IF_0$}\label{sec:localF0}

Local \(\mathbb{F}_0\) refers to the total space of the canonical line bundle over the zeroth Hirzebruch surface \(\mathbb{F}_0=\mathbb{P}^1\times\mathbb{P}^1\) with two complexified K{\"a}hler parameters $\bm{t}=(t_1,t_2)$, which is a non-compact toric Calabi-Yau threefold given by
\begin{equation}
    X=K_{\mathbb{P}^1\times\mathbb{P}^1} =\operatorname{Tot}\left( \mathcal{O}(-2,-2)\to\mathbb{P}^1\times\mathbb{P}^1 \right).
\end{equation}
We may regard one \(\mathbb{P}^1\) as the base and the other as the fiber, giving rise to a $\mathbb{P}^1$-fibration. Since this fibration arises from a direct product structure, it exhibits a base–fiber symmetry\footnote{Owing to the base–fiber symmetry, we do not distinguish between the base and fiber Kähler parameters \(t_b\) and \(t_f\), and simply denote them by \(t_1\) and \(t_2\).}.

Physically, the compactification of M-theory on local \(\mathbb{F}_0\) geometrically engineers five-dimensional \(\mathcal{N}=1\) pure \(\mathrm{SU}(2)\) gauge theory with vanishing discrete theta angle. The two K{\"a}hler parameters \(t_1\) and \(t_2\) correspond, respectively, to the Coulomb branch parameter (the scalar vacuum expectation value \(a\)) and the inverse squared gauge coupling \(1/g_5^2\) of the five-dimensional gauge theory. In type IIA string theory, bound states of D4-, D2-, and D0-branes wrapping compact cycles in \(X\) give rise to the \textbf{BPS spectrum} of the theory on \(\mathbb{R}^4\times S^1\). Mathematically, this spectrum is encoded by the generalized Donaldson-Thomas (DT) invariants associated with Bridgeland-stable objects in the derived category of coherent sheaves \(\mathcal{C}=D^b_{\mathrm{c}}\operatorname{Coh}(X)\) \cite{Longhi:2021qvz,LeFloch:2024cwl}.

\subsection{BPS spectrum  and DT invariants of local $\IF_0$}\label{sec:F0bps} 
In this section, we will describe the BPS spectrum and DT invariants of local $\IF_0$ using the method of \cite{Longhi:2016wtv,DelMonte:2022kxh}.

We can write the central charge for Chern character $\gamma(E)=[r(E),d_1(E),d_2(E),\mathrm{ch}_2(E)]\in\mathbb{Z}^4$ with coherent sheaf $E$ as \cite{LeFloch:2024cwl}
\begin{equation}
    Z(\gamma)=-2rt_D + d_1t_1 + d_2t_2 - \mathrm{ch}_2.
\end{equation}
The \textbf{Dirac product} is given by
\begin{equation}
    \left\langle \gamma, \gamma' \right\rangle = 2r \left( d'_1 + d'_2 \right) - 2r' \left( d_1 + d_2 \right)
\end{equation}
The oriented D-brane charges can be noted as $\mathrm{D}_4 = (-1,0,0,0)$, $\mathrm{D}_{2f} = (0,-1,0,0)$, $\mathrm{D}_{2b} = (0,0,-1,0)$, and $\mathrm{D}_0 = (0,0,0,-1)$.

In the following, we mainly focus on the canonical polarization $\Im t_1 =\Im t_2$. Rewrite K{\"a}hler parameter $\bm{t}=(t,t+m)$ and assume that $m$ is real, unless stated otherwise.


The category $\mathcal{C}$ exhibits the following symmetries:
\begin{itemize}
    \item Homological shift,
    \begin{equation}
        [r,d_1,d_2,\mathrm{ch}_2]\mapsto-[r,d_1,d_2,\mathrm{ch}_2].
    \end{equation}
    \item Tensoring with line bundle $\mathcal{O}(k_1,k_2)$,
    \begin{equation}
        \mathcal{O}(k_1,k_2)\otimes\cdot:\left[ r, d_1, d_2, \mathrm{ch}_2 \right] \mapsto \left[ r, d_1 + rk_1, d_2 + rk_2, \mathrm{ch}_2 + d_2k_1 + d_1k_2 + rk_1k_2 \right]
    \end{equation}
    \item ``Fiber-base'' duality exchanging the two $\mathbb{P}^1$ factors,
    \begin{equation}
        \mathrm{FB}: \left[ r, d_1, d_2, \mathrm{ch}_2 \right] \mapsto \left[ r, d_2, d_1, \mathrm{ch}_2 \right].
    \end{equation}
    \item Seidel-Thomas twist $\mathrm{ST}_S$ by any spherical object $S$,
    \begin{equation}
        \mathrm{ST}_S:\mathrm{ch} E \mapsto \mathrm{ch} E - \left\langle \mathrm{ch} S, \mathrm{ch} E \right\rangle \mathrm{ch} S.
    \end{equation}
    \item Derived duality,
    \begin{equation}
        \cdot^\vee:\left[ r, d_1, d_2, \mathrm{ch}_2 \right] \mapsto \left[ -r, d_1, d_2, -\mathrm{ch}_2 \right].
    \end{equation}
\end{itemize}
In particular, the composition $\mathrm{FB} \circ \mathrm{ST}_{\mathcal{O}\left(0,0\right)} \circ \left( \mathcal{O}\left(0,1\right) \otimes \cdot \right)$ gives an order $4$ automorphism, acting as
\begin{equation}
    \mathbb{Z}_4: \left[ r, d_1, d_2, \mathrm{ch}_2 \right] \mapsto \left[ -2d_1 - 2d_2 - r, d_2 + r, d_1, d_1 + \mathrm{ch}_2 \right].
\end{equation}
The DT invariants for $\gamma=[r,d_1,d_2,\mathrm{ch}_2]$ is denoted by $\Omega([r,d_1,d_2,\mathrm{ch}_2])$. 

The DT invariants of local $\mathbb{F}_0$ can be calculated by the spectrum generator method~\cite{Longhi:2021qvz}. To calculate all DT invariants, we can start with the \textbf{collimation chamber}, i.e. the orbifold frame. In the starting chamber, the BPS spectrum is determined by the derived category of representations of the orbifold quiver associated to the Ext-exceptional collection generated by the objects
\begin{equation}
    \gamma_1\equiv\mathcal{O}(0,0)[1],\ \gamma_2\equiv\mathcal{O}(-1,0),\ \gamma_3\equiv\mathcal{O}(1,-1),\ \gamma_4\equiv\mathcal{O}(0,-1)[1].
\end{equation}
The relation between the quiver nodes and Chern vector can be given by
\begin{equation}
    \gamma_1=(-1,0,0,0),\ \gamma_2=(1,-1,0,0),\ \gamma_3=(1,1,-1,-1),\ \gamma_4=(-1,0,1,0).
\end{equation}
These objects $\beta=(\gamma_1,\gamma_2,\gamma_3,\gamma_4)$ form a positive definite basis such that
\begin{equation}
    \gamma=\sum_{i=1}^4n_i\gamma_i,\quad Z(\gamma)=\sum_{i=1}^4 n_iZ(\gamma_i),\quad |n|\equiv\sum_{i=1}^4n_i
\end{equation}
for $n_1,n_2,n_3,n_4\in\mathbb{Z}_{\geq0}$. Thus a charge represented by a quiver representation in this half-plane has $n_1,n_2,n_3,n_4\in\mathbb{Z}_{\geq0}$ and $\gamma\neq 0$. The opposite half-plane follows by charge conjugation, parity and time reversal (CPT), which gives $\Omega(-\gamma) = \Omega(\gamma)$. 

\begin{figure}[htbp!]
    \centering
    \includegraphics[width=.6\textwidth]{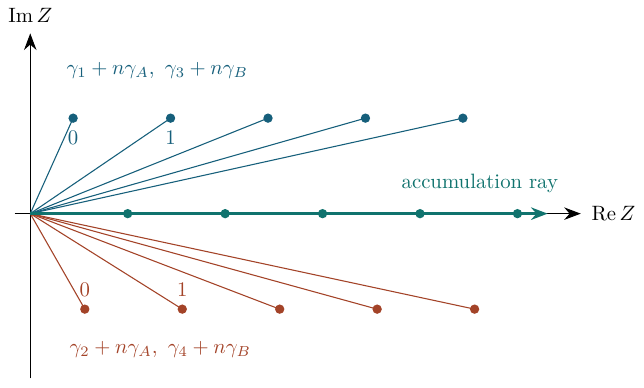}
    \caption{The central charge plane.}\label{fig:chargepalne}
\end{figure}

Define $\gamma_A\equiv\gamma_1+\gamma_2=\mathrm{D}_{2f}$, $\gamma_B\equiv\gamma_3+\gamma_4=\mathrm{D}_0-\mathrm{D}_{2f}$ and $\gamma_\delta\equiv\gamma_A+\gamma_B$. In the orbifold limit, using $Z_\cdot = Z_{\gamma_\cdot}$ and compactification circle with radius $R > 0$,  the fine-tuned stratum $\mathcal{C}^{(0)}_1$ is specified by
\begin{equation}
    Z_1 = Z_3, \quad Z_2 = Z_4, \quad \arg Z_1 > \arg Z_2, \quad Z_A = Z_B = \frac{\pi}{R} > 0.
\end{equation}
Write $u = Z_1$ and $M = \pi/R$, so $Z_2 = M -u$ and $Z_\delta = 2M$. Within the right half-plane, $0 < \operatorname{Re}u < M$ and $\operatorname{Im}u >0$ give the required phase order. The periods $Z_1 +nM$ and $Z_2 +nM$ then approach the positive real ray from above and below, respectively, as $n$ grows. The central charge  plane is shown in figure \ref{fig:chargepalne}. 
On the real axis, the BPS spectrum can be calculated from the exponential network. Off the real axis, the BPS spectrum can be calculated using quiver mutation rule. The full spectrum is shown in table \ref{tab:BPScollim}.
\begin{table}[htbp!]
    \centering
    \begin{tabular}{cccc}
        \toprule
        Region & State Type & Charge & $\Omega_{\mathrm{col}}(\gamma)$\\
        \midrule
        Upper & Hyper & \(\gamma_1 + n\gamma_A, \gamma_3 + n\gamma_B\) &  \(1\) \\
        Real & Vector & \(\gamma_A + n\gamma_\delta, \gamma_B + n\gamma_\delta\) &  \(-2\) \\
        Real & Pure D0-brane & \(m\gamma_\delta\) &  \(-4\) \\
        Lower & Hyper & \(\gamma_2 + n\gamma_A, \gamma_4 + n\gamma_B\) &  \(1\) \\
        \bottomrule
    \end{tabular}
    \caption{BPS spectrum in the collimation chamber.}\label{tab:BPScollim}
\end{table}

The spectrum generator is obtained by taking the ordered product of the KS transformations. 
Denote $X_\gamma$ as the formal variable associated with $\gamma$, which satisfies $X_{\gamma+\eta}=X_\gamma X_\eta$. Associate a formal variable \(x_i=X_{\gamma_i}\) with each of the four basis charges. For a general charge \(\gamma=\sum_i n_i\gamma_i\), then $X_\gamma= x_1^{n_1}x_2^{n_2}x_3^{n_3}x_4^{n_4}$. The KS transformation \(\mathcal{K}_\gamma\) is then realized as the following substitution of variables:
\begin{equation}
    x_i\mapsto x_i(1-X_\gamma)^{\langle\gamma,\gamma_i\rangle},\quad i=1,2,3,4.
\end{equation}
The spectrum generator of the right half-plane in the collimation chamber is given by
\begin{equation}
    \mathcal{U}_{\mathrm{col}}=\mathcal{U}_+\mathcal{U}_{\mathbb{R}}\mathcal{U}_-=\prod^{\curvearrowright}_{\arg Z_\gamma}\mathcal{K}_\gamma^{\Omega_{\mathrm{col}}(\gamma)}.
\end{equation}
where
\begin{equation}
    \begin{aligned}
        \mathcal{U}_+ &= \prod_{n \ge 0}^{\nearrow} (\mathcal{K}_{\gamma_1 + n\gamma_A} \mathcal{K}_{\gamma_3 + n\gamma_B}), \\
\mathcal{U}_{\mathbb{R}} &= \left[ \prod_{n \ge 0} \mathcal{K}^{-2}_{\gamma_A + n\gamma_\delta} \mathcal{K}^{-2}_{\gamma_B + n\gamma_\delta} \right] \left[ \prod_{m \ge 1} \mathcal{K}^{-4}_{m\gamma_\delta} \right], \\
\mathcal{U}_- &= \prod_{n \ge 0}^{\searrow} (\mathcal{K}_{\gamma_2 + n\gamma_A} \mathcal{K}_{\gamma_4 + n\gamma_B}).
    \end{aligned}
\end{equation}

Now we need to choose a path connecting the collimation chamber to the target point. Along this path, analytically continue the central charges \(Z_{\gamma_i}\) associated with the four nodes via the analytic continuation of the periods, while continuously tracking a chosen open half-plane 
\begin{equation}
    \mathbb{H}_{\phi} = \left\{Z:\operatorname{Re}\left(\mathrm{e}^{-\mathrm{i}\phi}Z\right)>0\right\}.
\end{equation}
    
    
Upon reaching the target point, enumerate all candidate charges up to the desired degree in the final basis \(\{\beta'_i\}\),
\begin{equation}
    \gamma=\sum_i n_i\beta'_i,\quad n_i\geq 0,
\end{equation}
and determine their respective phases using the central charges
\begin{equation}
    Z_\gamma=\sum_i n_i Z_{\beta'_i}
\end{equation}
This determines the position of each candidate factor in the ordered product defining the spectrum generator. The DT invariants can be solved recursively in the degree \(d=\sum_i n_i\). Suppose that all exponents of degree strictly less than \(d\) have already been determined. Arranging the corresponding factors in the order prescribed at the target point yields the partial product \(\mathcal{U}_{<d}\). By comparing this partial product with the full action \(\mathcal{U}\) transported to the target point, we extract the difference \(R_i(\gamma)\) between their coefficients at charge \(\gamma\). For any basis vector \(\beta'_i\) with \(\langle\beta'_i,\gamma\rangle\neq 0\), DT invariant is given by
\begin{equation}
    \Omega(\gamma)=-\frac{R_i(\gamma)}{\langle\beta'_i,\gamma\rangle}.
\end{equation}

\subsection{Periods and normalization of the Resurgence conjecture for local $\IF_0$}\label{sec:F0normalization} 

Let us constrain the two $\mathbb{P}^1$ to have the same volume, i.e. taking the massless limit. The complexified K{\"a}hler moduli can be only represented by $t$. Now local $\mathbb{F}_0$ has only one modulus, i.e. the global complex coordinate $z$.
The Borel singularity for charge vector $\bar{\gamma}=(r,k,q)$ can be given by
\begin{equation}
    \omega_{\bar{\gamma}}=-4\pi^2\mathrm{i}\,(r\ k\ q)\cdot\left(\begin{matrix}
        t_c=2t_D\\t\\-1
    \end{matrix}\right),\quad (r\ k\ q)\in\mathbb{Z}^3
\end{equation}

$r$, $k$, $q$ are D4-, D2-, D0- brane indices respectively. So $\omega_{\bar{\gamma}}$ equals the central charge $Z(\bar{\gamma})$ of the corresponding D-brane bound state, just up to some overall factor. It plays the role of $\omega_\gamma=2\pi\mathrm{i}(p\nu+q\nu_D)$ in the conjecture above.

The Chern character $\gamma=[r,d_1,d_2,\mathrm{ch}_2]$ degenerates to $\bar{\gamma}=\pi(\gamma)\equiv[r,d_1+d_2,\mathrm{ch}_2]$. The central charge becomes
\begin{equation}
    Z(\bar{\gamma})=-2rt_D+(d_1+d_2)t-\mathrm{ch}_2,
\end{equation}
There is relation
\begin{equation}
    4\pi^2\mathrm{i}Z([r,-d_1-d_2,-q])=\omega_{(r,d_1+d_2,q)}
\end{equation}
Then we will abuse the notation $(r,k,q)$ and $[r,-k,-q]$.
The DT invariants for the projected charges are obtained by summing the DT invariants associated with all non-negative charges that project onto the same $3$-component charge, i.e.
\begin{equation}
    \Omega(r,k,q)=\sum_{\pi(\gamma)=(r,k,q)}\Omega(\gamma).
\end{equation}

The Borel singularities can be extracted from the Borel plot of free energy $\mathcal{F}=\sum_g\mathcal{F}_g g_s^{2g-2}$. For fixed values of the moduli parameters, we can choose different frames: large radius frame, conifold frame and orbifold. In a frame with flat coordinate $t_{\mathfrak f}$ each singularities decomposes as $\omega_{\bar\gamma}=\alpha_{\bar\gamma}\partial_{t_{\mathfrak f}}\mathcal{F}_0+\beta_{\bar\gamma}t_{\mathfrak f}+4\pi^2\mathrm{i}\,q_{\bar\gamma}$, where the factor $4\pi^2\mathrm{i}$ is kept to adapt to the usual topological string normalisations. With respect to the frame, these singularities $\omega_{\bar{\gamma}}$ can be classified into two types: A periods ($\alpha_{\bar\gamma}=0$) and non-A periods ($\alpha_{\bar\gamma}\neq0$).
The whole asymptotic behavior of free energy is given by
\begin{equation}
    \begin{aligned}
        \mathcal{F}_{g} \sim&\sum_{\bar\gamma} \frac{\mathrm{S}_{\bar\gamma}}{2\pi \mathrm{i}} \sum_{k=0}^{\infty} \cF^{(\bar\gamma)}_{k} \frac{\Gamma(2g-1-k)}{\omega_{\bar\gamma}^{2g-1-k}}\\
        =&\sum_{\bar\gamma}\frac{\mathrm{S}_{\bar\gamma}}{2\pi \mathrm{i}} \frac{\Gamma(2g-1)}{\omega_{\bar\gamma}^{2g-1}}\left(\cF^{(\bar\gamma)}_{0}+\frac{\cF^{(\bar\gamma)}_{1} \omega_{\bar\gamma}}{2g-2}+\cdots\right)
    \end{aligned}
\end{equation}
where $\mathcal{F}^{(\bar\gamma)}(g_s)=\sum_{k}\cF^{(\bar\gamma)}_{k}g_s^{k-1}$ is the one-instanton correction of $\mathfrak{S}_{\bar\gamma}\mathcal{F}=\frac{\mathrm{S}_{\bar\gamma}}{2\pi\mathrm{i}}\mathrm{e}^{-\omega_{\bar\gamma}/g_s}\mathcal{F}^{(\bar\gamma)}+O(\mathrm{e}^{-2\omega_{\bar\gamma}/g_s})$, given by
\begin{equation}
    \mathcal{F}^{(\bar\gamma)}=\mathrm{e}^{\frac{\omega_{\bar\gamma}}{g_s}}\mathcal{Z}^{-1}(1+D_{\bar\gamma})\mathrm{e}^{-D_{\bar\gamma}}\mathcal{Z},\qquad D_{\bar\gamma}=\frac{\beta_{\bar\gamma}t_{\mathfrak f}+4\pi^2\mathrm{i}\,q_{\bar\gamma}}{g_s}+\alpha_{\bar\gamma}\,g_s\,\partial_{t_{\mathfrak f}} .
\end{equation}
For A period, $D_{\bar\gamma}=\omega_{\bar\gamma}/g_s$ and $\mathcal{F}^{(\bar\gamma)}=1+\omega_{\bar\gamma}/g_s$, so the instanton amplitude $\cF^{(\bar\gamma)}_{k}$ is truncated up to $k=1$ ($\cF^{(\bar\gamma)}_{0}=\omega_{\bar\gamma}$, $\cF^{(\bar\gamma)}_{1}=1$). For non-A period, the $1$-instanton amplitude is given by the expansion of
\begin{equation}
    \begin{aligned}
    \mathcal{F}^{(\bar\gamma)}\left(t ; g_{s}\right)=&\left(1+\frac{\beta_{\bar\gamma}(t-\alpha_{\bar\gamma} g_s)+4\pi^2\mathrm{i}\,q_{\bar\gamma}}{g_s}+\alpha_{\bar\gamma} g_{s} \partial_{t} \mathcal{F}\left(t-\alpha_{\bar\gamma} g_{s} ; g_{s}\right)\right)\\
    &\times\exp \left(\mathcal{F}\left(t-\alpha_{\bar\gamma} g_{s} ; g_{s}\right)-\mathcal{F}\left(t ; g_{s}\right)+\frac{\alpha_{\bar\gamma}}{g_s}\partial_t\mathcal{F}_0(t)\right),
    \end{aligned}
\end{equation}
where $\alpha_{\bar\gamma}$, $\beta_{\bar\gamma}$ and $q_{\bar\gamma}$ are frame dependent. $\alpha_{\bar\gamma}$ is no longer a free constant: it is fixed by requiring $[D_{\bar\gamma},D_{\bar\gamma'}]=\alpha_{\bar\gamma}\beta_{\bar\gamma'}-\alpha_{\bar\gamma'}\beta_{\bar\gamma}=2\pi\mathrm{i}\langle\bar\gamma,\bar\gamma'\rangle$, as for $D_\gamma$ in the 4d case. The shift must also reproduce $\omega_{\bar\gamma}$, i.e.\ $\alpha_{\bar\gamma}\partial_t\mathcal{F}_0=-r 4\pi^2\ii t_c$, which fixes the normalisation of $\mathcal{F}_0$. In the large radius frame this gives
\begin{equation}
    \alpha_{(r,k,q)}=-\frac{r}{\pi},\qquad \beta_{(r,k,q)}=-4\pi^2\mathrm{i}\,k,\qquad q_{(r,k,q)}=q,\qquad \partial_t\mathcal{F}_0=8\pi^3\mathrm{i}\,t_D .
\end{equation}
We will in the following section check that $\mathrm{S}_{{\bar{\gamma}}}=\Omega(\bar{\gamma})$ using the tools displayed in section \ref{sec:resurgencetools}.
\subsection{Exploring the Borel plane of local $\IF_0$}\label{sec:F0borel} 

In this section, we will draw Borel plots of the perturbative topological string free energy on local \(\mathbb F_0\). We will verify that the dominant Borel singularities correspond to $\omega_{\bar{\gamma}}$. Once a charge vector $\bar{\gamma}$ is chosen, the Stokes constant $\mathrm{S}_{\bar{\gamma}}$ associated with the corresponding Borel singularity is expected to match the BPS invariant.

Depending on whether a Borel singularity lies on a coordinate axis, there may be two or four symmetric singularities, i.e. antipode and conjugation. The antipodal singularity is given by $\omega_{-\bar{\gamma}}=-\omega_{\bar{\gamma}}$. For $z$$\in\mathbb{R}\backslash\{0,\mu,\infty\}$, the conjugation symmetry can be written as $\omega_{C(\bar{\gamma})}=\omega_{\bar{\gamma}}^*$, where
\begin{equation}
    C(r,k,q)\equiv\begin{cases}
        (-r,2r+k,r+k-q),\quad&z\in(-\infty,0)\\
        (-r,k,-q),\quad&z\in(0,\mu)\\
        (2k-r,k,-q),\quad&z\in(\mu,+\infty)
    \end{cases}.
\end{equation}
There are four types of symmetry orbits. We use `I', `R', `Q', and `T' to denote `imaginary axis pair', `real axis pair', `reflection quartet', and `tower of charge-shifted cohorts', respectively. Due to the difference of number of symmetric Borel singularities, the Stokes constant will be up to a symmetric factor $2$. When we talk about removing the singularity associated to the charge $\bar{\gamma}$, we mean removing $\omega_{\bar{\gamma}}$ and all singularities symmetric with $\bar{\gamma}$.

\subsubsection{Neighborhood of Large Radius point}

\begin{figure}[htbp!]
    \centering
    \begin{subfigure}[t]{0.3\linewidth}
        \centering
        \includegraphics[width=\textwidth]{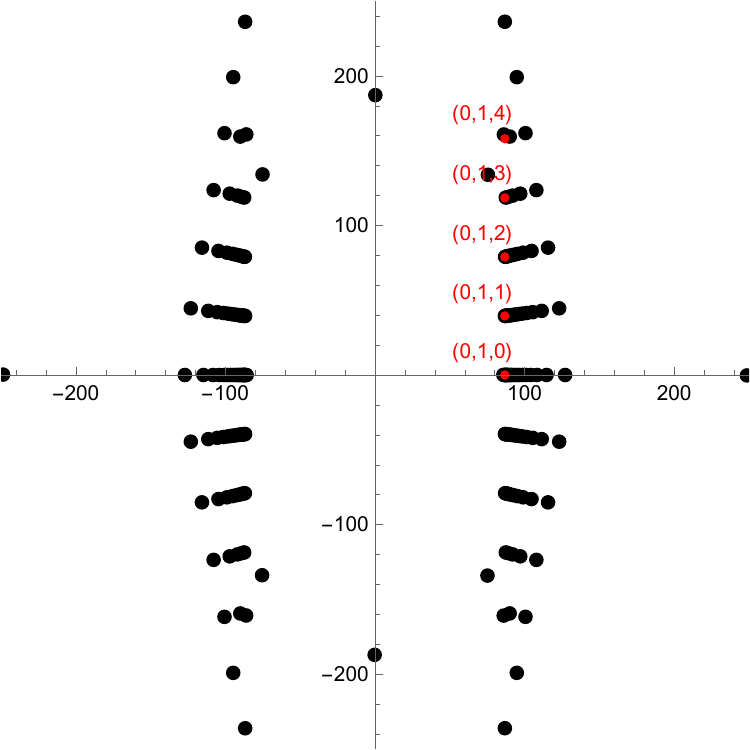}
        \caption{Before subtraction.}\label{subfig:z10n6_unremove}
    \end{subfigure}
    \hspace{2ex}
    \begin{subfigure}[t]{0.3\linewidth}
        \centering
        \includegraphics[width=\textwidth]{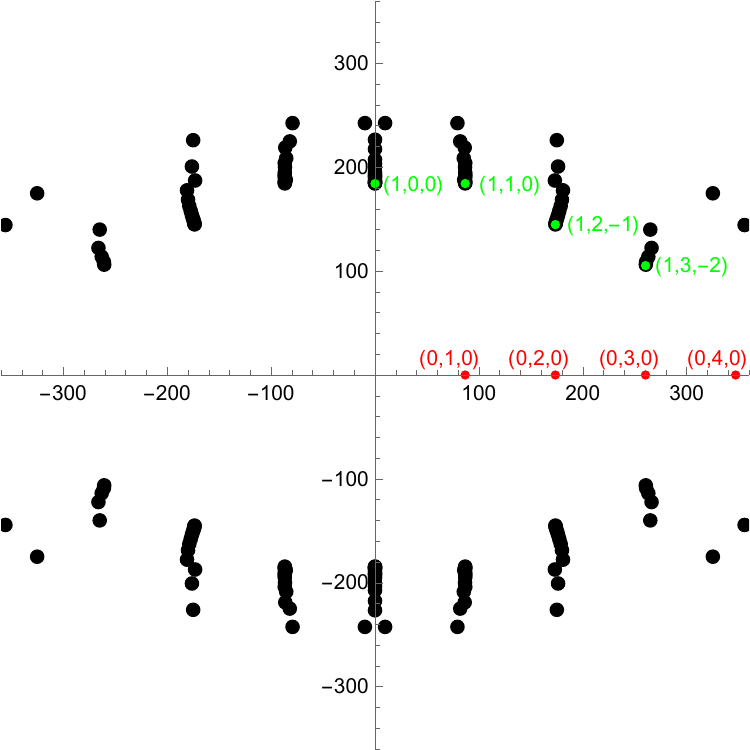}
        \caption{Remove A periods $(0,k,q)$ for $k=1,2,3,4$.}\label{subfig:z10n6_removeA}
    \end{subfigure}
    \hspace{2ex}
    \begin{subfigure}[t]{0.3\linewidth}
        \centering
        \includegraphics[width=\textwidth]{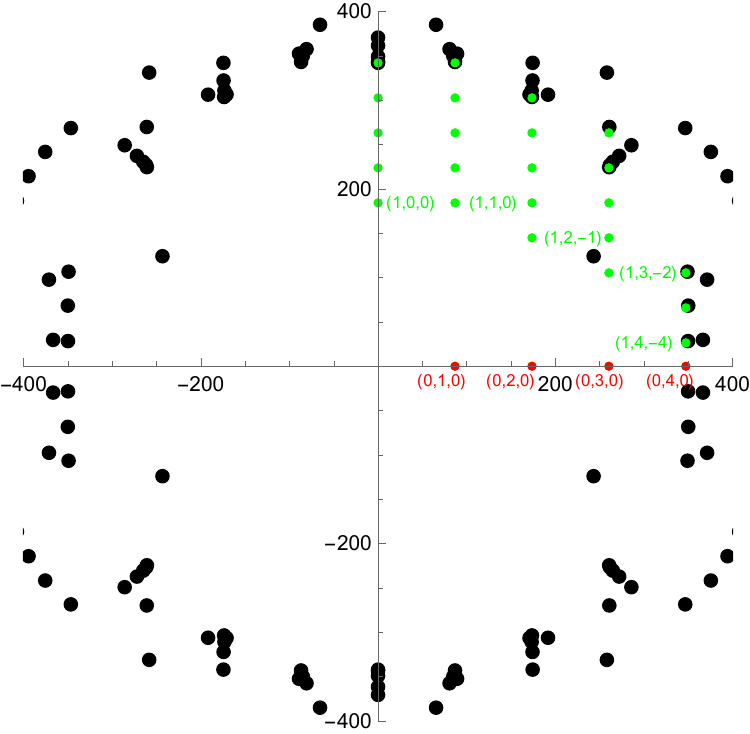}
        \caption{Remove non-A periods $(1,k,q)$ for $k=0,1,2,3$ and as many values of \(q\) as possible.}\label{subfig:z10n6_removeB}
    \end{subfigure}
    \caption{These are the Borel plots of free energies for local $\mathbb{F}_0$ up to the order $g_{\max}=200,200,150$ in the large radius frame with $z=10^{-6}$. The black dots are the approximate singularities from numerical calculations, and colored dots are the indicated branch points. The \textcolor{red}{red} dots are $A$-period singularities $(0,k,q)$ for $k=1,2,3,4$. The \textcolor{green}{green} dots are non-A period singularities $(1,k,q)$, for $k=0,1,2,3$. In the first quadrant, the non-A singularities with the smallest values of \(q\) have been marked. The charge vectors associated with the remaining non-A singularities in each column can be obtained simply by increasing \(q\).}\label{fig:z10n6}
\end{figure}

\begin{figure}[htbp!]
    \centering
    \begin{subfigure}[t]{0.3\linewidth}
        \centering
        \includegraphics[width=\textwidth]{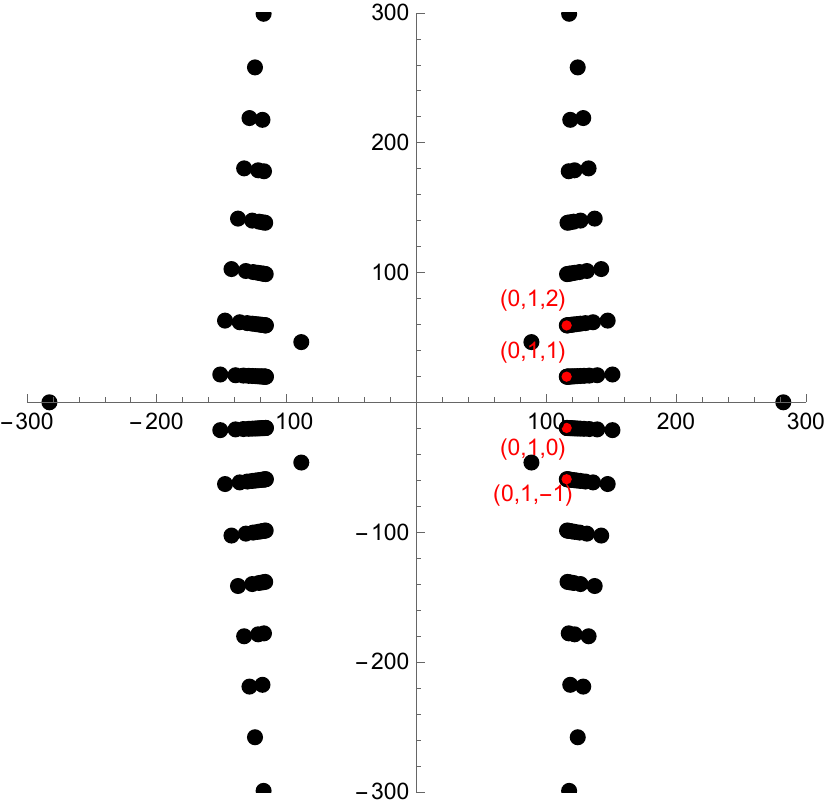}
        \caption{Before subtraction.}\label{subfig:z-10n8_unremove}
    \end{subfigure}
    \hspace{2ex}    
    \begin{subfigure}[t]{0.3\linewidth}
        \centering
        \includegraphics[width=\textwidth]{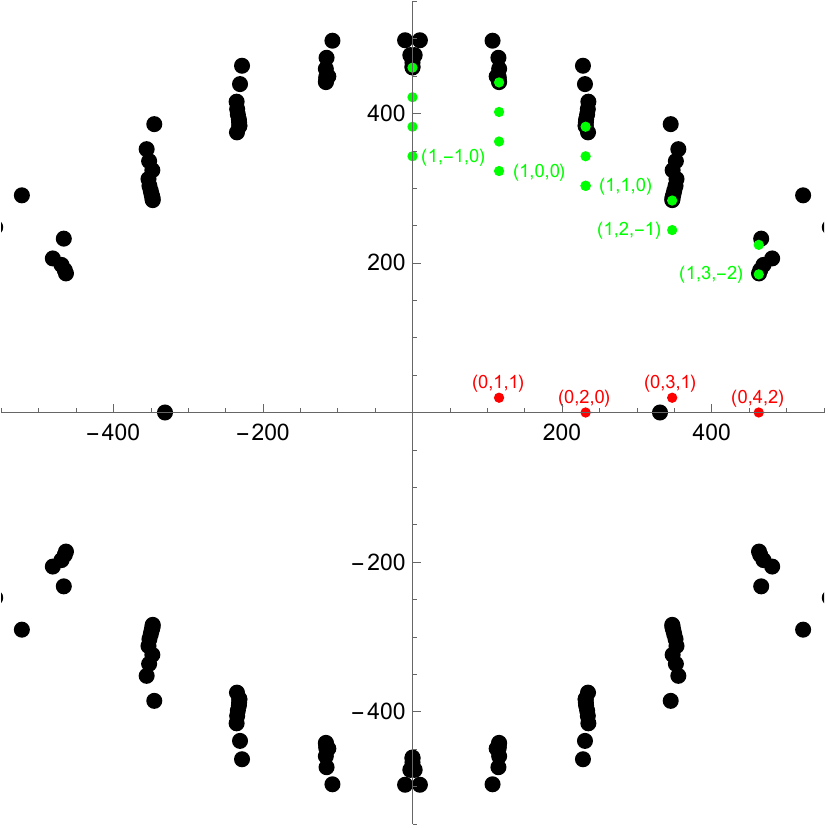}
        \caption{Remove A periods $(0,k,q)$ for $k=1,2,3,4,5$.}\label{subfig:z-10n8_removeA}
    \end{subfigure}
    \hspace{2ex}    
    \begin{subfigure}[t]{0.3\linewidth}
        \centering
        \includegraphics[width=\textwidth]{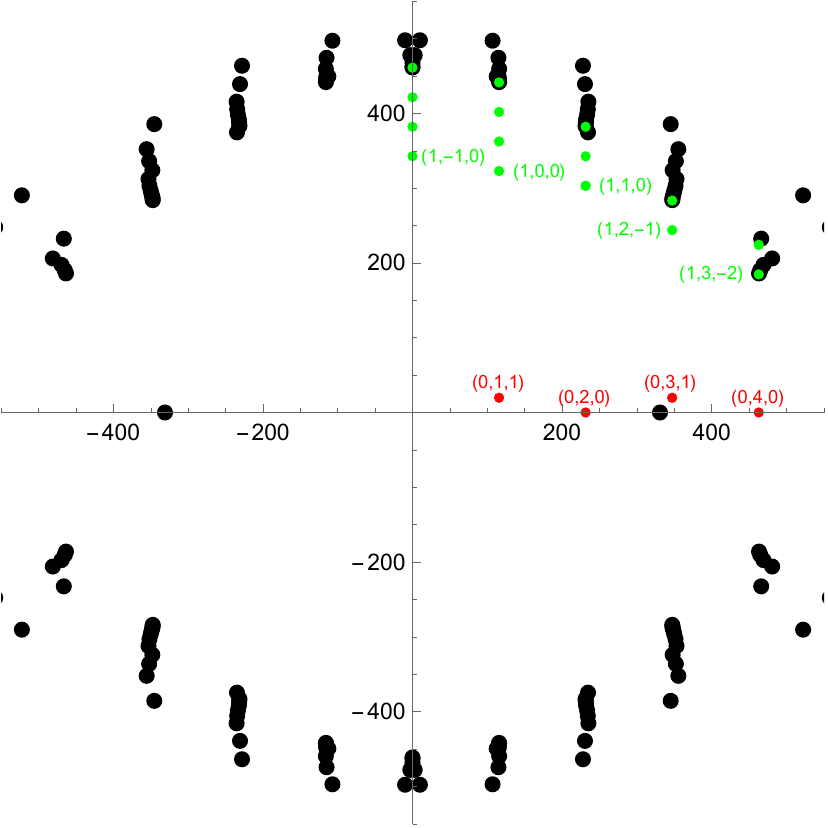}
        \caption{Remove non-A periods $(1,k,q)$ for $k=-1,0,1,2$ and as many values of \(q\) as possible.}\label{subfig:z-10n8_removeB}
    \end{subfigure}
    \caption{These are the Borel plots of free energies for local $\mathbb{F}_0$ up to the order $g_{\max}=200,200,200$ in the large radius frame with $z=-10^{-8}$. The black dots are the approximate singularities from numerical calculations, and colored dots are the indicated branch points. The \textcolor{red}{red} dots are $A$-period singularities $(0,k,q)$ for $k=1,2,3,4$. The \textcolor{green}{green} dots are non-A period singularities $(1,k,q)$, for $k=-1,0,1,2$. In the first quadrant, the non-A singularities with the smallest values of \(k\) have been marked. The charge vectors associated with the remaining non-A singularities in each column can be obtained simply by increasing \(q\).}\label{fig:z-10n8}
\end{figure}

Near the large radius point, the flat coordinate and its conjugate can be chosen as $t$ and $ t_c$. 
In the large radius frame, the A periods are given by the charge vector $\bar{\gamma}=(0,k,q)$ for $k,q\in\mathbb{Z}$ with symmetry type T. We use the Gopakumar--Vafa multicover expansion \cite{Gopakumar:1998ii,Marino:2024tbx} to subtract the contributions of these singularities. The expansion contains the terms
\begin{equation}
    \sum_{d\geq1}\left(\frac{(-1)^{g-1} B_{2 g}}{2 g(2 g-2)!} n_{0, d}+\frac{2(-1)^{g} n_{2, d}}{(2 g-2)!}+\cdots\right) \operatorname{Li}_{3-2 g}\left(\mathrm{e}^{-d t}\right)
\end{equation}
for $g\geq2$, where $n_{m,d}$ is the Gopakumar-Vafa invariant. The resurgence contribution is just from the terms involving Bernoulli numbers. These contributions can be removed easily. We also try to remove the non-A Borel singularities with rank $1$ for charge vector $\gamma=(1,k,q)$ as possible. The Borel plots for $z=10^{-6}$ and $z=-10^{-8}$ are shown in figure \ref{fig:z10n6} and figure \ref{fig:z-10n8}. The Stokes constants for $z=10^{-6}$ and $z=-10^{-8}$ are shown in table \ref{tab:z10n6} and table \ref{tab:z-10n8}.

Let us consider an example with decomposition of Stokes constants. Let \(\bar{\gamma}=(0,3,\pm q)\), where \(q\geq 0\) is an integer. A four-component Chern character projecting to \(\bar{\gamma}\) has the form $[0,d_1,-3-d_1,\mp q]$. Writing the effective curve bidegree as \((a,b)=(-d_1,3+d_1)\), we have \(a+b=3\). Of the four effective bidegrees, only \((2,1)\) and \((1,2)\) have nonzero genus-zero Gopakumar-Vafa invariants. These correspond to \(d_1=-2\) and \(d_1=-1\), respectively, and each contributes \(-6\) to the rank-zero DT index. The contributions are independent of the D0 charge, so each choice of sign gives
\begin{equation}
    \Omega(0,3,\pm q)=-6-6=-12=S_{{(0,3,\pm q)}}.
\end{equation}

As $z$ varies from $10^{-6}$ to $-10^{-8}$, the type-T GV singularities and their Stokes constants remain invariant. Owing to the difference in projections, the Stokes constants fall into two classes according to the parity of \(k\).

\begin{table}[htbp!]
    \centering
    \begin{tabular}{cccc}
        \toprule
        Charge vector &Orbit type& Stokes constant &Diagonal DT invariants  \\
        \midrule
        $\pm(0,1,\pm q)$&T&$-4$&$-4$\\
        $\pm(0,2,\pm q)$&T&$-4$&$-4$\\
        $\pm(0,3,\pm q)$&T&$-12$&$-12$\\
        $\pm(0,4,\pm q)$&T&$-48$&$-48$\\
        \midrule
        $\pm(1,0,0)$&I   & $1$  & $1$\\
        $\pm(1,0,1)$&I&$6$&$6$\\
        $\pm(1,0,2)$&I&$22$&$22$\\
        $\pm(1,0,3)$&I&$68$&$68$\\

        $\pm(1,\pm1,0)$, $\pm(1,\pm3,-2)$&Q&$2$&$2$\\
        $\pm(1,\pm1,1)$, $\pm(1,\pm3,-1)$&Q&$8$&$8$\\
        $\pm(1,\pm1,2)$, $\pm(1,\pm3,0)$&Q&$30$&$30$\\
        $\pm(1,\pm1,3)$&Q&$88$&$88$\\

        $\pm(1,\pm2,-1)$&Q&$1$&$1$\\
        $\pm(1,\pm2,0)$&Q&$6$&$6$\\
        $\pm(1,\pm2,1)$&Q&$22$&$22$\\
        $\pm(1,\pm2,2)$&Q&$68$&$68$\\

        \bottomrule
    \end{tabular}
    \caption{The Stokes constants of $z=10^{-6}$ in the large radius frame.}\label{tab:z10n6}
\end{table}
\begin{table}[htbp!]
    \centering
    \begin{tabular}{cccc}
        \toprule
        Charge vector &Orbit type& Stokes constant &Diagonal DT invariants  \\
        \midrule
        $\pm(0,1,\pm q)$&T&$-4$&$-4$\\
        $\pm(0,2,\pm q)$&T&$-4$&$-4$\\
        $\pm(0,3,\pm q)$&T&$-12$&$-12$\\
        $\pm(0,4,\pm q)$&T&$-48$&$-48$\\
        $\pm(0,5,\pm q)$&T&$-240$&$-240$\\
        \midrule
        $\pm(1,-1,0)$&I&$2$&$2$\\
        $\pm(1,-1,1)$&I&$8$&$8$\\
        $\pm(1,-1,2)$&I&$30$&$30$\\

        $\pm(1,0,0)$, $\pm(1,-2,-1)$&Q&$1$&$1$\\
        $\pm(1,0,1)$, $\pm(1,-2,0)$&Q&$6$&$6$\\
        $\pm(1,0,2)$, $\pm(1,-2,1)$&Q&$22$&$22$\\

        $\pm(1,1,0)$, $\pm(1,-3,-2)$&Q&$2$&$2$\\
        $\pm(1,1,1)$, $\pm(1,-3,-1)$&Q&$8$&$8$\\
        $\pm(1,2,-1)$, $\pm(1,-4,-4)$&Q&$1$&$1$\\

        \bottomrule
    \end{tabular}
    \caption{The Stokes constants of $z=-10^{-8}$ in the large radius frame.}\label{tab:z-10n8}
\end{table}

\begin{figure}[htbp!]
    \centering
    \begin{subfigure}[t]{0.6\linewidth}
        \centering
        \includegraphics[width=\textwidth]{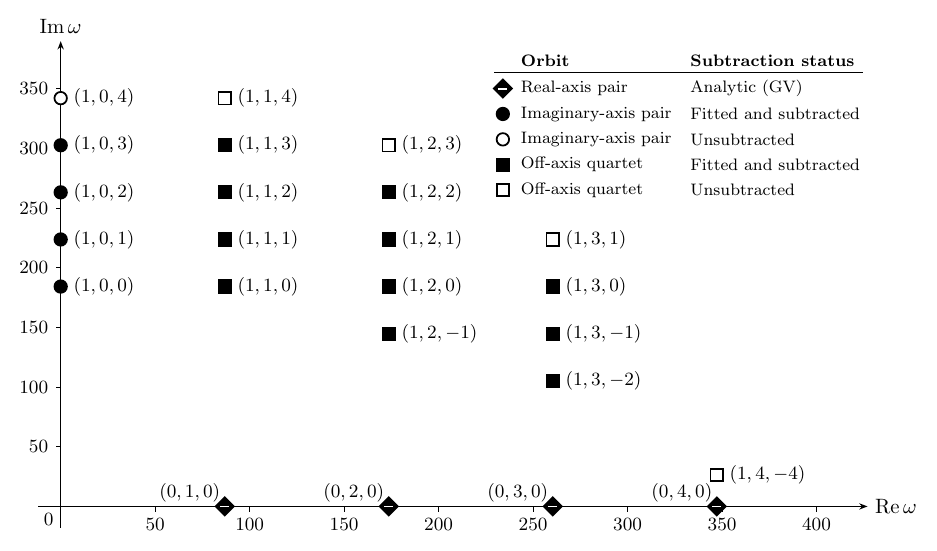}
        \caption{$z=10^{-6}$}\label{subfig:z10n6sum}
    \end{subfigure}
    \begin{subfigure}[t]{0.6\linewidth}
        \centering
        \includegraphics[width=\textwidth]{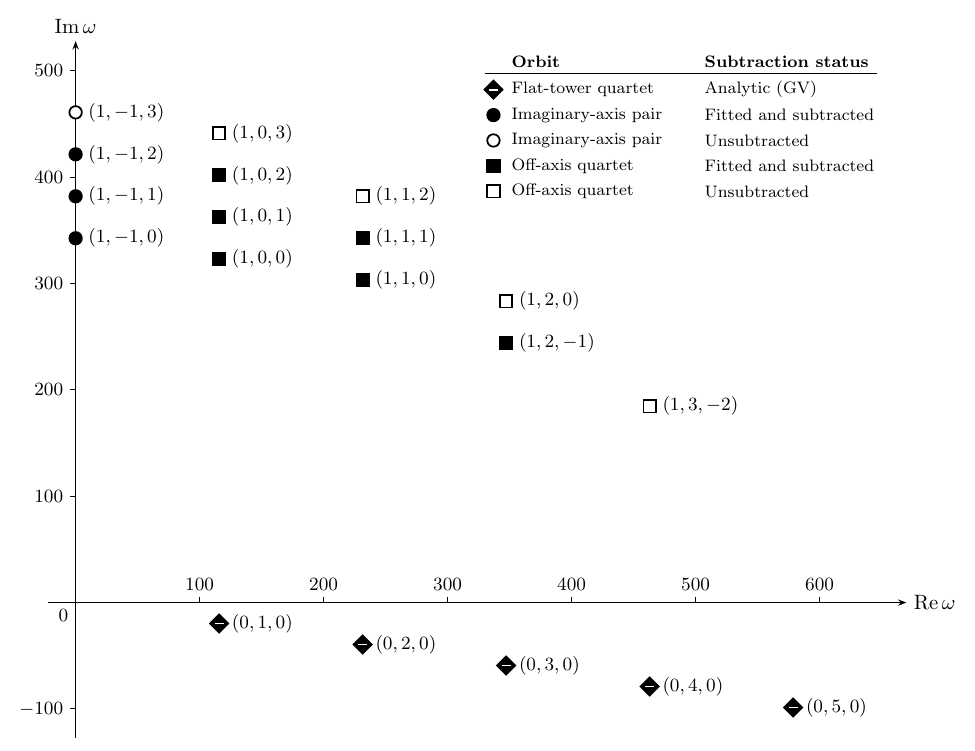}
        \caption{$z=-10^{-8}$}\label{subfig:z-10n8_sum}
    \end{subfigure}
    \caption{The summary of Borel singularities in the large radius frame.}\label{fig:LRsum}
\end{figure}

Picking one representative in the symmetric class, the singularities in the large radius frame with $z=10^{-6}$ and $z=-10^{-8}$ can be summarized in figure \ref{fig:LRsum}.
\newpage
\subsubsection{Neighborhood of Conifold point}

\begin{figure}[htbp!]
    \centering
    \begin{subfigure}[t]{0.3\linewidth}
        \centering
        \includegraphics[width=\textwidth]{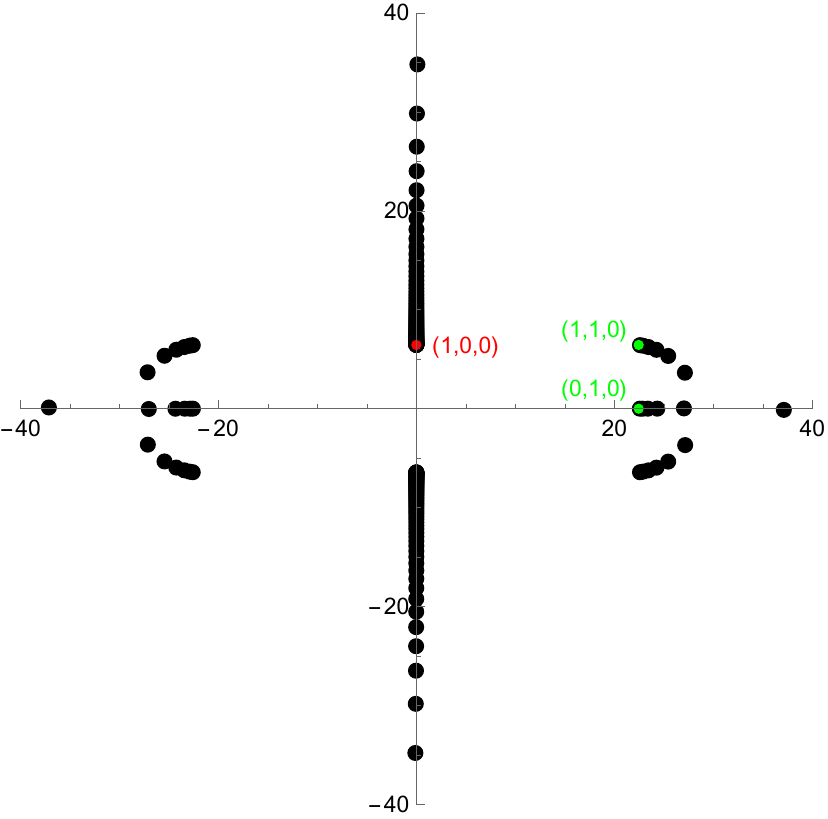}
        \caption{Before subtraction.}\label{subfig:z2o5mu_unremove}
    \end{subfigure}
    \hspace{2ex}
    \begin{subfigure}[t]{0.3\linewidth}
        \centering
        \includegraphics[width=\textwidth]{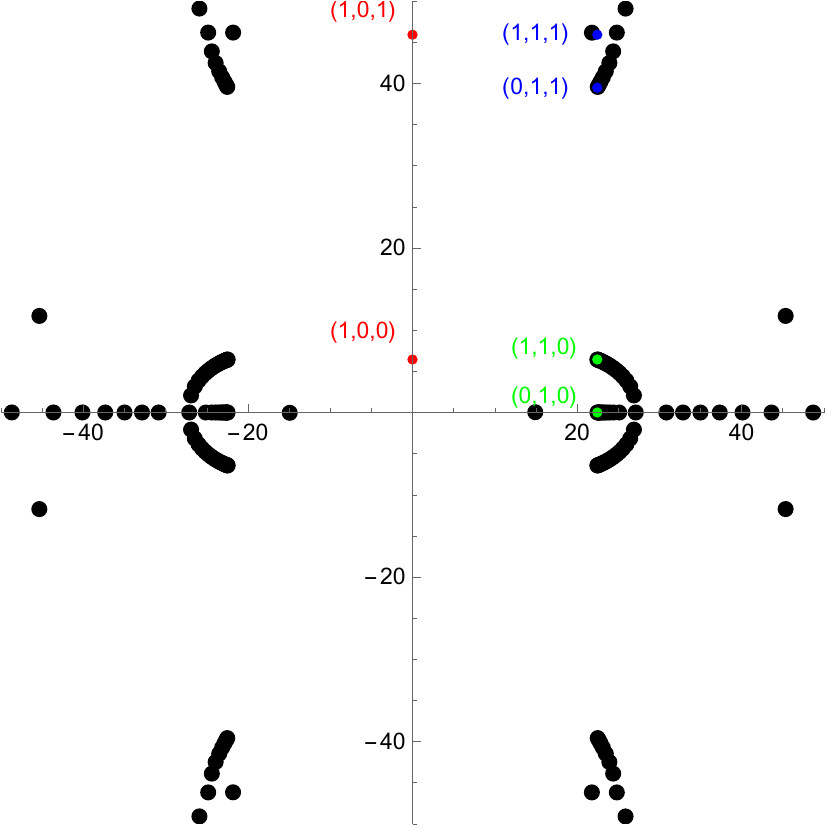}
        \caption{Remove A periods $(1,0,q)$ for $q=0,1,2$.}\label{subfig:z2o5mu_removeA}
    \end{subfigure}
    \hspace{2ex}
    \begin{subfigure}[t]{0.3\linewidth}
        \centering
        \includegraphics[width=\textwidth]{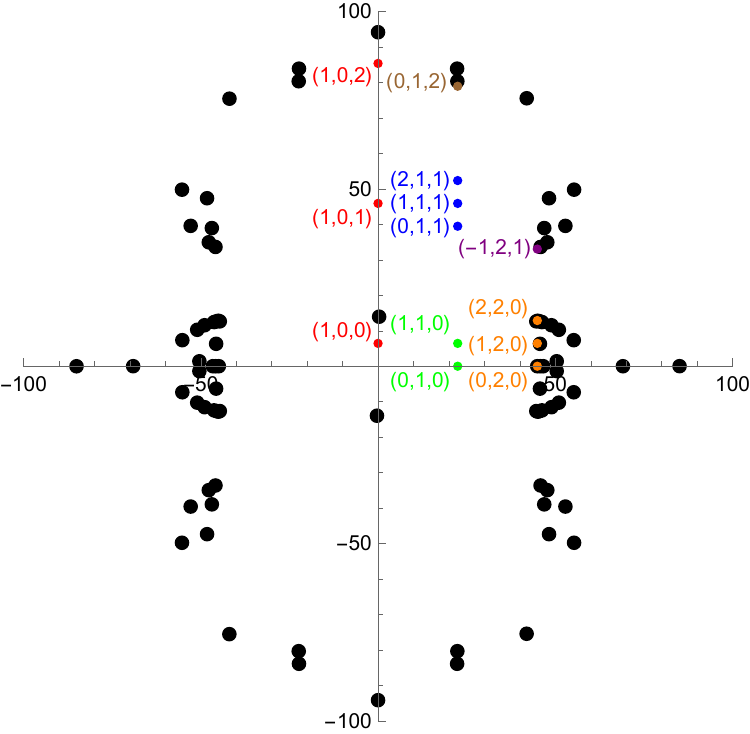}
        \caption{Remove non-A periods $(r,1,q)$ for as many values of \((r,q)\) as possible.}\label{subfig:z2o5mu_removeB}
    \end{subfigure}
    \caption{These are the Borel plots of free energies for local $\mathbb{F}_0$ up to the order $g_{\max}=200,200,100$ in the conifold frame with $z=2\mu/5$. The black dots are the approximate singularities from numerical calculations, and colored dots are the indicated branch points. The \textcolor{red}{red} dots are $A$-period singularities $(1,0,q)$ for $q=0,1,2$. The other colored dots are non-A period singularities, which are labelled in the Borel plots. }\label{fig:z2o5mu}
\end{figure}

\begin{figure}[htbp!]
    \centering
    \begin{subfigure}[t]{0.3\linewidth}
        \centering
        \includegraphics[width=\textwidth]{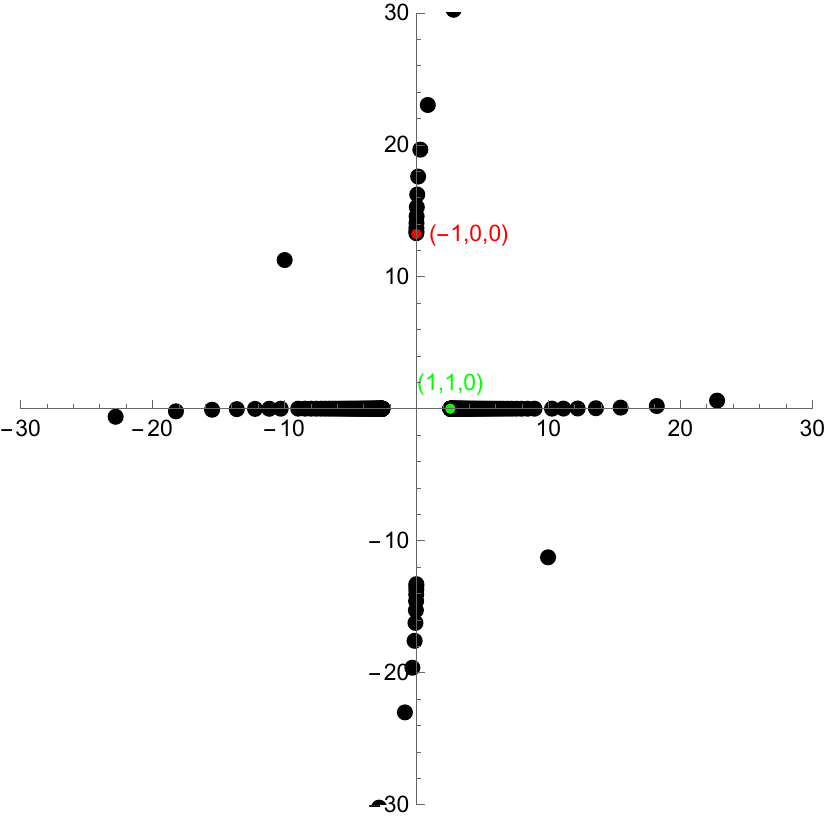}
        \caption{Before subtraction.}\label{subfig:z24mu_unremove}
    \end{subfigure}
    \hspace{2ex}
    \begin{subfigure}[t]{0.3\linewidth}
        \centering
        \includegraphics[width=\textwidth]{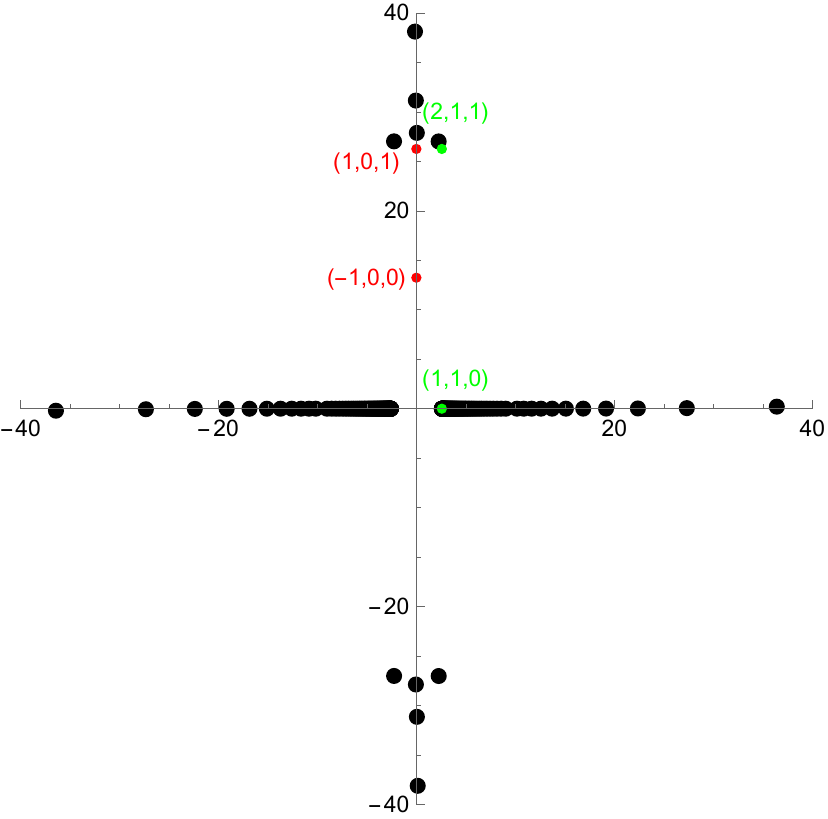}
        \caption{Remove A periods $(1,0,q)$ for $q=0,1$.}\label{subfig:z24mu_removeA}
    \end{subfigure}
    \hspace{2ex}
    \begin{subfigure}[t]{0.3\linewidth}
        \centering
        \includegraphics[width=\textwidth]{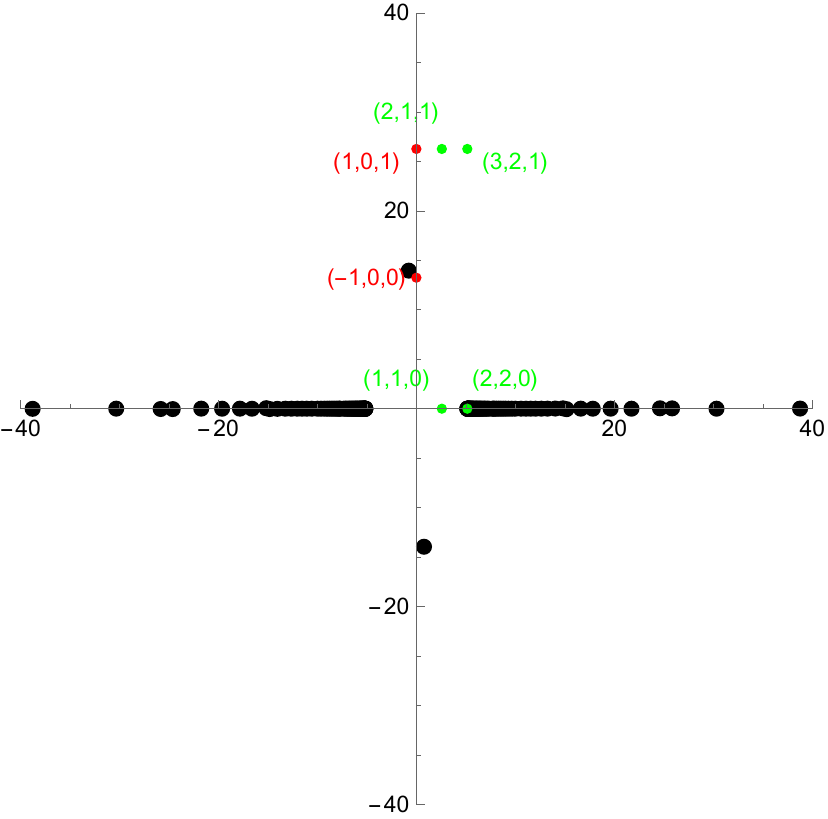}
        \caption{Remove non-A periods $(r,k,q)$ for as many values as possible.}\label{subfig:z24mu_removeB}
    \end{subfigure}
    \caption{These are the Borel plots of free energies for local $\mathbb{F}_0$ up to the order $g_{\max}=200,200,150$ in the conifold frame with $z=24\mu$. The black dots are the approximate singularities from numerical calculations, and colored dots are the indicated branch points. The \textcolor{red}{red} dots are $A$-period singularities $(1,0,q)$ for $q=0,1$. The \textcolor{green}{green} dots are non-A period singularities, which are labelled in the Borel plots. }\label{fig:z24mu}
\end{figure}

Near the conifold point, the flat coordinate and its conjugate can be chosen as $t_{\mathrm{c}}$ and $- t$. 
In the conifold frame, the A periods are given by the charge vector $\bar{\gamma}=(1,0,q)$ for $q\in\mathbb{Z}$. The contribution  of the $A$-period singularities to the asymptotics can be resummed exactly  in the gap-like form\footnote{The extra $2\pi\ii$ with regard to our definitions in section \ref{sec:HAE} comes from  a different normalization of the $\cF_g$.}
\begin{equation}\label{eq:gapcon}
    \mathrm{S}_{\bar{\gamma}}\frac{(-1)^{g-1}(2 \pi)^{2 g-2}}{2 g(2 g-2)} \frac{B_{2 g}}{\omega_{\bar{\gamma}}^{2 g-2}},
\end{equation}
which is then easy to remove.
After removing these A period singularities, we try to remove singularities $(r,k,q)$ as possible using the method exposed in section \ref{sec:resurgencetools}. The Borel plots for $z=2\mu/5$ and $z=24\mu$ are shown in figures \ref{fig:z2o5mu} and \ref{fig:z24mu}. Wall-crossing occurs between these two values of \(z\). The Stokes constants for $z=2\mu/5$ and $z=24\mu$ are shown in table \ref{tab:z2o5mu} and table \ref{tab:z24mu}. \footnote{A subset of these  Stokes data has already been calculated in \cite{Marino:2024yme}.}

Let us consider an example with decomposition of Stokes constants. Taking $\bar{\gamma}=(1,0,1)$ with $z=2\mu/5$, a four-component Chern character projecting to \(\bar\gamma\), $[r,d_1,d_2,\mathrm{ch}_2]$ can be written as $[1,d_1,-d_1,-1]$. With the basis obtained by mutation at \(\gamma_4\) and $\gamma_1$, $\beta'=(-\gamma_1,\gamma_2+2\gamma_1,\gamma_3+2\gamma_4,2\gamma_1-\gamma_4)$, the Chern vector $[1,d_1,-d_1,-1]$ is equivalent to $(4,1-d_1,1,1+d_1)$. The non-negativity requires that $d_1=-1,0,1$. The refactorization gives DT invariants $1$, $4$, $1$ for $d_1=-1,0,1$, respectively. So 
\begin{equation}
    \Omega(1,0,1)=1+4+1=6=\mathrm{S}_{(1,0,1)}.
\end{equation}

As \(z\) crosses \(\mu\) along the real axis in the conifold frame, the BPS spectrum undergoes wall-crossing. As \(z\) varies from \(2\mu/5\) to \(24\mu\), the type-I singularities and their Stokes constants remain invariant, but some clusters of Borel singularities coalesce. In the Borel plots of $z=2\mu/5$ and $z=24\mu$, we observe the coalescence
\begin{equation}
    \{(1,1,0),(0,1,0)\}\mapsto\left\{ (1,1,0) \right\},\  \left\{ (0,1,1),(1,1,1),(2,1,1) \right\}\mapsto\left\{ (2,1,1) \right\}.
\end{equation}

\begin{table}[H]
    \centering
    \begin{tabular}{cccc}
        \toprule
        Charge vector &Orbit type& Stokes constant &Diagonal DT invariants  \\
        \midrule
        $\pm(1,0,0)$&I&$1$&$1$  \\
        $\pm(1,0,1)$&I&$6$&$6$\\
        $\pm(1,0,2)$&I&$22$&$22$\\
        \midrule
        $\pm(0,1,0)$&R&$-4$&$-4$\\        
        $\pm(1,\pm1,0)$&Q&$2$&$2$\\
        $\pm(0,\pm1,1)$&Q&$-4$&$-4$\\
        $\pm(1,\pm1,1)$&Q&$8$&$8$\\
        $\pm(2,\pm1,1)$&Q&$-4$&$-4$\\
        \bottomrule
    \end{tabular}
    \caption{The Stokes constants of $z=2\mu/5$ in the conifold frame.}\label{tab:z2o5mu}
\end{table}
\begin{table}[H]
    \centering
    \begin{tabular}{cccc}
        \toprule
        Charge vector &Orbit type& Stokes constant &Diagonal DT invariants  \\
        \midrule
        $\pm(1,0,0)$&I&$1$&$1$  \\
        $\pm(1,0,1)$&I&$6$&$6$\\
        \midrule
        $\pm(1,1,0)$&R&$2$&$2$\\
        $\pm(2,1,1)$, $\pm(0,1,-1)$&Q&$-4$&$-4$\\
        $\pm(3,2,1)$, $\pm(1,2,-1)$&Q&$1$&$1$\\
        \bottomrule
    \end{tabular}
    \caption{The Stokes constants of $z=24\mu$ in the conifold frame.}\label{tab:z24mu}
\end{table}

\begin{figure}[htbp!]
    \centering
    \begin{subfigure}[t]{0.6\linewidth}
        \centering
        \includegraphics[width=\textwidth]{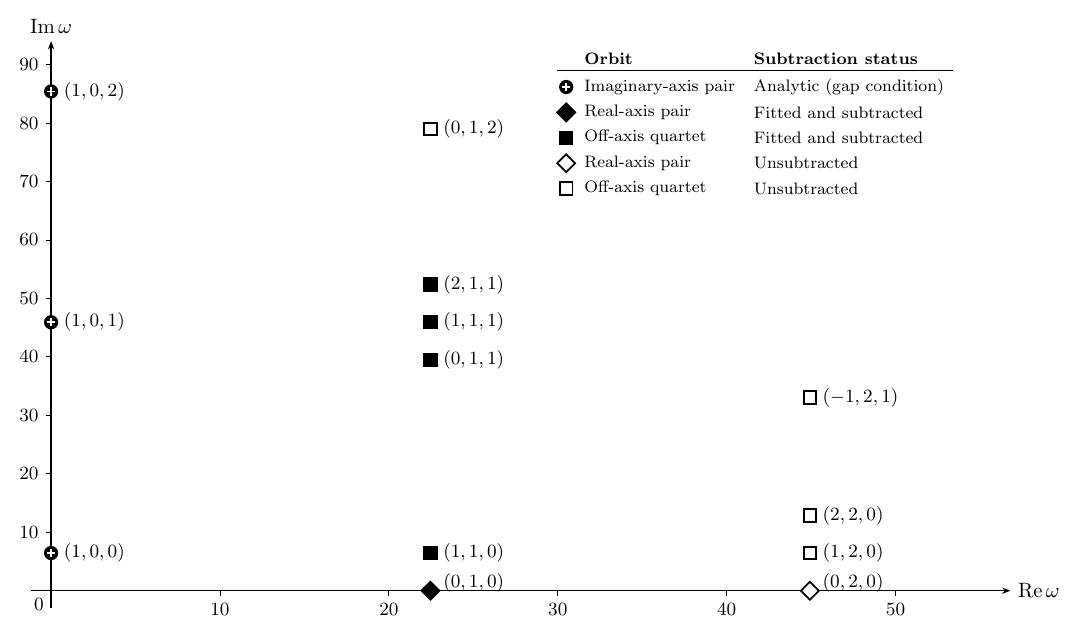}
        \caption{$z=2\mu/5$}\label{subfig:z2o5mu_sum}
    \end{subfigure}
    \begin{subfigure}[t]{0.6\linewidth}
        \centering
        \includegraphics[width=\textwidth]{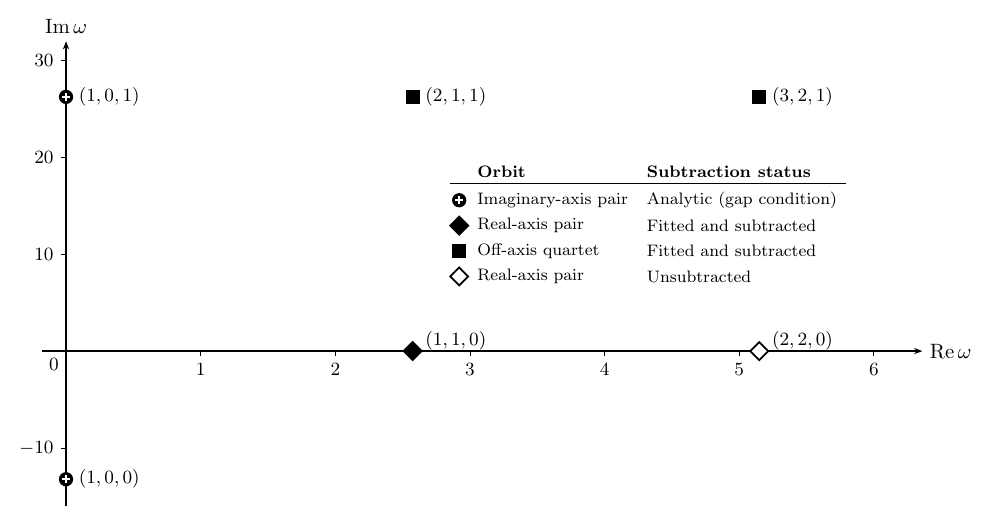}
        \caption{$z=24\mu$}\label{subfig:z24mu_sum}
    \end{subfigure}
    \caption{The summary of Borel singularities in the conifold frame.}\label{fig:Consum}
\end{figure}

Picking one representative in the symmetric class, the singularities in the conifold frame with $z=2\mu/5$ and $z=24\mu$ can be summarized in figure \ref{fig:Consum}.

\subsubsection{Neighborhood of Orbifold point}

Near the orbifold point, the flat coordinate can be chosen as $t_{\mathrm{orb}}\equiv t+t_{\mathrm{c}}$ for $\mathrm{Re}z>0$. For $\mathrm{Re}z<0$, a different analytic continuation yields the flat coordinate $t_{\mathrm{orb}}\equiv t-t_{\mathrm{c}}$. 
The corresponding dual coordinates need to preserve the symplectic pairing. For $\mathrm{Re}z>0$ and $\mathrm{Re}z<0$, the A periods are given by $(1,1,0)$ and $(1,-1,0)$ respectively. In the massless limit of local \(\mathbb{F}_0\), \(z=\infty\) is an orbifold point coinciding with a conifold singularity. Consequently, the asymptotic behavior associated with the A-period singularities can also be characterized by the gap condition \eqref{eq:gapcon}. 

\begin{figure}[htbp!]
    \centering
    \begin{subfigure}[t]{0.3\linewidth}
        \centering
        \includegraphics[width=\textwidth]{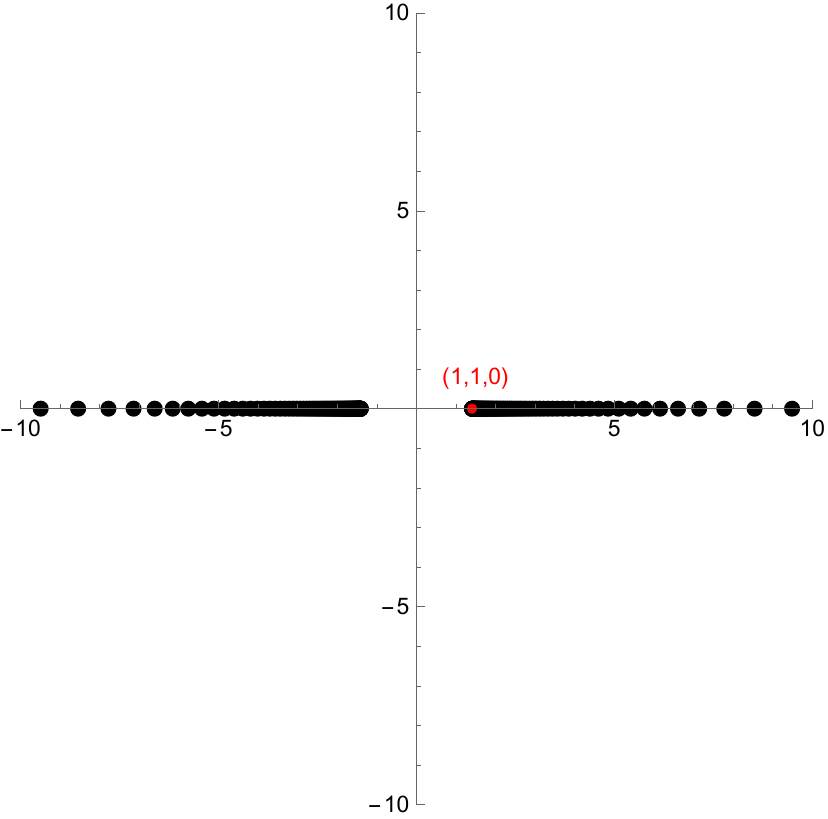}
        \caption{Before subtraction.}\label{subfig:z5unremove}
    \end{subfigure}
    \hspace{2ex}
    \begin{subfigure}[t]{0.3\linewidth}
        \centering
        \includegraphics[width=\textwidth]{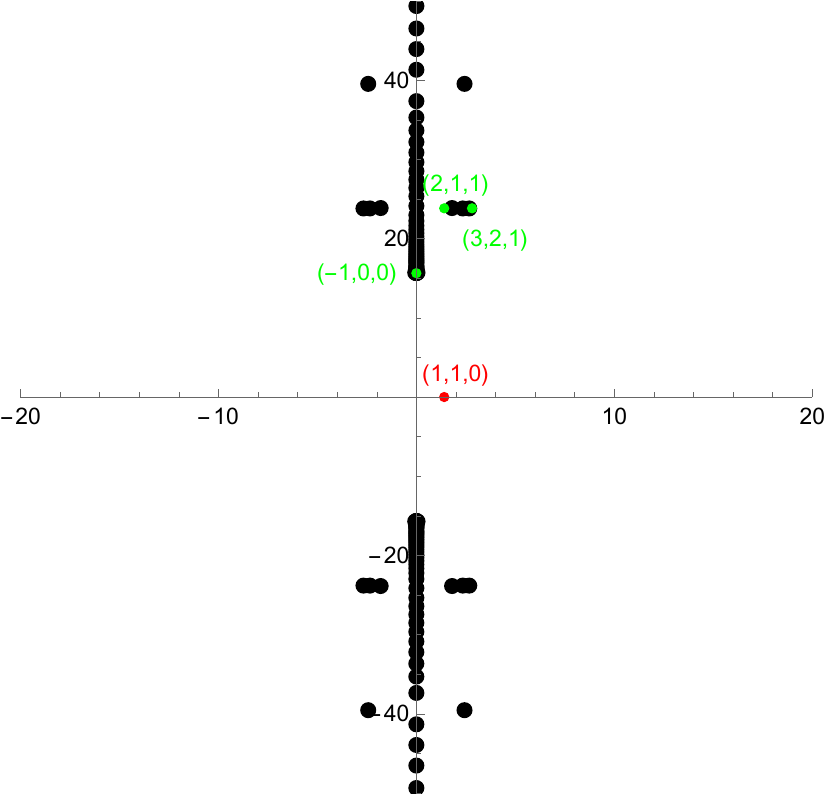}
        \caption{Remove A periods $(1,1,0)$.}\label{subfig:z5_removeA}
    \end{subfigure}
    \hspace{2ex}
    \begin{subfigure}[t]{0.3\linewidth}
        \centering
        \includegraphics[width=\textwidth]{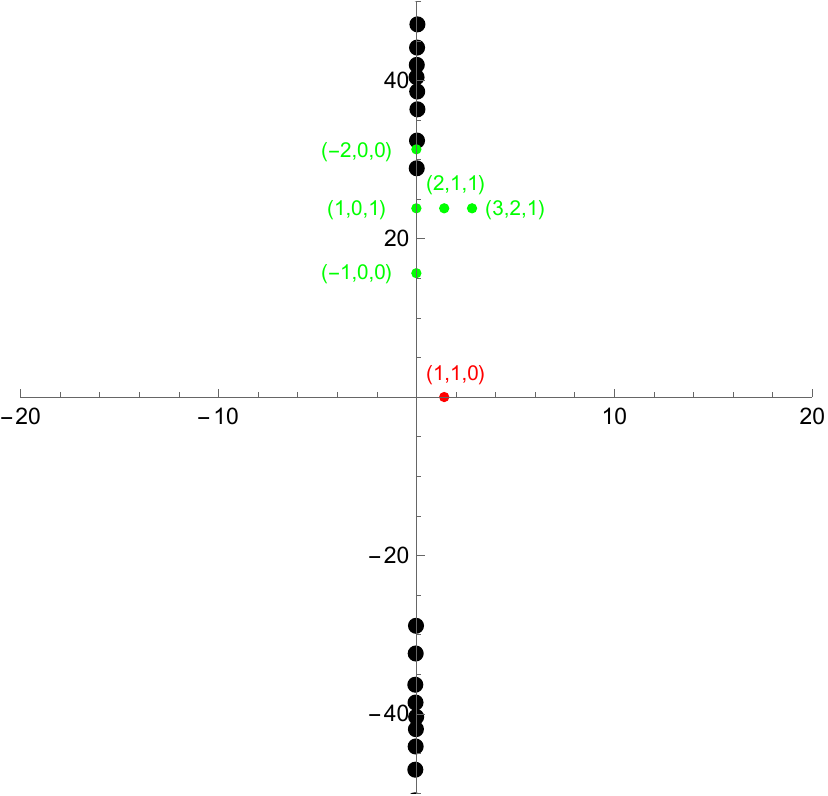}
        \caption{Remove non-A periods $(r,k,1)$ for as many values as possible.}\label{subfig:z5_removeB}
    \end{subfigure}
    \caption{These are the Borel plots of free energies for local $\mathbb{F}_0$ up to the order $g_{\max}=200,150,35$ in the orbifold frame with $z=5$. The black dots are the approximate singularities from numerical calculations, and colored dots are the indicated branch points. The \textcolor{red}{red} dots are $A$-period singularities $(1,1,0)$. The \textcolor{green}{green} dots are non-A period singularities, which are labelled in the Borel plots. }\label{fig:z5}
\end{figure}

\begin{figure}[htbp!]
    \centering
    \begin{subfigure}[t]{0.3\linewidth}
        \centering
        \includegraphics[width=\textwidth]{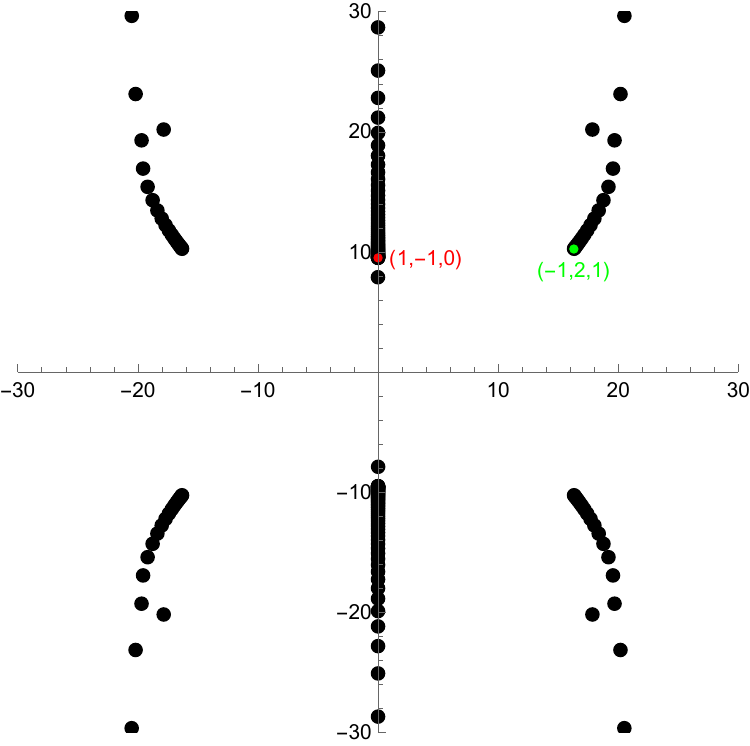}
        \caption{Before subtraction.}\label{subfig:z-1o10unremove}
    \end{subfigure}
    \hspace{2ex}
    \begin{subfigure}[t]{0.3\linewidth}
        \centering
        \includegraphics[width=\textwidth]{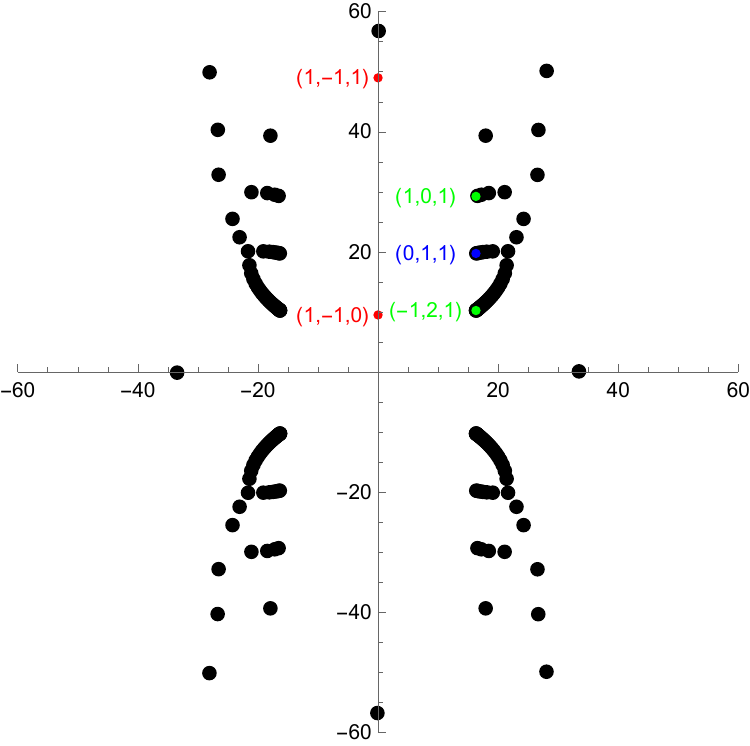}
        \caption{Remove A periods $(1,-1,q)$ for $q=0,1$.}\label{subfig:z-1o10_removeA}
    \end{subfigure}
    \hspace{2ex}
    \begin{subfigure}[t]{0.3\linewidth}
        \centering
        \includegraphics[width=\textwidth]{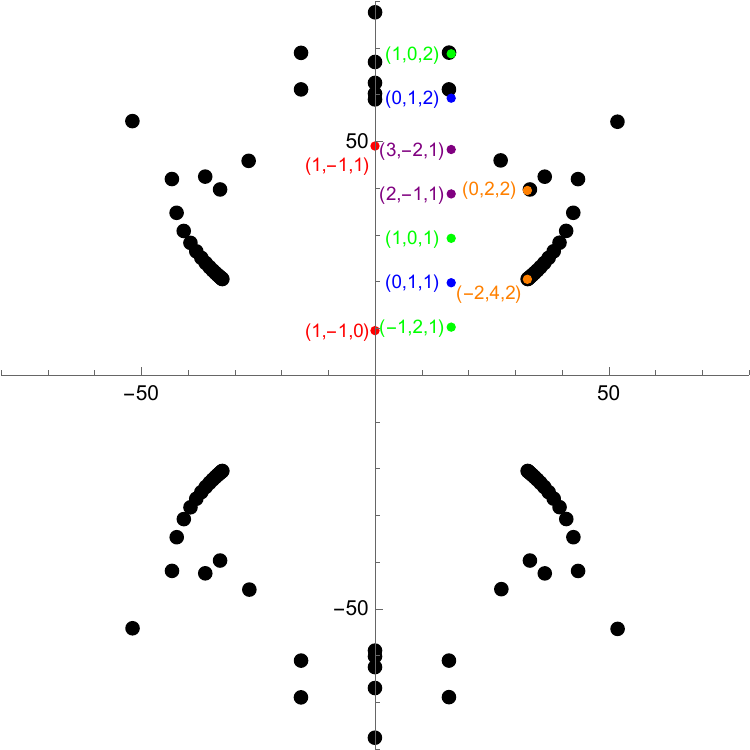}
        \caption{Remove non-A periods $(r,k,q)$ for as many values as possible.}\label{subfig:z-1o10_removeB}
    \end{subfigure}
    \caption{These are the Borel plots of free energies for local $\mathbb{F}_0$ up to the order $g_{\max}=200,200,100$ in the orbifold frame with $z=-1/10$. The black dots are the approximate singularities from numerical calculations, and colored dots are the indicated branch points. The \textcolor{red}{red} dots are $A$-period singularities $(1,-1,q)$ for $q=0,1$. The other colored dots are non-A period singularities, which are labelled in the Borel plots. }\label{fig:z-1o10}
\end{figure}

After removing these A period singularities, we try to remove non-A singularities $(r, 1, q)$ and $(1,k,q)$ as possible. The Borel plots for $z = 5$ and $z = -1/10$ are shown in figure \ref{fig:z5} and figure \ref{fig:z-1o10}. The Stokes constants for $z = 5$ and $z = -1/10$ are shown in table \ref{tab:z5} and table \ref{tab:z-1o10}. 

Let us consider the decomposition of DT invariants at $z = 5$. Taking $\bar{\gamma} = (2, 1, 1)$ at $z = 5$, a four-component Chern character projecting to $\bar{\gamma}$, $[r, d_1, d_2, \mathrm{ch}_2]$, can be written as $[2, d_1, -1 - d_1, -1]$. With the basis obtained by mutation at \(\gamma_2\), $\beta' = (\gamma_1, -\gamma_2, \gamma_3 + 2\gamma_2, \gamma_4)$, the Chern vector $[2, d_1, -1 - d_1, -1]$ is equivalent to $(0, 1 + d_1, 1, - d_1)$. The non-negativity requires that $d_1 =-1, 0$. The refactorization gives DT invariants $-2$, $-2$ for $d_1 = -1, 0$, respectively. So
\begin{equation}
    \Omega(2, 1, 1) =(-2) + (-2)=-4  =\mathrm{S}_{(2,1,1)}.
\end{equation}

As \(z\) crosses \(0\) along the real axis in the orbifold frame, some new Borel singularities emerge in the Borel plot. We now take the BPS spectrum at \(z=10^{-6}\) as our reference spectrum. For \(z=2\mu/5\), \(z=24\mu\), and \(z=-1/10\), the Borel singularities of the form \((1,k,q)\) have the same Stokes constants as their counterparts at \(z=10^{-6}\). In particular, the Borel plots of \(z=24\mu\) and \(z=5\) exhibit identical BPS spectra, apart from the contributions associated with the two-instanton action.

\begin{figure}[htbp!]
    \centering
    \begin{subfigure}[t]{0.6\linewidth}
        \centering
        \includegraphics[width=\textwidth]{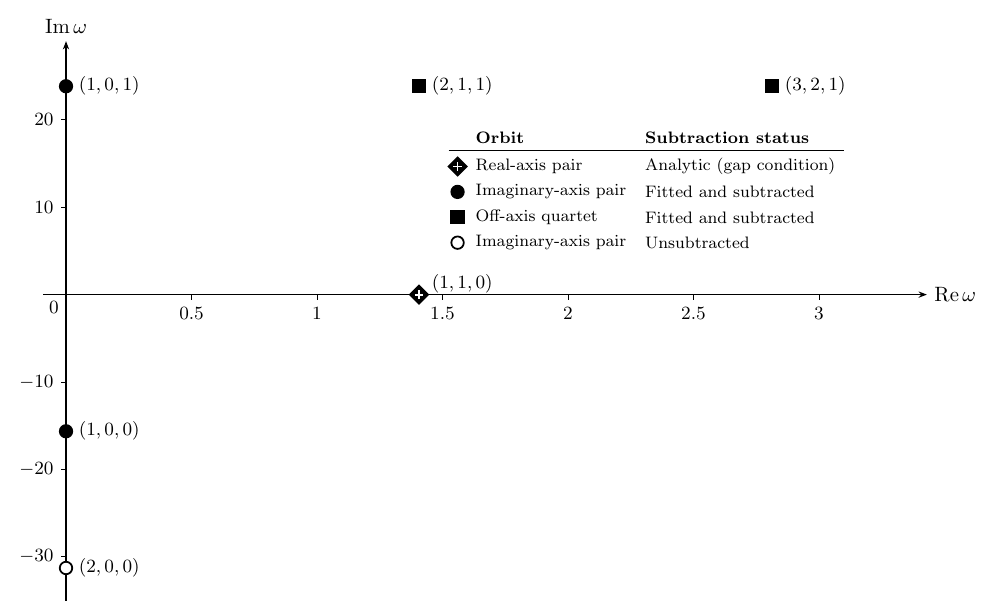}
        \caption{$z=5$}\label{subfig:z5_sum}
    \end{subfigure}
    \begin{subfigure}[t]{0.6\linewidth}
        \centering
        \includegraphics[width=\textwidth]{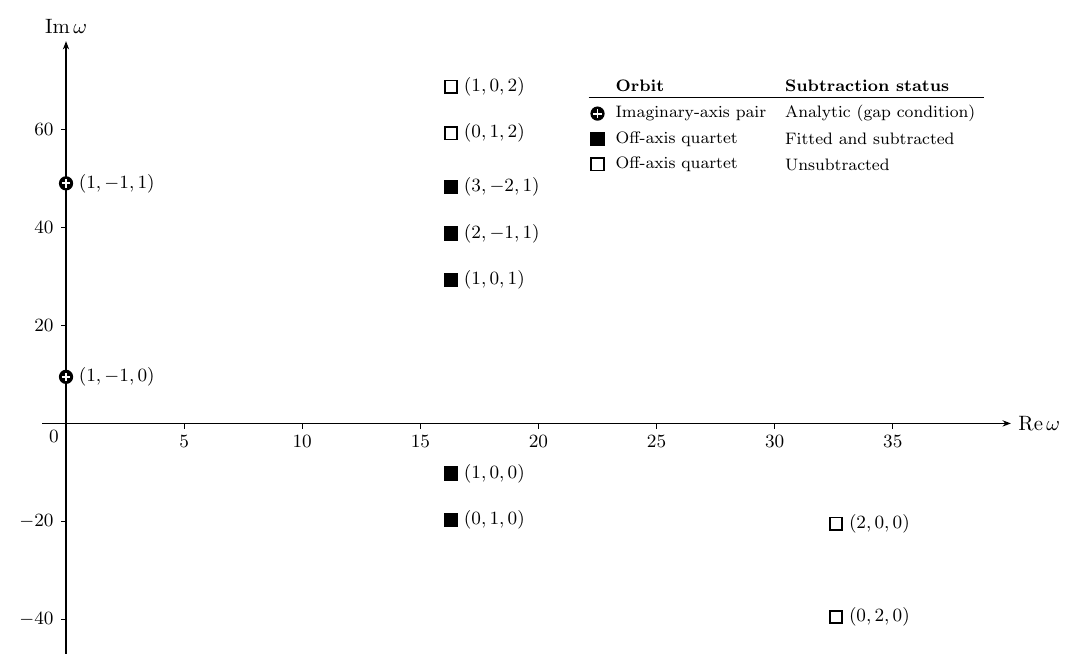}
        \caption{$z=-1/10$}\label{subfig:-1o10_sum}
    \end{subfigure}
    \caption{The summary of Borel singularities in the orbifold frame.}\label{fig:Orbsum}
\end{figure}

\begin{table}[H]
    \centering
    \begin{tabular}{cccc}
        \toprule
        Charge vector &Orbit type& Stokes constant &Diagonal DT invariants  \\
        \midrule
        $\pm(1,1,0)$&R & $2$ &$2$ \\
        \midrule
        $\pm(1,0,0)$&I&$1$&$1$\\
        $\pm(1,0,1)$&I&$6$&$6$\\
        $\pm(2,1,1)$, $\pm(0,1,-1)$&Q&$-4$&$-4$\\
        $\pm(3,2,1)$, $\pm(1,2,-1)$&Q&$1$&$1$\\
        \bottomrule
    \end{tabular}
    \caption{The Stokes constants of $z=5$ in the orbifold frame.}\label{tab:z5}
\end{table}
\begin{table}[H]
    \centering
    \begin{tabular}{cccc}
        \toprule
        Charge vector &Orbit type& Stokes constant &Diagonal DT invariants  \\
        \midrule
        $\pm(1,-1,0)$&I & $2$ &$2$ \\
        $\pm(1,-1,1)$&I & $8$ &$8$ \\
        \midrule
        $\pm(0,1,0)$, $\pm(0,1,1)$&Q&$-4$&$-4$ \\
        $\pm(1,0,0)$, $\pm(-1,2,1)$&Q&$1$&$1$\\ 
        $\pm(1,0,1)$, $\pm(-1,2,0)$&Q&$6$&$6$\\
        $\pm(2,-1,1)$, $\pm(2,-3,0)$&Q&$-4$&$-4$\\
        $\pm(3,-2,1)$, $\pm(3,-4,0)$&Q&$1$&$1$\\
        \bottomrule
    \end{tabular}
    \caption{The Stokes constants of $z=-1/10$ in the orbifold frame.}\label{tab:z-1o10}
\end{table}
Picking one representative in the symmetric class, the singularities in the orbifold frame with $z=5$ and $z=-1/10$ can be summarized in figure \ref{fig:Orbsum}.

\section{Outlook}

In this work we found substantial analytical  and numerical evidence that conjecture \eqref{eq:stokesconjecture} holds for the 4d and 5d gauge theory geometries we studied. In particular we found that part of the spectrum of BPS states is already contained explicitly in the gap conditions for the HAE and the one loop factor of the Nekrasov partition function.

Moreover for the Seiberg-Witten theories we found that the Borel re-summation of perturbative free energies (minus the one-loop contribution) along the W boson ray should equal the Nekrasov instanton partition function.  For the future, proving this conjecture would be an important result.

Our results complement detailed studies of one-modulus compact geometries and local $\IP^2$ \cite{Gu:2022sqc,Gu:2023mgf,Marino:2024yme,Douaud:2024khu,Douaud:2026qfo}. Extending this analysis to geometries with several independent moduli will require high-genus amplitudes across a larger moduli space.

Time is now ripe to get more analytical results on this
conjecture. One direction would be to make rigorous the arguments we
exposed in section~\ref{sec:iso} to get the Stokes automorphism from the
solution of the isomonodromic system built from topological
recursion. Using the known results on WKB (see
e.g.~\cite{Iwaki:2025tmq} for a review) this direction seems
attainable for the 4d case. As already discussed in the end of section
\ref{sec:stokesfromiso}, the 5d case which lifts the linear quantum
curve operator to a difference operator, would require more work.

For local $\IF_0$, the Stokes data obtained from the first
fermionic spectral trace in \cite[Sec.~3.2]{Gu:2021peacock} provide
a comparison in the fixed-rank conifold limit
\cite[Sec.~6.1]{Marino:2024yme}. It would be useful to work out
explicitly how these trace Stokes data arise from the
charge-resolved genus-expansion data studied here
\cite{GLM:2027xxx}. 

\section*{Acknowledgments}
We would like to thank Amir-Kian Kashani-Poor, Pietro Longhi, Marcos
Mariño, Alba Grassi for useful discussions.  We thank in particular
Pietro Longhi for sharing his program to calculate DT invariants of
local $\IF_0$ with us and Marcos Mariño for important feedback on the manuscript.  J.G.~thanks the hospitality of the mathematical research institute MATRIX in Australia
during the finishing stage of this work.  The authors used
\texttt{Claude} and \texttt{Codex} in the last phase of the project as
an assistive tool for checking calculations, improving codes and
figures, and editing the manuscript. The authors take full
responsibility for the content of this manuscript.  J.G.\ is supported
by the National Natural Science Foundation of China through Grant
No.~12375062.

\newpage
\appendix
\section{Explicit formula for the distinguished periods $a$ and $a_D$}\label{app:periods}
\subsection{SW $N_f=1,2,3$}
\begin{table}[h!]
\centering
\begin{tabular}{ccc}\toprule
Theory & $a(u)$ & $a_D(u)$\\ \midrule
$N_f=1$
& $-2i\sqrt{u}\;{}_2F_1\!\big(\!-\tfrac16,\tfrac16;1;\tfrac{1}{u^3}\big)$
& $\dfrac{u^3-1}{3\,u^{5/2}}\;{}_2F_1\!\big(\tfrac56,\tfrac76;2;1-\tfrac{1}{u^3}\big)$\\
$N_f=2$
& $-2\sqrt2\,i\sqrt{1+u}\;{}_2F_1\!\big(\!-\tfrac12,\tfrac12;1;\tfrac{2}{1+u}\big)$
& $(u-1)\;{}_2F_1\!\big(\tfrac12,\tfrac12;2;\tfrac{1-u}{2}\big)$\\
$N_f=3$
& $2i\sqrt{u}\;{}_2F_1\!\big(\!-\tfrac12,\tfrac12;1;\tfrac{1}{u}\big)$
& $\dfrac{i}{2}\,u\;{}_2F_1\!\big(\tfrac12,\tfrac12;2;u\big)$\\
\bottomrule
\end{tabular}
\caption{Periods of massless SU(2) $N_f=1,2,3$ Seiberg--Witten theory. }
\label{tab:SWperiods}
\end{table}
\subsection{$\cH_0,\cH_1,\cH_2$}

\begin{table}[h!]
\centering
\renewcommand{\arraystretch}{2.4}
\resizebox{\textwidth}{!}{%
\begin{tabular}{ccc}\toprule
Theory & $a(u)$ & $a_D(u)$\\ \midrule
$\begin{array}{c}\mathcal{H}_0\\ c=2^{-2/3}\end{array}$
& $\tfrac{u-1}{2}\,{}_2F_1\!\big(\tfrac16,\tfrac56;2;\tfrac{1-u}{2}\big)$
& $2i\,(1+u)\,{}_2F_1\!\big(\tfrac16,\tfrac56;2;\tfrac{1+u}{2}\big)$\\
$\begin{array}{c}\mathcal{H}_1\\ (c,m)=\big(\tfrac12,0\big)\end{array}$
& $(u-1)\,{}_2F_1\!\big(\tfrac14,\tfrac34;2;1-u\big)$
& $i\sqrt2\,u\,{}_2F_1\!\big(\tfrac14,\tfrac34;2;u\big)$\\
$\begin{array}{c}\mathcal{H}_1\\ (c,m)=\big(0,\,2\cdot 3^{-3/4}\big)\end{array}$
& $\begin{array}{l}
\dfrac{\Gamma(\frac13)\,u}{\Gamma(\frac5{12})\Gamma(\frac{11}{12})}\,{}_3F_2\!\big(\tfrac1{12},\tfrac7{12},\tfrac13;\tfrac23,\tfrac43;u^3\big)\\[2pt]
+\dfrac{\Gamma(-\frac13)\,u^2}{2\,\Gamma(\frac1{12})\Gamma(\frac7{12})}\,{}_3F_2\!\big(\tfrac5{12},\tfrac{11}{12},\tfrac23;\tfrac43,\tfrac53;u^3\big)-\dfrac{4\sqrt6}{9}
\end{array}$
& $a\big(e^{2\pi i/3}u\big)$\\
$\begin{array}{c}\mathcal{H}_2\\ (c,\widetilde m,m_-)=\big(3\cdot2^{-2/3},0,0\big)\end{array}$
& $(u-1)\,{}_2F_1\!\big(\tfrac13,\tfrac23;2;1-u\big)$
& $\dfrac{i}{\sqrt3}\,u\,{}_2F_1\!\big(\tfrac13,\tfrac23;2;u\big)$\\
$\begin{array}{c}\mathcal{H}_2\\ (c,\widetilde m,m_-)=\big(0,0,\sqrt3\cdot 2^{-4/3}\big)\end{array}$
& $\begin{array}{l}
\dfrac{\sqrt\pi\,u}{\Gamma(\frac7{12})\Gamma(\frac{11}{12})}\,{}_3F_2\!\big(\tfrac1{12},\tfrac5{12},\tfrac14;\tfrac12,\tfrac54;u^4\big)\\[2pt]
-\dfrac{2\sqrt\pi\,u^3}{3\,\Gamma(\frac1{12})\Gamma(\frac5{12})}\,{}_3F_2\!\big(\tfrac7{12},\tfrac{11}{12},\tfrac34;\tfrac32,\tfrac74;u^4\big)-\dfrac{3\sqrt2}{4}
\end{array}$
& $-\,a(-iu)$\\
\bottomrule
\end{tabular}}
\caption{Closed-form periods of the deformed Argyres--Douglas theories. In all cases $a(1)=0$, and $a_D$ vanishes at $u=-1,\,0,\,e^{4\pi i/3},\,0,\,i$ respectively. The normalization is fixed by $C_u=2\pi i\,\big(\partial_u a\,\partial_u^2 a_D-\partial_u a_D\,\partial_u^2 a\big)$, with $C_u=\frac{2}{u^2-1},\,\frac{2}{u(u-1)},\,\frac{3}{u^3-1},\,\frac{1}{u(u-1)},\,\frac{4u}{u^4-1}$.}
\label{tab:ADperiods}
\end{table}\section{$Z_{Y_1,Y_2}$ }\label{ap:Nek}
We work in the self-dual limit $\epsilon_1=-\epsilon_2=g_s$, with Coulomb parameters
$a_1=-a_2=a$, so that the W boson has central charge $2a$. For a Young diagram $Y$
(row lengths $Y_i$, column lengths $Y^T_j$) and a box $s=(i,j)$ we define arm and leg lengths
\begin{equation}
  A_Y(s)=Y_i-j\,,\qquad L_Y(s)=Y^T_j-i\,,
\end{equation}
and, for a pair of diagrams $\vec Y=(Y_1,Y_2)$, the relative hook length
\begin{equation}
  h_{pr}(s)=A_{Y_p}(s)+L_{Y_r}(s)+1\,,\qquad s\in Y_p\,,\quad p,r\in\{1,2\}\,.
\end{equation}
The vector-multiplet and fundamental-hypermultiplet contributions are
\begin{align}
  Z^{\rm vec}_{\vec Y}(a,g_s)&=\prod_{p,r=1}^{2}\,\prod_{s\in Y_p}
     \frac{1}{\big(a_p-a_r-g_s\,h_{pr}(s)\big)^{2}}\,,\\
  Z^{\rm fund}_{\vec Y}(a,m,g_s)&=\prod_{p=1}^{2}\,\prod_{(i,j)\in Y_p}
     \big(a_p+m+g_s\,(i-j)\big)\,,
\end{align}
and the instanton coefficient for $N_f$ fundamental flavours with masses $m_1,\dots,m_{N_f}$ is
\begin{equation}
  Z_{Y_1,Y_2}(a, m_i,g_s)=c_{N_f}^{\,|Y_1|+|Y_2|}\;Z^{\rm vec}_{\vec Y}(a,g_s)\prod_{f=1}^{N_f}Z^{\rm fund}_{\vec Y}(a,m_f,g_s)\,.
\end{equation}
The constants $c_{N_f}$ relate the dynamical scale $\Lambda$ of our Seiberg--Witten curves
to the instanton counting parameter:
\begin{equation}
  N_f=1:\ \ c_1^2=-\frac{256}{27}\ \ (\Lambda^6=-4)\,,\qquad
  N_f=2:\ \ c_2=8\,,\qquad
  N_f=3:\ \ c_3\,\Lambda=8i\,.
\end{equation}
\section{ $N_f=3$: Spectral networks in the zero mass limit.}\label{ap:massesNf3}
\begin{figure}[h!]
    \centering
    \includegraphics[scale=0.5,valign=c]{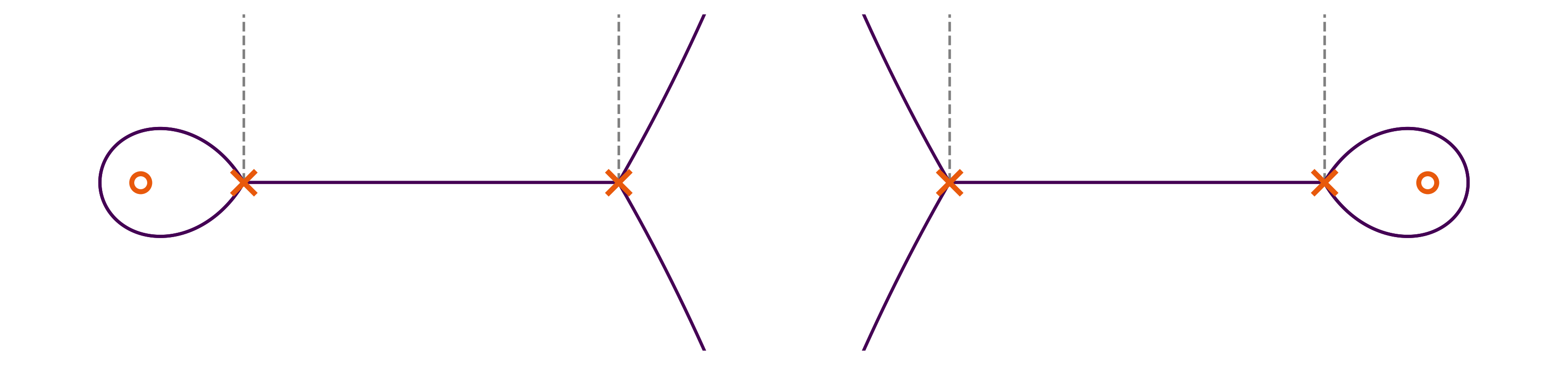}
    \includegraphics[scale=0.5,valign=c]{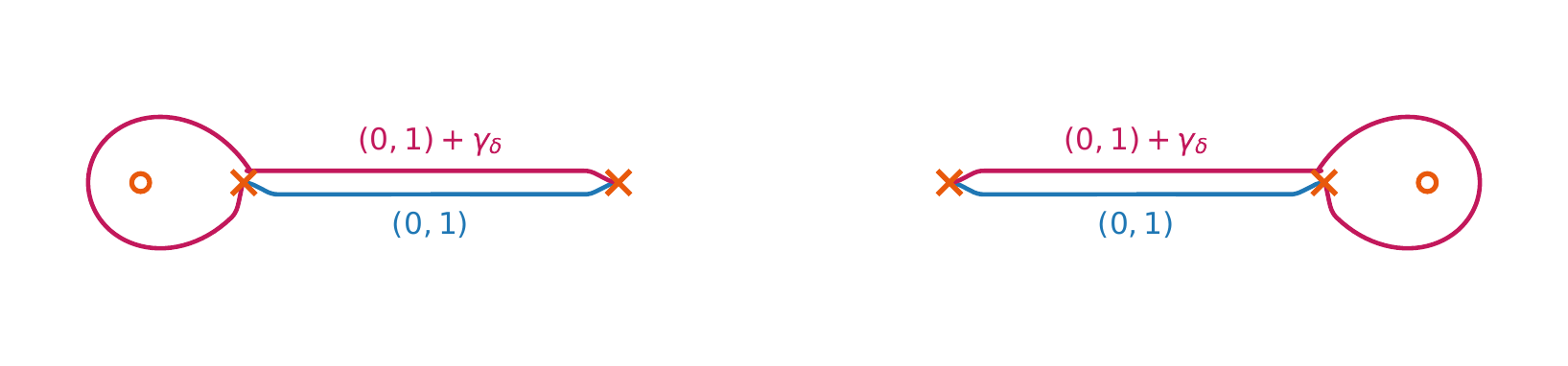}
    \caption{Top: Spectral network for $N_f=3$ at $\theta=0$ and strong coupling $u=2/3$, with small masses. Bottom: the corresponding identification of saddle connections.}
    \label{fig:strongwithmass}
\end{figure}

In this appendix we justify the multiplicity for the saddle connections in the spectral networks of figure \ref{fig:strongspecSW} and \ref{fig:ringNf=3}.
In order to do that we turn on some small mass $\delta m$ such that the curve takes the form \begin{equation}
    y^2=\delta m\left(\frac{1}{z^2}+\frac{1}{(z-1)^2}\right)+Q(z,m_i=0,u).
\end{equation}
Doing so we get 4 turning points with two of them going to $0$ and $1$ when $\delta m$ goes to zero. A loop around $0$ or $1$ will correspond to a  pure flavor cycle $\gamma_{\delta}$ with central charge $Z_\gamma\propto\delta m$.
 \paragraph{Strong coupling}
The spectral network at $u=2/3,\delta m=0.1$ and $\theta=\pi/2$ is given in figure \ref{fig:strongwithmass}. As pictured in figure \ref{fig:strongwithmass} it corresponds to two symmetric pairs of saddle connections between the two zeroes of $Q$ with one saddle connection looping around the regular singularity, they thus differ by $\gamma_{\delta}$.

\begin{figure}[h!]
    \centering
    \includegraphics[scale=0.15,valign=c]{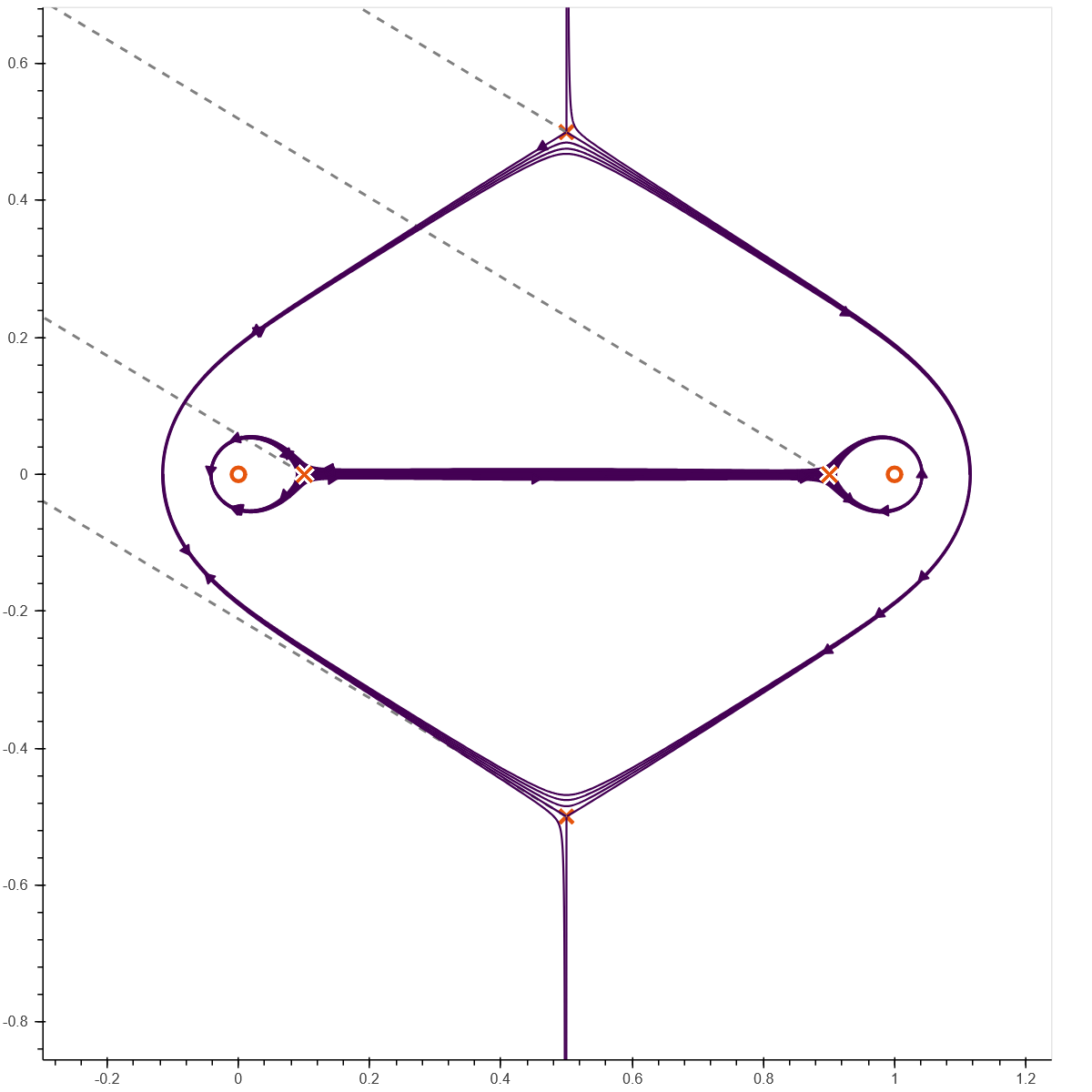}
    \includegraphics[scale=0.4,valign=c]{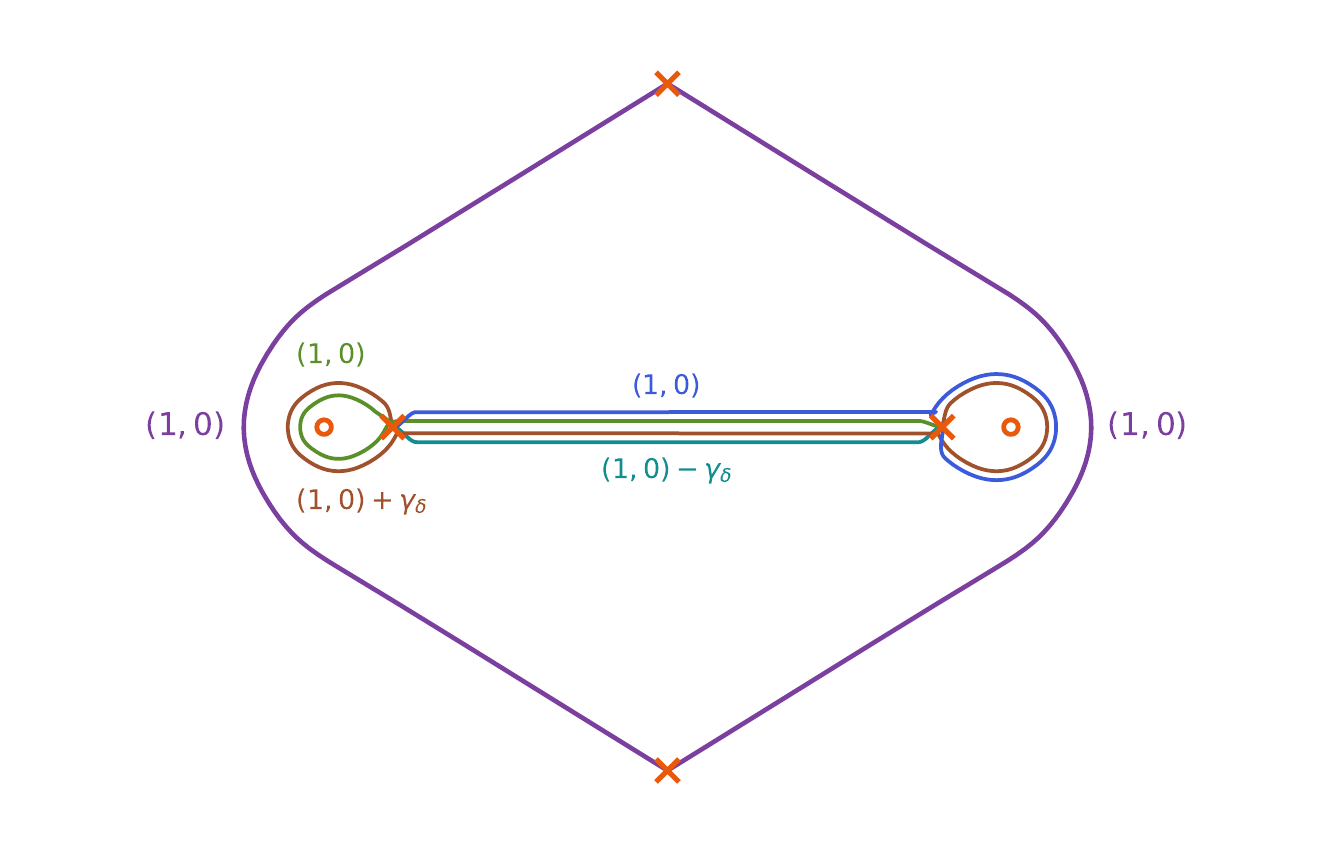}
    \caption{Left: Spectral network for $N_f=3$ at $\theta=\pi/2$ and weak coupling $u=2$, with small masses. Right: the corresponding identification of saddle connections.}
    \label{fig:weakwithmass}
\end{figure}

In the limit $\delta m=0$ those configurations are then identified by two saddle connections from one zero (red crosses) to one regular puncture (red circle), so the state $(0,1)$ gets a multiplicity of $2+2=4$.
\paragraph{Weak coupling}
The Spectral network at $u=2, \delta m=0.2$ and $\theta=\pi/2$ is given in figure \ref{fig:weakwithmass}. The inner region corresponds to 4 different saddle trajectories looping around zero, one or two of the poles, thus differing by $\gamma_\delta$. In the limit $\delta m=0$ the cycle $(1,0)$ thus gets a contribution of $4$ from those inner saddle connections and $2$ from the outer ones adding up to 6. 
\clearpage

\section{Decomposition of the diagonal DT invariants for local $\mathbb{F}_0$}
The decomposition of all charge vectors is shown in table \ref{tab:DT decom}.
\begin{table}[htbp]
  \centering
  \begin{tabular}{llll}
    \toprule
    Charge vector & Complex parameter $z$ & Non-zero lifts $(d_1,d_2)$ & Corresponding DT sum \\
    \midrule
    $(0,1,0)$  & $2\mu/5,\ -1/10$            & $(-1,0),\ (0,-1)$            & $(-2)+(-2)=-4$ \\
    $(0,1,1)$  & $2\mu/5$                    & $(-1,0),\ (0,-1)$            & $(-2)+(-2)=-4$ \\
    $(0,1,2)$  & $2\mu/5,\ -1/10$            & $(-1,0),\ (0,-1)$            & $(-2)+(-2)=-4$ \\
    $(0,2,0)$  & $2\mu/5,\ -1/10$            & $(-1,-1)$                    & $-4$           \\
    $(1,-1,0)$ & $-1/10$                     & $(0,1),\ (1,0)$              & $1+1=2$        \\
    $(1,-1,1)$ & $-1/10$                     & $(0,1),\ (1,0)$              & $4+4=8$        \\
    $(1,0,0)$  & $2\mu/5,\ 24\mu,\ -1/10,\ 5$ & $(0,0)$                     & $1$            \\
    $(1,0,1)$  & $2\mu/5,\ 24\mu,\ -1/10,\ 5$ & $(-1,1),\ (0,0),\ (1,-1)$   & $1+4+1=6$      \\
    $(1,0,2)$  & $2\mu/5,\ -1/10$            & $(-1,1),\ (0,0),\ (1,-1)$    & $4+14+4=22$    \\
    $(1,1,0)$  & $2\mu/5,\ 24\mu,\ 5$        & $(-1,0),\ (0,-1)$            & $1+1=2$        \\
    $(1,1,1)$  & $2\mu/5$                    & $(-1,0),\ (0,-1)$            & $4+4=8$        \\
    $(1,2,0)$  & $2\mu/5$                    & $(-2,0),\ (-1,-1),\ (0,-2)$  & $1+4+1=6$      \\
    $(-1,2,1)$ & $2\mu/5$                    & $(-1,-1)$                    & $1$            \\
    $(2,-1,1)$ & $-1/10$                     & $(0,1),\ (1,0)$              & $(-2)+(-2)=-4$ \\
    $(2,1,1)$  & $2\mu/5,\ 24\mu,\ 5$        & $(-1,0),\ (0,-1)$            & $(-2)+(-2)=-4$ \\
    $(3,-2,1)$ & $-1/10$                     & $(1,1)$                      & $1$            \\
    $(3,2,1)$  & $24\mu,\ 5$                 & $(-1,-1)$                    & $1$            \\
    \bottomrule
  \end{tabular}
  \caption{Decomposition of diagonal DT invariants at four sample points in the moduli space. The DT summands in each row are listed in the same order as the corresponding lifts \((d_1,d_2)\).}\label{tab:DT decom}
\end{table}
\clearpage
\section{Borel plane of $N_f=2$ and $N_f=3$ after removing dyons.}\label{app:dyons}

\begin{figure}[h!]
    \centering
    \includegraphics[width=0.8\linewidth]{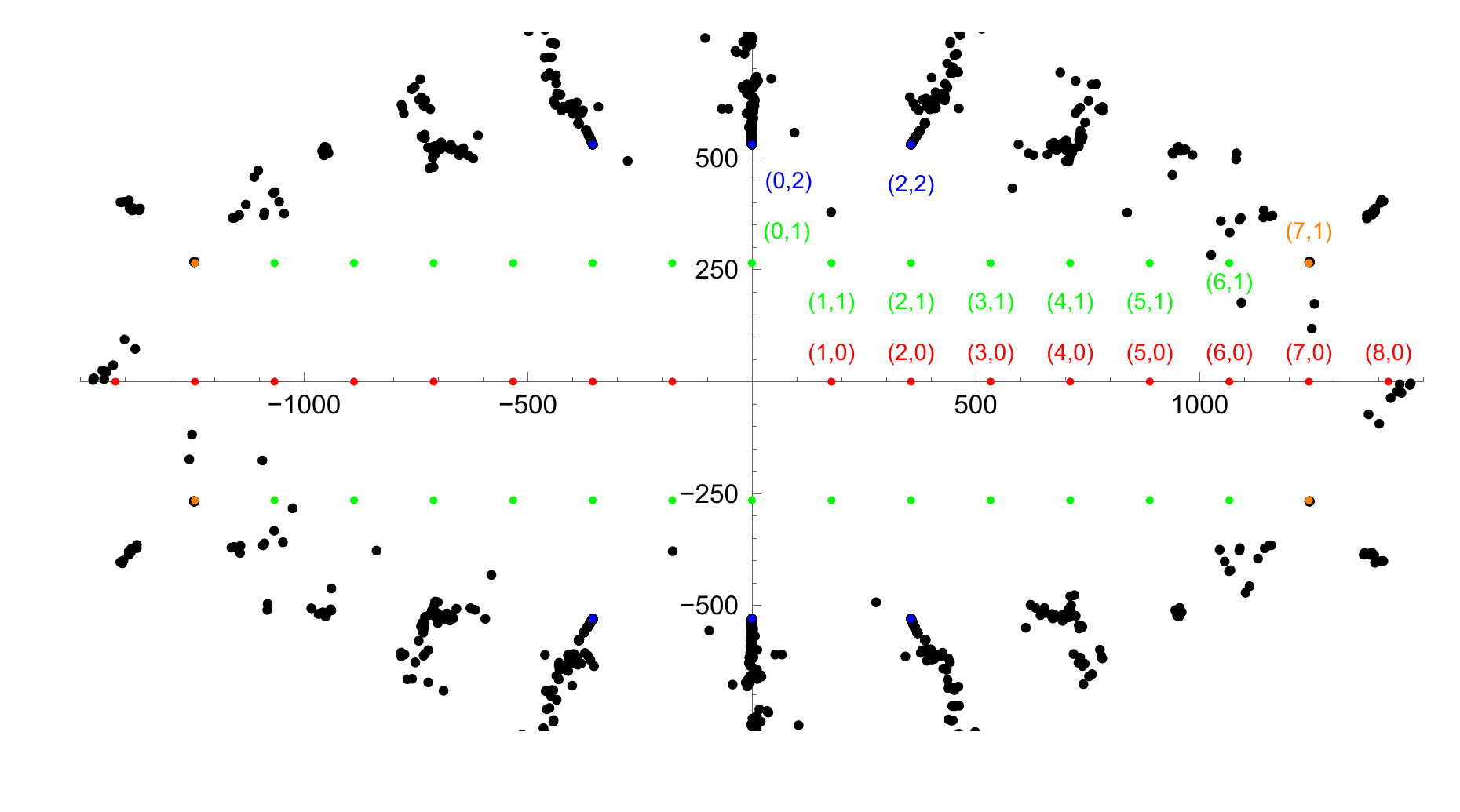}
    \caption{Borel planes of $N_f=2$. The singularities of charges $\pm(\pm n, 1)$ are removed up to $n=6$, and the associated Stokes constants are respectively 4.}
    \label{fig:Nf=2BPdyonsfinal} 
\end{figure}
\begin{figure}[h!]
    \centering
    \includegraphics[width=0.8\linewidth]{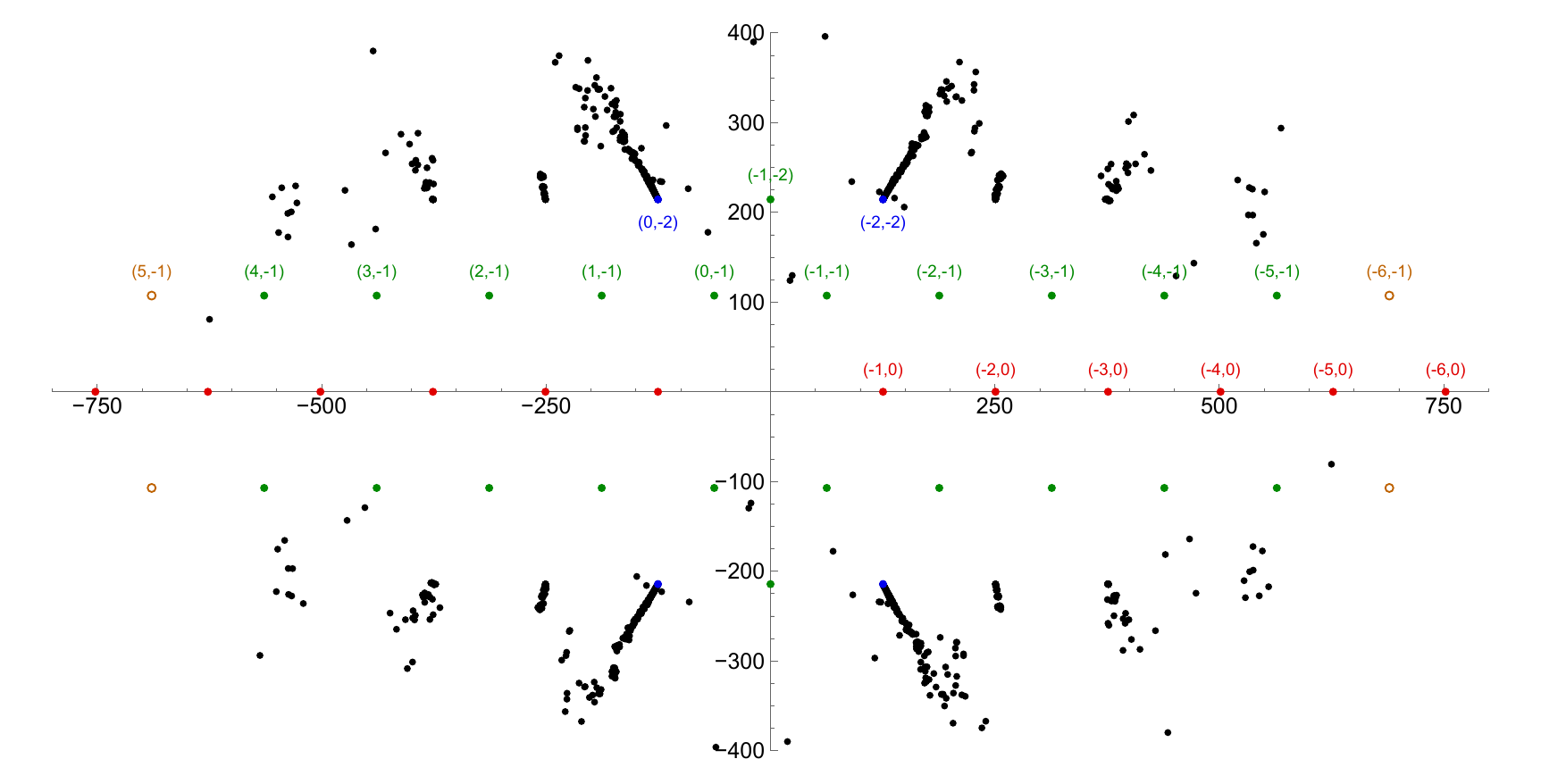}
    \caption{Borel planes of $N_f=3$. The singularities of charges $\pm(\pm n, 1)$ are removed up to $n=4$, and the associated Stokes constants are respectively 4.}
    \label{fig:Nf=3BPdyonsfinal} 
\end{figure}
\clearpage
\bibliographystyle{JHEP}
\bibliography{biblio}

\end{document}